\documentclass[10pt,a4paper]{article}
\usepackage[a4paper,left=22.5mm,right=22.5mm,top=23mm,bottom=24mm]{geometry}
\usepackage{fix-cm}
\usepackage{fontspec}
\usepackage{microtype}
\usepackage{setspace}
\usepackage{graphicx}
\usepackage{float}
\usepackage{wrapfig}
\usepackage[section]{placeins}
\usepackage{booktabs}
\usepackage{tabularx}
\usepackage{array}
\usepackage{ragged2e}
\usepackage{longtable}
\usepackage{amsmath,amssymb}
\usepackage{enumitem}
\usepackage{xurl}
\usepackage[hidelinks]{hyperref}
\hypersetup{
  pdftitle={AIrtist: Agentic Concept Development for Contemporary-Art Installations},
  pdfauthor={Pavel Serdyukov},
  pdfsubject={Agentic concept development for contemporary-art installations},
  pdfkeywords={contemporary art, installation art, concept development, creative agents, computational creativity, human-AI co-creativity, agentic AI},
  bookmarksnumbered=true,
  bookmarksopen=true,
  bookmarksopenlevel=2,
  pdfpagemode=UseOutlines
}
\usepackage{titlesec}
\usepackage{caption}
\usepackage[backend=biber,style=numeric,sorting=none,maxbibnames=99]{biblatex}
\graphicspath{{figures/}{tables/}}

\newcolumntype{Y}{>{\RaggedRight\arraybackslash}X}
\newcolumntype{L}[1]{>{\RaggedRight\arraybackslash}p{#1}}

\AtBeginDocument{\fontsize{10.5pt}{11.2pt}\selectfont}
\titleformat{\section}{\sffamily\bfseries\large}{\thesection}{0.62em}{}
\titleformat{\subsection}{\sffamily\bfseries\normalsize}{\thesubsection}{0.56em}{}
\titleformat{\subsubsection}{\sffamily\bfseries\normalsize}{\thesubsubsection}{0.52em}{}
\titlespacing*{\section}{0pt}{1.28em}{0.52em}
\titlespacing*{\subsection}{0pt}{0.95em}{0.32em}
\titlespacing*{\subsubsection}{0pt}{0.76em}{0.24em}
\renewenvironment{abstract}{\begin{center}\begin{minipage}{0.91\textwidth}\small\textbf{Abstract.}\ }{\end{minipage}\end{center}}
\title{AIrtist: Agentic Concept Development for\\Contemporary-Art Installations}
\author{Pavel Serdyukov\\
\small\texttt{pavel.serdyukov@gmail.com}}
\date{}
\begin{document}
\maketitle
\begin{abstract}
\looseness=-1
Early-stage contemporary-art installation development often begins from an under-specified artist-authored problem rather than a resolved artifact. We introduce AIrtist, the first evaluated computational system whose primary task is to develop under-specified contemporary-art installation briefs into multiple developed project hypotheses for what the artwork itself could become. AIrtist maintains five proposal lineages in parallel, reviews what in each proposal should be preserved or changed, generates competing alternatives, and lets revisions challenge the current proposal rather than automatically replace it. We evaluate AIrtist on 50 held-out commission-style briefs using exhaustive blind $5\times5$ candidate-pool comparisons, exact A/B presentation reversal, and a separately instantiated GPT-5.6 Sol holistic pairwise evaluator. Against a substantially matched shared-parent generic iterative control, AIrtist yields a centered complete-pool effect of +0.2352 (95\% CI [+0.1472, +0.3212], Holm $p < .0001$). Across 250 lineages, 22 outcomes retain the incumbent unchanged; among 228 adopted replacements, challengers receive candidate-weighted exact-parent preference 0.6601 and a brief-balanced centered effect of +0.3347 (95\% CI [+0.2143, +0.4520]). Final ranking is metric-dependent: a pointwise-only policy yields higher mean external utility for its top-ranked proposal (0.6633 versus 0.6353), while a hybrid policy with pairwise finalist comparison more often places an externally highest-utility candidate first (0.32 versus 0.26); the primary Utility@1 difference is not statistically resolved, while secondary ranking metrics favor different policies. Together, these results support treating the construction of strong alternatives, the quality of adopted revisions, and the recognition of the strongest available candidates as distinct empirical problems. More broadly, they show that early-stage contemporary-art concept development can be treated as a tractable computational object and motivate a broader research agenda for Creative AI: how to construct richer possibility sets, distinguish ranking instability from genuine evaluative disagreement, preserve recoverable alternatives, and make the commitments steering creative search negotiable by artists.
\end{abstract}
\begin{center}\small\textbf{Keywords:} contemporary art; installation art; concept development; creative agents; computational creativity; human--AI co-creativity; agentic AI.\end{center}
\vspace{0.4em}
\section{Introduction}\label{sec:introduction}
A consequential part of contemporary-art practice occurs before there is an artifact to fabricate or exhibit. An artist may begin with a pressure rather than an image: a social relation that should shape what physically happens in the work, a site whose existing use should remain active rather than be displaced by the installation, a material restriction, an institutional contradiction, or a conviction that several obvious artistic solutions would be wrong. At this stage, the artist may know what matters without yet knowing what the work should be. The problem is not how to execute a resolved concept, but how to develop alternatives for what the work could become.

Recent generative models make this stage newly accessible to computational support. They can produce plausible project descriptions, variations, references, images, and technical elaborations rapidly. Yet an abundance of plausible completions does not by itself solve early concept development. The same premise can be developed in radically different ways: a concern may be represented symbolically, enacted through a material process, embedded in a spatial condition, delegated to an institutional procedure, or made dependent on a spectator's position. When alternatives are produced by revising an initial proposal, the resulting revisions can also diverge sharply in approach and quality: a version may become clearer, more interactive, or more technically sophisticated while becoming artistically weaker. Several incompatible directions may remain viable at once. The computational problem is therefore not simply to generate more material, but to construct useful alternatives, determine what in an existing proposal should survive revision, and decide which directions are worth pursuing.

Installation practice makes these difficulties particularly visible because the identity of a work can depend on relations among material, bodies, space, duration, site, and institutional framing rather than on a detachable artifact alone \cite{bishop2005,kwon2002}. We use \emph{artistic operation} to name this level of description: what a proposal actually does through its material, spatial, temporal, spectator, or institutional organization to enact its stakes. This does not define artistic quality, but it gives concept development a more discriminating computational object than topic, style, or visual appearance. A system working at this stage must reason not only about whether a proposal is coherent, but about which relation gives it identity and what kinds of change would preserve, sharpen, or destroy that relation.

Recent artistic practice already shows generative systems being used while possible artworks are still being conceived, including Kurant's \emph{Errorism} \cite{kurant2021errorism}, Lund's \emph{In the Middle of Nowhere} \cite{lund2023middle}, and Cai Guo-Qiang's cAI \cite{cai2023cai,getty2024weare}. Section~\ref{sec:related-work} examines these precedents in detail. These practices establish the use case but remain artist-specific procedures embedded in particular oeuvres and projects. Adjacent computational research, meanwhile, provides sophisticated machinery for early ideation, including professional concept design and scientific hypothesis generation, iterative review, and multi-candidate development \cite{wang2025aideation,baek2025researchagent,gottweis2025coscientist}. What remains largely unformalized is the task at their intersection: taking an under-specified contemporary-art problem and systematically developing several proposals for what the artwork itself could become.

To fill this gap, we introduce AIrtist, to our knowledge the first evaluated computational system whose primary task is to develop an under-specified artist-authored contemporary-art installation brief into multiple developed project hypotheses for what the artwork itself could become. An artist supplies a rough brief describing the pressure they want to investigate, conditions that must remain consequential, directions they want to avoid, and---where relevant---site, material, institutional, or production constraints. AIrtist treats this brief as a provisional problem specification rather than as a description of a desired artifact and develops five proposal directions in parallel. Each of the five system-generated proposals undergoes one generic self-refinement pass and then becomes the incumbent of a persistent lineage. Specialized reviewers identify what should be preserved and what most needs intervention; their evidence, together with the shared field context, is synthesized into an opportunity memo specifying a protected strength, the dominant liability, a field logic to escape, an underused material or spatial opportunity, and a transformation worth testing. Two challengers are then generated independently from the same unchanged parent. A Focused reconstruction rebuilds the diagnosed weak part while protecting the designated incumbent strength; a Structural escape has broader permission to replace the dominant operation or realization. The incumbent remains eligible, so a lineage may retain its current proposal or replace it only when an eligible challenger wins comparison. After one state survives in each lineage, a separate terminal step ranks the five resulting proposals. In the evaluated system this process is autonomous: the artist supplies the brief once and receives the ranked set.

\begin{figure}[H]
\centering
\includegraphics[width=0.50\linewidth]{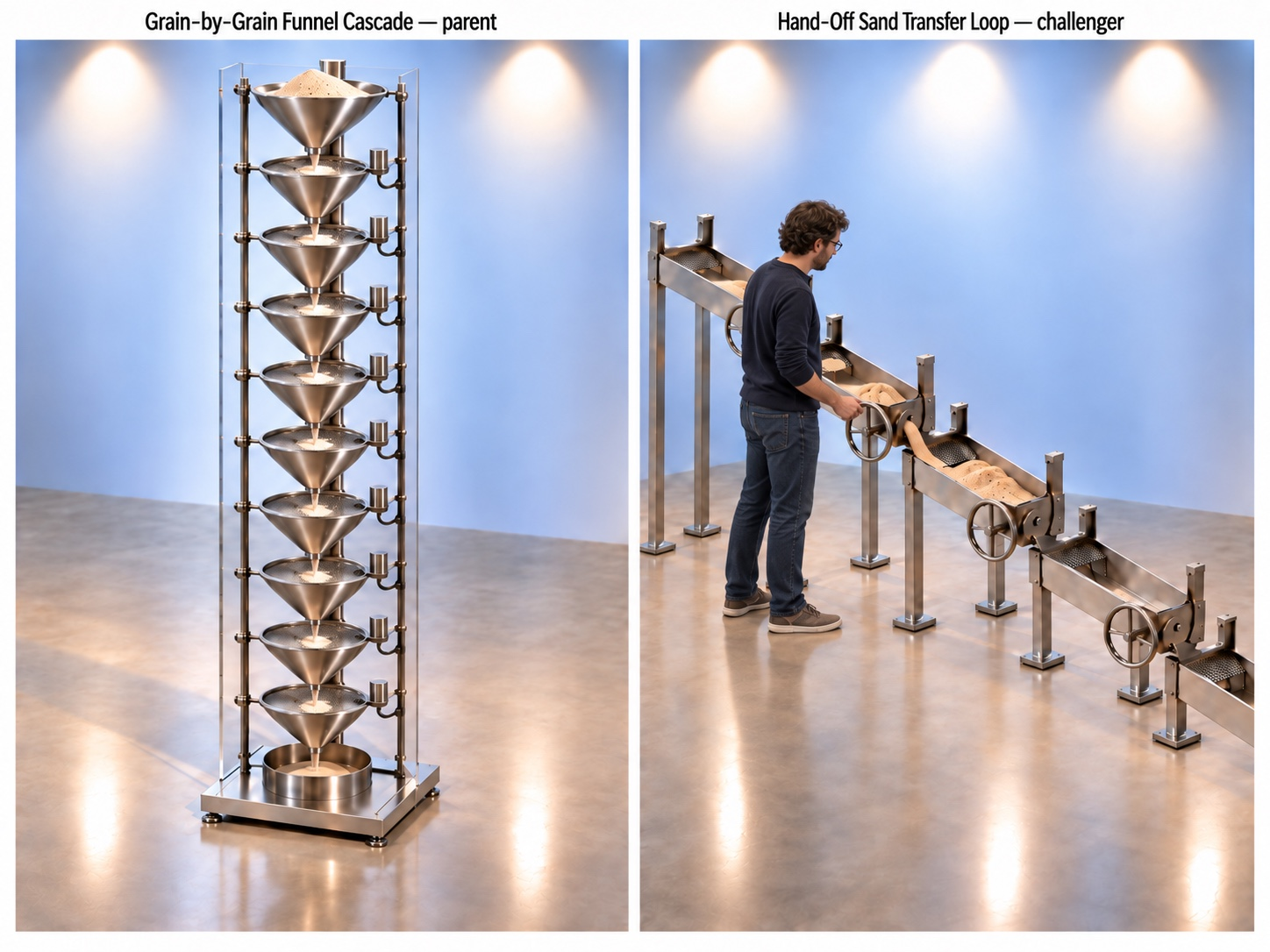}
\caption{Held-out Brief 036. One system-generated proposal uses an automatic sand cascade (left); the selected alternative turns the same transfer logic into a visitor-performed hand-off sequence (right). The rendering is a post-hoc explanatory visualization; evaluation used the proposal texts, not the image.}
\label{fig:brief036-sand}
\end{figure}

A held-out example gives an intuitive sense of the kind of change AIrtist is designed to explore. Brief 036 asks for an installation about translation as a chain of minor losses, in which successive transfers change a shared physical condition without representing languages through national symbols. One of the five system-generated incumbents, \emph{Grain-by-Grain Funnel Cascade} (Figure~\ref{fig:brief036-sand}, left), lets quartz sand descend automatically through successive funnels and calibrated meshes. The same body of sand moves through a sequence of stages and becomes progressively smaller because each stage retains part of it. In \emph{Hand-Off Sand Transfer Loop} (right), that material logic is preserved: the same diminishing sand body still passes successively from one stage to the next, leaving a residue behind at each transfer. What changes is the action that advances the sequence. In the incumbent, gravity carries the sand through the cascade automatically; in the selected alternative, each transfer occurs only when the visitor operates the next stage. The evaluated sand-transfer case is analyzed in detail in \hyperref[sec:brief036-sand-case]{Section~\ref*{sec:brief036-case}}.

The evaluation asks three separate questions. RQ1 asks whether domain-structured development produces a stronger five-proposal set than raw generation, generic self-refinement, and a substantially matched generic iterative process. The strongest control, M5, starts from the exact same five self-refined parents as AIrtist, maintains the same number of lineages and challengers, keeps the incumbent eligible, and uses the same challenger-eligibility gate and within-lineage comparison procedure, while removing AIrtist's specialized review, opportunity synthesis, and differentiated intervention roles. RQ2 asks whether, when AIrtist replaces an incumbent, the adopted replacement is externally preferred to the exact parent it displaced. RQ3 keeps the generated five-proposal set fixed and compares final ranking policies over that set.

We evaluate AIrtist on 50 held-out commission-style briefs. RQ1 uses exhaustive blind $5\times5$ cross-pool comparisons rather than only system-selected winners; every logical comparison is repeated under exact A/B presentation reversal. The external evaluator is a separately instantiated GPT-5.6 Sol holistic pairwise judge that does not observe system identity, lineage history, internal scores, or the external candidate utilities later derived from its judgments. Statistical inference is performed over briefs rather than individual candidate comparisons.

The results answer those three questions differently. For candidate-set construction, AIrtist significantly exceeds all three planned controls after Holm correction. Against the substantially matched M5 condition, the centered complete-pool effect is +0.2352 (95\% CI [+0.1472, +0.3212], Holm $p < .0001$), and secondary diagnostics indicate that the gain extends beyond the single externally best candidate. For intervention, 22 of 250 final lineage states remain content-identical to their incumbents; among the 228 adopted replacements, candidate-weighted challenger preference against the exact displaced parent is 0.6601, with a brief-balanced centered effect of +0.3347 (95\% CI [+0.2143, +0.4520]). Final ranking is less resolved: the pointwise-only policy yields higher mean external utility for its top-ranked proposal than the hybrid policy with pairwise finalist comparison (0.6633 versus 0.6353), while the hybrid policy more often places an externally highest-utility candidate first (0.32 versus 0.26); the primary difference in top-ranked external utility is not statistically resolved and secondary ranking metrics are mixed. Thus the experiment provides strong evidence for higher measured candidate-set quality and for external preference toward adopted replacements, while leaving the ranking of an already-generated set unresolved. Evaluating only a final top-ranked output would conflate failures to generate strong alternatives, failures to improve an incumbent, and failures to rank useful material that has already been generated.

The paper makes four main contributions:

\textbf{1. Contemporary-art concept development as an AI task.}
We formulate early-stage installation concept development from under-specified artist-authored briefs as a computational task whose object is a set of alternative project hypotheses rather than the realization of an already resolved artwork.

\textbf{2. A contestable agentic development architecture.} AIrtist maintains persistent proposal lineages, converts heterogeneous review into an explicit opportunity memo, generates Focused and Structural interventions from the same incumbent, and allows the incumbent to survive. The architecture represents what should remain invariant separately from what may change.

\textbf{3. A multi-level evaluation methodology for open-ended creative agents.} We separately evaluate the quality of the five-proposal set, adopted interventions against their exact parents, and final ranking over identical generated candidate sets, including a substantially matched shared-parent iterative control.

\textbf{4. Empirical evidence about where agentic value and error arise.} Domain-structured development improves measured candidate-set quality over matched generic iteration; adopted replacements are preferred to the exact states they replace on average; and final ranking remains a separate problem even when stronger measured alternatives are already present.

\textbf{Paper organization.} Section~\ref{sec:representation} develops the contemporary-art formulation underlying the task, including artistic operation and the bounded working quality model. Section~\ref{sec:related-work} positions AIrtist relative to contemporary artistic practice, AI-assisted ideation, and agentic refinement. Section~\ref{sec:architecture} describes the AIrtist architecture, and Section~\ref{sec:experimental-setup} specifies the benchmark, controls, external evaluation, and inference procedure. Sections~\ref{sec:results} and~\ref{sec:mechanism} report the main results and mechanism/failure analysis. Section~\ref{sec:discussion} discusses implications for creative-agent design; Section~\ref{sec:artist-facing} develops the intended artist-facing use and future human-negotiated search; Section~\ref{sec:limitations} states limitations and threats to validity; and Section~\ref{sec:conclusion} concludes.

\section{Representing Contemporary-Art Installation Ideation as a Computational Problem}\label{sec:representation}
AIrtist does not generate a physical installation. It generates a proposal for a future installation: a textual account of what would be installed, how its material and spatial organization would behave, how spectators would encounter it, what institutional conditions it would depend on, and why those choices belong to the artistic proposition rather than merely to its fabrication. The computational object in this paper is therefore not the realized artwork but a sufficiently developed textual dossier representing an installation hypothesis. We use \emph{dossier} for a proposal developed enough to support further concept development and comparative judgment, not for a fabrication-ready specification. Further artistic, curatorial, engineering, conservation, and site-specific decisions remain expected.

The evaluated pipeline is autonomous after brief submission, but its intended artist-facing role is co-creative rather than substitutive. It develops candidate directions that an artist may inspect, reject, combine, reinterpret, or develop further. The method does not assume that the model captures the artist's tacit judgment, broader practice, or all physical, material, and institutional contingencies of realization. A realized installation may therefore depart substantially from its dossier through scale, fabrication, material accident, maintenance, institutional negotiation, audience behavior, or later artistic decisions. Such departures are compatible with the intended workflow rather than failures to reproduce a fixed specification.

A separate difficulty concerns representation within the textual task. A language model can readily generate a title, describe a room and a set of objects, propose a material palette, and produce persuasive curatorial prose. None of these, separately or together, guarantees that the text specifies a coherent installation. Two dossiers may address the same topic and use almost the same materials while proposing fundamentally different works because bodies move differently through them, matter changes differently over time, access is withheld under different conditions, or the institution plays a different role. Conversely, works that look unrelated at the level of object vocabulary may depend on closely related temporal, material, spatial, perceptual, spectator, or institutional dependencies. For installation ideation, representing the components is not enough: a small change in their relations can change what the proposed work does.

The study therefore makes a limited representational assumption: a textual dossier can describe a proposed installation in enough detail to support meaningful computational reasoning about the relations through which the work is intended to operate. ``Enough detail'' here has a practical meaning. The dossier should state what exists, what changes, what depends on what, what a spectator can perceive or do, which material properties matter, and which production or institutional conditions are necessary. It need not---and in practice cannot---determine every property of the eventual artwork.

For proposal development, we distinguish three analytical levels:
\begin{itemize}
\item \textbf{Artistic stakes:} What tension, contradiction, experience, or question makes the proposed work worth pursuing?
\item \textbf{Artistic operation:} Through what specified dependency does the proposal enact those stakes rather than merely name them?
\item \textbf{Realization:} What concrete materials, spatial arrangement, timing, technical system, and institutional conditions instantiate that operation here?
\end{itemize}
These are not claimed to be ontological components present in every artwork. These levels let the system distinguish why a work matters, what it does, and how it is concretely realized, so that a revision can change its realization without inadvertently removing the relation that gives the proposal its artistic identity.

The representation itself is developed in two stages. First, installation theory and established artistic practice motivate why space, duration, material behavior, embodied spectatorship, site, and institutional context may be constitutive rather than incidental. Second, we translate those concerns into an explicit, bounded computational surrogate of proposal quality for one task: developing contemporary-art installation proposals for a museum commission.

\subsection{Installation as a Situated Configuration}
A useful starting point is that installation is rarely exhausted by a self-contained object. Bishop foregrounds the spectator's bodily presence within the work; Petersen describes installation as activating physical space and context, extending the work in time, and emphasizing embodied perception; and Kwon traces a historical shift in site-specific art from site understood primarily as a fixed physical location toward institutional, social, and discursive contexts \cite{bishop2005,petersen2015,kwon2002}. O'Doherty's analysis of the white cube makes a complementary point: gallery space actively frames the conditions under which something is encountered as art rather than serving as a transparent container \cite{odoherty1986}. Rebentisch treats site-specific installation as engaging the interrelation of literal and social sites \cite{rebentisch2012}. These positions are not interchangeable, and AIrtist does not combine them into a single definition of installation. Where these accounts broaden the significance of site, context, and embodied encounter, Morris and Burnham are useful for a more directly relational claim. Morris emphasizes that sculptural experience changes as the viewer changes position relative to the work, while Burnham's systems aesthetics explicitly shifts attention from isolated material entities to relations among people and environmental components \cite{morris1966,burnham1968}. For the present computational problem, this literature supports a narrower representational premise: an installation may be constituted not only by the intrinsic properties of objects but by dependencies among material, space, duration, spectatorship, and institutional context.

We do not adopt these theoretical positions as a ready-made computational definition. Their relevance is practical. They warn against representing an installation as a list of objects plus a theme. If changing a route, a temporal condition, a spectator position, a material behavior, or an institutional rule can change what the work does, those elements must be available to the computational system as first-class parts of the proposal.

\subsection{Artistic Operation}
For AIrtist, an artistic operation is a specified dependency through which a proposal enacts its artistic stakes rather than merely naming them. In plainer language, it answers: What actually happens because this installation has been arranged in this particular way? What changes, for whom or for what, and what follows from that change? The elements linked by the dependency should therefore be identifiable.

This gives the system a level of description between stakes and realization. A stake such as loss or displacement is too general by itself to specify what the work does, while candy, a camera, or a loudspeaker describes only part of how an operation is realized. The operation specifies the dependency through which such elements become consequential to what the work does: more specific than a theme, but less tied to the particular materials, dimensions, mechanisms, or site through which it is instantiated. The same stakes can be enacted through different operations, and similar operations can support different stakes.

A related art-theoretical precedent appears in Ranci\`ere's account of artistic images as operations constituted through relations rather than as manifestations of a technical medium alone. His examples locate these operations in relations among whole and parts, visibility and signification or affect, expectation and what occurs, and more generally in a ``regime of relations between elements and between functions'' \cite{ranciere2007future}. The parallel is limited: AIrtist uses a narrower computational abstraction in which a proposal-level dependency is distinguished analytically from both the stakes it enacts and the concrete realization that instantiates it.\par\smallskip
\noindent Table~\ref{tab:operational-readings} makes this level of abstraction concrete across ten heterogeneous works. It does not propose a taxonomy of installation or attribute AIrtist's terminology to the artists. The physical-encounter column summarizes documented features of each work in enough detail to make the relevant relation intelligible without prior familiarity with the work. In the artistic-operation column, the italicized phrase names our compact abstraction of the operation, and the sentence that follows explains how that dependency is instantiated in the specific work; the final column identifies the realization conditions on which it relies.
\begingroup
\setlength{\tabcolsep}{3pt}
\renewcommand{\arraystretch}{1.08}
\scriptsize
\begin{longtable}{@{}L{0.16\textwidth} L{0.31\textwidth} L{0.27\textwidth} L{0.20\textwidth}@{}}
\caption{Artistic operations and their realization across heterogeneous installations.}\label{tab:operational-readings}\\
\toprule
\textbf{Work} & \textbf{What a visitor physically encounters} & \textbf{Artistic operation} & \textbf{Realization conditions}\\
\midrule
\endfirsthead
\multicolumn{4}{@{}l}{\scriptsize\textit{Table~\thetable\ continued}}\\[2pt]
\toprule
\textbf{Work} & \textbf{What a visitor physically encounters} & \textbf{Artistic operation} & \textbf{Realization conditions}\\
\midrule
\endhead
\midrule
\multicolumn{4}{r@{}}{\scriptsize\textit{continued on next page}}\\
\endfoot
\bottomrule
\endlastfoot

James Turrell, \emph{Frontal Passage} (1994) \href{https://www.moma.org/calendar/exhibitions/89/installation_images/634}{\underline{[view]}} &
A visitor passes through a darkened entryway into a dark chamber. Concealed light sources produce a radiant, sharply bounded field of red light across the space. The apparent boundary is light, yet it seems to end abruptly in space as if it had density or formed a physical plane. \cite{moma_turrell} &
\emph{Perceptual materialization of immaterial light.} Controlled darkness and concealed light make an immaterial field appear sharply bounded and almost physically present. &
Darkened entry and chamber; concealed light sources; a sharply controlled red-light field; a viewer positioned within the constructed viewing environment.\\
\addlinespace[2pt]

Janet Cardiff, \emph{The Forty Part Motet} (2001) \href{https://www.moma.org/calendar/exhibitions/4743/installation_images/42468}{\underline{[view]}} &
Forty separately recorded choir voices are played simultaneously through forty individual loudspeakers arranged in eight groups of five around a large oval. Moving close to one speaker isolates an individual singer; standing between speakers produces combinations of nearby voices; from the center, the listener can hear the forty voices together as a choir. \cite{moma_cardiff} &
\emph{Position-dependent recomposition of a collective voice.} Movement through the speaker field changes the audible relation between individual singers, local combinations of voices, and the choir as a whole. &
Forty separately recorded vocal tracks; one loudspeaker per voice; spatial separation of the speakers; a navigable listening space in which position changes the heard mix.\\
\addlinespace[2pt]

Mel Bochner, \emph{Measurement Room} (1969) \href{https://www.moma.org/calendar/exhibitions/5837/installation_images/55632}{\underline{[view]}} &
The actual gallery room is measured, and strips of black tape and numerical notation mark the dimensions of the same walls, doorways, windows, and passageways that the visitor is standing among. The visitor therefore occupies a room whose physical dimensions are displayed directly on the architecture being measured. \cite{moma_bochner} &
\emph{Space describing itself through measurement.} Measurements derived from the room are inscribed back onto the same architecture, so physical space is encountered together with its numerical description. &
The actual room; measurements derived from that room; notation applied directly to the architectural elements being measured; the viewer inhabiting the measured space.\\
\addlinespace[2pt]

Doris Salcedo, \emph{Shibboleth} (2007) \href{https://commons.wikimedia.org/wiki/File:Shibboleth_-_Tate_Modern_2007.jpg}{\underline{[view]}} &
A long, irregular fissure opens through the floor along Tate Modern's Turbine Hall. It varies in width and depth, and its concrete sides reveal steel mesh within the rupture. Rather than appearing as a separate object placed in the hall, the fissure occupies the floor across which visitors themselves move. \cite{salcedo_shibboleth} &
\emph{Spatial rupture incorporated into bodily passage.} The fissure interrupts the same floor visitors traverse, making division a condition of bodily passage rather than a separately depicted object. &
The actual Turbine Hall floor; an extended fissure within that circulation surface; sufficient width, depth, and material presence for the rupture to be physically encountered; visitor movement through the same space.\\
\addlinespace[2pt]

Hans Haacke, \emph{Condensation Cube} (1963--67) \href{https://s3-eu-west-1.amazonaws.com/production-static-stedelijk/images/adlib/2010.1.0237-1733284837143.jpg}{\underline{[view]}} &
A transparent acrylic or methacrylate cube contains water in a closed container. Light warms the interior; water evaporates and condenses on the inner walls as droplets that grow, merge, and eventually run down the transparent surfaces. The patterns continually change with light and temperature in the surrounding exhibition space, and even nearby bodies can slightly alter those conditions. \cite{macba_haacke,moca_haacke} &
\emph{Environment-driven material transformation.} Changes in surrounding light and temperature continually alter condensation and therefore the visible state of the work. &
Transparent enclosure; contained water; a temperature relation between interior and surrounding space; light and local environmental conditions; duration for evaporation, condensation, droplet growth, and movement to occur.\\
\addlinespace[2pt]

Bruce Nauman, \emph{Corridor Installation (Nick Wilder Installation)} (1970) \href{https://cdn.schaulager.org/website/0_nauman-corridor-schaulager_6a470cf4.jpg}{\underline{[view]}} &
Six narrow corridors of different widths are constructed within the gallery; three can be entered and three cannot. In one cramped passage, stacked video monitors are visible at its far end. As a visitor moves through the installation, closed-circuit cameras produce views that differ conspicuously from the body's direct experience of its position and movement. \cite{moma_nauman} &
\emph{Separation of bodily position from mediated self-perception.} The visitor moves through one constrained spatial position while encountering a live image of that movement from another viewpoint. &
Narrow, partially accessible corridors; constrained routes; closed-circuit camera coverage from different viewpoints; monitors positioned within the installation; a live relation between bodily movement and displayed image.\\
\addlinespace[2pt]

Felix Gonzalez-Torres, ``Untitled'' (Portrait of Ross in L.A.) (1991) \href{https://commons.wikimedia.org/wiki/File:%22Untitled%22_(Portrait_of_Ross_in_L.A.),_Felix_Gonzalez-Torres,_Art_Institute.jpg}{\underline{[view]}} &
Individually wrapped, variously colored candies are arranged in the exhibition space. The work specifies an ideal weight of 175 lb and an endless supply, while its dimensions and configuration may vary between manifestations. Visitors must be allowed to choose whether to take candies, so the quantity physically present can diminish; during an exhibition, authorized decisions determine whether and how the candies are replenished and maintained. \cite{fgt_ross} &
\emph{Visitor-driven depletion coupled to institutional replenishment.} Visitors physically diminish the manifested work, while institutional decisions determine whether and how its material quantity is restored. &
Individually removable candies; permission for visitors to take them; a material quantity capable of changing through removal; an endless supply; authorized decisions about replenishment and maintenance.\\
\addlinespace[2pt]

Ann Hamilton, \emph{the event of a thread} (2012) \href{https://www.armoryonpark.org/season-events/2012-season/the-event-of-a-thread/}{\underline{[view]}} &
A field of swings fills Park Avenue Armory's Drill Hall. Through ropes and pulleys, the swings are connected to the same enormous white cloth suspended high across the hall. As different visitors swing, their separate movements combine through the shared rigging, causing the single cloth to rise, fall, ripple, and billow. Readings, sound, pigeons, writing, and other live elements also occupy the larger installation. \cite{armory_hamilton} &
\emph{Aggregation of individual actions into shared material motion.} Separate visitors' movements are mechanically combined so that they become visible in the movement of one common cloth. &
Visitor-accessible swings; a shared rope-and-pulley system; mechanical coupling of the swings to the same suspended cloth; sufficient suspension and travel for riders' movements to propagate into the fabric.\\
\addlinespace[2pt]

Michael Asher, \emph{Kunsthalle Bern, 1992} (1992) \href{https://past.kunsthalle-bern.ch/images/max/michael_asher_04.jpg}{\underline{[view]}} &
Visitors entering the Kunsthalle encounter radiators removed from the building's exhibition rooms and regrouped in the entrance gallery. The radiators remain functional: multiple steel pipes run from them through the building to their original heating connections. The entrance therefore contains a concentrated field of working radiators, while the exhibition rooms from which they were removed are left without their usual heating elements. \cite{kunsthalle_asher,afterall_asher} &
\emph{Functional infrastructure made perceptible through spatial redistribution.} Relocating the functioning radiators changes where heating infrastructure and its thermal effects are encountered within the institution. &
The Kunsthalle's actual radiators; their removal from the exhibition rooms; continued connection to the working heating system; concentration of the radiators in the entrance gallery; the resulting redistribution of heat across the building.\\
\addlinespace[2pt]

Precious Okoyomon, \emph{Among the Flowers I Learned to Love: A Garden of Decreation} (2026) \href{https://press.moma.org/exhibition/courtyard-commission-precious-okoyomon/}{\underline{[view]}} &
MoMA PS1's outdoor courtyard is transformed into a living garden or forest containing grasses, flowers, weeds, sedges, vines, pollinators, sculpture, and sound. Native and invasive, annual and perennial, cultivated and wild species grow together. A giant teddy-bear sculpture at the center can be entered and climbed through. Installed from 2026 through 2028, the garden continues growing and changes with the seasons rather than remaining in one fixed material state. \cite{momaps1_okoyomon} &
\emph{Living growth as ongoing material composition.} Seasonal and environmental processes continually alter the plant assemblage and therefore the material state of the courtyard. &
Living mixed plant species; outdoor exposure to seasonal and environmental change; the site-specific courtyard landscape; sustained duration allowing growth and seasonal transformation to alter the installed state.\\

\end{longtable}
\endgroup

The distinction between artistic operation and realization also provides a practical preservation test for proposal development: which changes alter only the realization of an operation, and which remove or replace the operation itself? In Cardiff's \textit{The Forty Part Motet}, the particular room, loudspeaker models, and precise spacing could vary within limits so long as each recorded voice remained spatially individuated and a listener's movement continued to change which singers were locally foregrounded and how the choir recombined. Conversely, the same forty recordings and the same forty loudspeakers could remain while every loudspeaker reproduced the same premixed choir. Much of the sound material and even the visible arrangement would be retained, but the position-dependent operation would be gone \cite{moma_cardiff}. Haacke's \textit{Condensation Cube} provides a material counterpart: a transparent cube could still show changing droplets if a concealed programmed system produced them instead of evaporation and condensation responding to local environmental conditions; the visible motif could remain while the environmental dependency disappeared \cite{macba_haacke,moca_haacke}. Nauman's \textit{Corridor Installation (Nick Wilder Installation)} provides a technical counterpart. Its cameras and monitors are realization components; the operation lies in coupling constrained bodily movement to a live view of that movement from a spatially displaced position. The same camera--monitor system could function as ordinary surveillance without producing that relation, while different imaging hardware could in principle preserve it \cite{moma_nauman}. Together, these counterfactuals distinguish changes in realization from changes to the dependency treated here as the operation.

AIrtist deliberately imposes a stronger representational constraint than a descriptive theory of installation would require: the structured dossier contains a single \texttt{artistic\_operation} field, and generation asks each candidate to identify one dominant operation. This is a search representation, not an ontological claim that a realized artwork possesses one objectively true operation. An installation may sustain several simultaneous or mutually irreducible relations, and different critical readings may foreground different ones. The computational requirement is narrower: during revision, AIrtist needs a current dependency against which a proposed change can be understood as preserving, strengthening, or replacing the artistic logic under development. Without such a conservation target, a dossier can become more elaborate while the relation that made the proposal worth developing drifts or disappears. The default is therefore an economy guardrail rather than a ban on complexity: a proposal may contain many mechanisms, relations, and effects, but the representation asks which dependency currently organizes them; complexity itself receives no bonus.

\subsection{A Bounded Working Model of Proposal Quality}
The argument so far concerns what an installation proposal needs to represent. It does not yet tell AIrtist how to search for a stronger proposal.
Installation theory motivates attention to situated space, material behavior, duration, spectatorship, and context. It does not imply AIrtist's ten computational dimensions, their decomposition, their use in ranking, or the precise search pressures encoded by the system.
Those are methodological choices.
AIrtist therefore operates under an explicit bounded surrogate of installation-proposal quality. It is a computational and curatorial hypothesis about properties that make the class of museum-installation proposals studied here worth developing.

Computational-creativity research provides a methodological precedent for making evaluative commitments explicit. Ritchie proposes observable empirical criteria for judging the behavior of creative programs, while Jordanous's SPECS procedure more directly begins by stating what creativity means for the particular system being evaluated and then deriving tests from that account \cite{ritchie2007,jordanous2012}. Following this methodological principle, AIrtist operationalizes its bounded surrogate through ten equally weighted dimensions, without claiming that these dimensions exhaust artistic quality. In the evaluated configuration, each dimension is constrained to the interval $[0,1]$, and their arithmetic mean forms the uniform aggregate used in quality-bearing comparison. This numeric structure is a search-and-ranking device, not a claim that artistic quality is naturally ten-dimensional or that exact semantic thresholds exist at 0 and 1. The dimensions function as bounded internal pressure tests and scoring constructs; proposal generators are explicitly instructed not to self-score or recite them as curatorial rhetoric. Table~\ref{tab:quality-commitments} gives qualitative low- and high-end anchors for all ten dimensions. The anchors summarize the direction of the implemented rubrics rather than defining deterministic cutoffs.
{\small
\setlength{\tabcolsep}{4pt}
\begin{longtable}{L{0.21\textwidth} L{0.33\textwidth} L{0.33\textwidth}}
\caption{Qualitative low- and high-end anchors for the ten proposal-quality dimensions.}\label{tab:quality-commitments}\\
\toprule
\textbf{Dimension} & \textbf{Low end} & \textbf{High end}\\\midrule
\endfirsthead
\multicolumn{3}{l}{\small\textit{Table~\thetable\ continued}}\\
\toprule
\textbf{Dimension} & \textbf{Low end} & \textbf{High end}\\\midrule
\endhead
\midrule
\multicolumn{3}{r}{\small\textit{Continued on next page}}\\
\endfoot
\bottomrule
\endlastfoot

Raw-prompt fidelity & Answers a safer adjacent theme or loses the brief's concrete pressure, stakes, explicit constraints, or other requirements. & Preserves the brief-specific pressure, stakes, constraints, and requirements closely enough that the proposal remains a response to this problem rather than a generic version of its topic.\\[0.18em]
Core-tension enactment & States or illustrates the brief's central tension in thesis-level prose or metaphor, while the installed form does little to make that tension happen. & Makes the brief's central tension structurally present in what the installation materially, spatially, perceptually, temporally, socially, or procedurally does.\\[0.18em]
Artistic-operation necessity & Specifies no clear operation, or relies on a generic or readily interchangeable relation whose substitution would leave the proposal's artistic logic largely intact. & Depends on an identifiable organizing operation whose removal or substitution would cause meaningful artistic loss.\\[0.18em]
Material necessity & Uses material or realization mainly as a replaceable carrier; a generic alternative would leave the operation substantially unchanged. & Depends on specific properties, behavior, process, history, or institutional relations of the realization; variation is compatible with high necessity when the constitutive property or rule is preserved.\\[0.18em]
Spatial encounter & Could be translated into a text, image, object, or generic display with little loss because spatial arrangement and duration do not materially alter the encounter. & Requires a concrete spatial-temporal relation in which position, access, distance, sequence, duration, scale, or another situated condition changes what the work makes available.\\[0.18em]
Visual encounter & Is perceptually generic, inert, or diagrammatic, or gains visual force mainly from detachable spectacle that is not necessary to the work. & Produces a memorable perceptual and spatial situation whose visual or material force follows from the installation's actual operation rather than replacing it.\\[0.18em]
Spectator specificity & Leaves the spectator as a generic viewer or participant whose position, attention, action, duration, access, or knowledge makes little difference. & Places the spectator in a precise and consequential relation in which position, attention, action or non-action, access, duration, visibility, knowledge, or relation affects the encounter.\\[0.18em]
Field distinctiveness & Repeats a familiar artistic format or trope with a new topic, material, style, or atmosphere while leaving its underlying operating logic largely unchanged. & Makes a specific structural transformation of a recognizable artistic format or trope; absolute novelty is not required.\\[0.18em]
Public-reception resilience & The most available public reading reduces the work to a familiar generic signal or format and largely exhausts its more specific artistic tension. & Simplified public readings remain possible, but they do not exhaust the installed relation or eliminate the more specific artistic pressure it produces.\\[0.18em]
Production/institutional viability & The central operation depends on major unacknowledged production or institutional requirements that make the proposal implausible under the stated commission conditions. & The central dependency can plausibly be developed within the stated institutional and production envelope, with ordinary later engineering or readiness work remaining addressable.\\
\end{longtable}
}

For recurring prompt-level guidance, AIrtist also uses a more compact five-principle quality contract covering brief-specific stakes, artistic-operation and form-concept necessity, visual-spatial identity, field-aware distinctiveness, and production/institutional viability. We use this coarser form as an engineering abstraction so shared generation and review prompts can carry common quality guidance without reproducing the full ten-dimensional rubric. It is not a second scoring model: AIrtist computes no five-dimensional aggregate, and the five principles are not a formal one-to-one partition of the ten dimensions.

Across the rubric, surface novelty, interactivity, technical sophistication, complexity, polish, and spectacle receive no independent bonus; they matter only insofar as they strengthen one of the dimensions below. The remainder of this subsection explains the ten dimensions and the distinctions among them.

\subsubsection{Raw-prompt fidelity and core-tension enactment}
These dimensions address a common language-model failure: producing a fluent work near the topic while escaping the actual problem.
\emph{Raw-prompt fidelity} asks whether the proposal preserves the concrete pressure, stakes, explicit constraints, and other requirements that make the brief specific. It is deliberately literal where the brief is literal: a proposal using cameras when cameras are prohibited should not recover merely because the result sounds sophisticated.

\emph{Core-tension enactment} is brief-relative: it asks whether the central problem or tension posed by the brief becomes structurally present in what the installation does rather than merely appearing in its language, imagery, or curatorial explanation. A brief about unequal waiting, for example, can mention delay, clocks, and inequality while constructing little more than a visual metaphor for time. Enactment asks whether inequality in waiting changes the proposed situation---who waits, for how long, under what fixed condition, and what becomes perceptible because those durations differ. The two scores can therefore diverge: fidelity asks whether the proposal remains inside the problem the artist gave us; enactment asks whether that problem becomes structurally present in what the installation does. \emph{Artistic-operation necessity}, introduced next, asks a different, proposal-relative question: whether the particular dependency chosen to organize the work is itself constitutive rather than interchangeable.

\subsubsection{Artistic-operation necessity and material necessity}
\emph{Artistic-operation necessity} first asks whether the proposal specifies a coherent, identifiable operation at all. Given such an operation, it asks whether that dependency is constitutive of the proposal rather than merely one interchangeable way of carrying the same artistic claim. A generic mechanism, decorative effect, or familiar metaphor can therefore score poorly even when it is described persuasively. At the high end, removing or substituting the dominant operation would cause meaningful artistic loss even if the topic, objects, or curatorial claim remained.

\emph{Material necessity} asks whether the proposal relies on a consequential property of its chosen material or physical realization system---its behavior, process, history, or institutional role---rather than using that material as an interchangeable visual sign. Necessity does not mean that one exact substance or fabrication method is irreplaceable: a substitution can preserve material necessity if it preserves the property or dependency on which the operation relies. Conversely, retaining the same nominal material does not make it necessary if none of its specific properties are consequential to the operation.

\subsubsection{Spatial encounter, visual encounter, and spectator specificity}
These three dimensions deliberately separate aspects that generative prose often bundles together as ``immersive,'' ``experiential,'' or ``engaging.''
\emph{Spatial encounter} asks whether the proposal establishes a necessary situation in space and time. Route and movement can matter, but spatial encounter is broader than circulation. A proposal may instead depend on a particular viewing position, a threshold or access condition, a controlled distance or visibility, a duration, or a site-bound material or atmospheric process. The question is what spatial-temporal arrangement must hold for the proposed encounter to occur.

\emph{Visual encounter} asks whether the proposal produces a specific and memorable perceptual situation before explanatory prose is supplied. It is not an independent reward for beauty, spectacle, or photogenicity. The implemented rubric does, however, treat press-image potential as one bounded consideration: a work may be visually strong while resisting complete photographic translation, provided that resistance follows from a specific and necessary encounter rather than from visual indeterminacy. Turrell is a useful limiting case because the apparent solidity of red light is visually forceful while remaining dependent on controlled light, darkness, chamber, and viewing position rather than on accumulated spectacle \cite{moma_turrell}.

\emph{Spectator specificity} asks how the spectator is positioned in the logic of the work: through position, attention, movement, action or non-action, access, duration, visibility, knowledge, or consequence. Specificity therefore does not require participation. As Table~\ref{tab:operational-readings} shows, the spectator may occupy a controlled viewing or listening position, move through a spatial relation, remove material, or causally alter a shared mechanism. What AIrtist rejects is the generic statement that ``the viewer interacts'' or ``the viewer reflects'' without specifying what that relation is materially, spatially, temporally, or institutionally contingent upon.

\subsubsection{Field distinctiveness and public-reception resilience}
\emph{Field distinctiveness} is relational rather than a demand for novelty ex nihilo. Bourdieu's account of cultural production treats artistic and literary positions as intelligible differentially, through their relations to other positions and position-takings in a field \cite{bourdieu1993}. Krauss challenges the avant-garde ideal of absolute originality by showing how claims to a new beginning coexist with structures of repetition and recurrence \cite{krauss1985}. Groys likewise treats newness as culturally relational: innovation revalues and recontextualizes what already exists in relation to an established cultural archive \cite{groys2014}. Bourriaud describes a historically more specific contemporary-art tendency in which artists work from pre-existing forms and produce singularity by reprogramming what is already available rather than beginning from a blank slate \cite{bourriaud2002}. For AIrtist, the useful premise is narrower: artistic distinctiveness need not require an unprecedented object, medium, or formal vocabulary; it can arise through a consequential transformation of an available artistic language, format, relation, or convention.

AIrtist therefore asks whether a proposal merely re-skins a recognizable artistic format or changes the relations through which that format operates. Gonzalez-Torres provides a concrete illustration within an established artistic language. Institutional accounts explicitly situate his candy works in relation to Minimalism, while emphasizing how visitor removal, changing quantity, and replaceability transform the assumptions of a stable, autonomous Minimalist object \cite{guggenheim_fgt_minimalism,fgt_ross}. The point is not that such transformation defines distinctiveness universally, but that difference can be located in what an inherited artistic form is made to do rather than in whether its component objects or materials have never appeared in art before.

There is an important epistemic limit to this criterion. AIrtist does not possess a complete map of contemporary art. Its field-context stage uses model-mediated recall of works, artists, formats, criticism, and neighboring contexts rather than retrieval from verified external sources. The resulting field context is therefore a working hypothesis about nearby artistic lines, useful for directing search but insufficient to establish an art-historical claim that a proposal is objectively unprecedented or distinct. In this paper, field distinctiveness means field-aware differentiation under the system's recalled context, not measured global novelty in contemporary art.

\emph{Public-reception resilience} is an AIrtist-specific proposal-level diagnostic rather than a construct derived from a general theory of audience reception. It asks whether a readily available generic framing captures almost everything the proposal actually does, or whether the installed relation retains consequential specificity that such a framing leaves unexplained. The criterion neither predicts how real audiences will interpret the work nor rewards opacity, difficulty, or resistance to popular reception for their own sake.

The distinction is visible in familiar surface descriptions. Gonzalez-Torres's work can be reduced to ``a pile of candy,'' yet that phrase leaves out the relation among removable material, changing quantity, spectator choice, and institutional maintenance \cite{fgt_ross}. Hamilton's \emph{the event of a thread} can be reduced to ``a room of swings,'' yet that description omits the shared mechanical coupling through which distributed riders collectively move a common cloth \cite{armory_hamilton}.

\subsubsection{Production and institutional viability}
AIrtist evaluates \emph{production/institutional viability} because its computational object is a commission proposal for a future work. In the evaluated configuration, the criterion is judged relative to the stated museum-production context, including the approximate USD~150,000 project envelope described in Sections~\ref{sec:architecture} and~\ref{sec:experimental-setup}. This should not be confused with the proposition that feasible art is better art. Deliberate impossibility, waste, fragility, institutional conflict, or excessive labor can be artistically meaningful; they can nevertheless lower this particular score when the proposed realization is evidently impossible, radically outside the commission envelope, or dependent on an unacknowledged production contradiction. Ordinary engineering work that remains plausibly addressable is not itself a failure. Viability therefore concerns the whole realization dependency rather than fabrication cost alone: if the artistic operation requires a maintenance rule, access to institutional infrastructure, permission, sustained labor, or a living system, the dossier should identify that dependency and make plausible how it can be supported under the stated commission conditions. Intentional difficulty can remain part of the proposition.

\subsubsection{Ethical and public-context diagnostics}\label{sec:ethics-public-context-diagnostics}
AIrtist does not define an eleventh ethics or public-context quality dimension. In the evaluated configuration, such concerns enter through the existing scoped mechanisms when they are relevant: Public Reception can diagnose reductive public framing; Production/Institutional review can identify consent, privacy, access, staffing, liability, or safety consequences; reviewers can pass cross-scope concerns through \texttt{scope\_handoff\_notes}; and explicit-constraint or severe-safety violations can affect eligibility. These routes keep responsibility-relevant problems visible without assigning them a separate scalar ethics score.

This separation should not be read as a claim that ethical responsibility is irrelevant to artistic practice, nor as an attempt to convert ethical virtue into an additional aesthetic score. Bishop argues directly that social and artistic judgments do not easily merge and may require different criteria, while Kester's dialogical aesthetics treats the ethical quality of participant relations---including reciprocal listening and openness to other participants---as constitutive of the artistic value of dialogical work \cite{bishop2012,kester2004}. AIrtist adopts neither account as a scoring theory; their relevance here is narrower. They motivate keeping responsibility concerns explicit without treating them as commensurable with the ten-dimensional artistic-quality vector.

\subsection{Why Proposal Improvement Is Non-Monotonic}
AIrtist is explicitly designed to improve proposals. The difficulty is not that artistic development lacks an evaluative objective altogether: in the experiments below, we can ask whether resulting proposals receive stronger independent holistic judgments. The difficulty is that the system cannot assume a reliable local gradient from a diagnosed weakness to holistic improvement. A valid diagnosis does not uniquely determine a valid repair. A critique can correctly identify a weakness while the most direct correction removes another relation on which the proposal's value depends. This makes local and holistic improvement non-equivalent. A revision can make fabrication easier while weakening the necessity of the artistic operation; make the intended meaning more explicit while eliminating an ambiguity that carried interpretive tension; add interaction while weakening a precise spectator relation; or strengthen the image while disconnecting it from the material or spatial logic that gave it meaning. In this sense, proposal improvement is non-monotonic: a locally desirable correction can reduce holistic quality. Review should therefore identify liabilities and candidate interventions without treating the obvious local fix as globally beneficial. In AIrtist, review evidence is converted into a local search hypothesis rather than an automatic rewrite: challengers are generated from the unchanged incumbent, and the incumbent remains eligible to survive if no challenger earns replacement.

One recurring case arises when a revision tries to clarify an apparently under-specified artistic relation. Eco's \textit{Open Work} offers an influential account of artistic structures that permit multiple realizations or interpretations without collapsing into arbitrariness, while Gaver, Beaver, and Benford argue in design that ambiguity can function as a resource for interpretation rather than merely as missing information \cite{eco1989,gaver2003}. The point for AIrtist is not that ambiguity is inherently valuable: incoherence and underspecification remain genuine weaknesses. An unresolved relation can nevertheless be productive when it structures what a spectator can perceive or infer. Making the intended meaning more explicit may remove accidental noise, but it can also eliminate that relation.

Second, engagement can conflict with spectator specificity. Bishop and Ranci\`ere give different reasons to reject a simple hierarchy in which converting spectators into visible actors automatically constitutes artistic progress \cite{bishop2012,ranciere2009}. A proposal may indeed be weak because the spectator relation is generic or inert, but adding visitor input does not by itself repair that weakness. It can increase observable activity while replacing a precise relation of attention, distance, delay, access, or non-action with generic interaction. The relevant question is whether the intervention strengthens the proposal's artistic operation and spectator relation, not whether the spectator is made to do more.

\subsection{Maintaining a Sampled Possibility Set}\label{sec:sampled-set}
The same uncertainty has a second consequence at the level of the search population. If a proposed repair is not guaranteed to improve its lineage, and different lineages can preserve different strengths, ideation should not collapse immediately to a single answer.
Computational-creativity research describes creativity in terms of exploring and transforming spaces of possibilities rather than producing one isolated artifact \cite{boden1998,boden2004,wiggins2006}.
Large language models make the tension especially visible. Generating five fluent proposals does not guarantee five serious directions. A model can repeatedly vary the same metaphor, object type, interaction format, or rhetorical framing while changing vocabulary.
For the intended use case, AIrtist therefore keeps five proposal lineages alive and returns all five surviving dossiers to the artist. We call this finite population the sampled possibility set.
The phrase is deliberately modest. Five proposals are not the possibility space of contemporary art, do not exhaust the generative model, and are not claimed to be the optimal search width. They are the alternatives the system has actually constructed and can therefore expose to a user and evaluate.

Keeping several lineages also separates two questions that a winner-only view would conflate: how strong is the retained set, and how well does the terminal ranker identify its strongest member? A system can construct a strong set yet rank it poorly, while retaining several incompatible serious directions also leaves those alternatives available for later artist selection.

Maintaining several candidates should not itself be read as evidence of artistic diversity. Five proposals may still cluster around the same operation, material strategy, or format, while a broader set may nevertheless be weak. The present experiment therefore evaluates sampled-set quality separately from breadth and does not infer diversity from branch count or from the existence of five outputs.

\section{Related Work and Positioning}\label{sec:related-work}
The term concept denotes different objects across the literatures adjacent to this work. In image generation, it can mean an object category or semantic attribute; in professional concept design, it often denotes a visual direction for a character, environment, or product. Here, concept development refers to the formation of the artistic proposition of a work: what the installation does, and how its material, spatial, spectator, historical, and institutional relations constitute that proposition. This distinction is important because recent AI systems already support sophisticated ideation and generation but usually target a different creative object.

We review three relevant lines of work. Contemporary-art practice shows generative systems moving upstream from artifact production toward artistic dialogue and the conception of possible works. Research on AI-assisted ideation establishes structured exploration and iterative development as computational problems in adjacent domains. Agentic and language-mediated optimization systems further provide mature mechanisms for critique, directed search, branching, and selection. Together, these literatures motivate the task studied here while leaving the early development of a contemporary-artwork proposition largely unformalized as an evaluated computational problem.

\subsection{AI in Contemporary-Art Practice}
Contemporary-art practice has already begun to move generative AI upstream from the production of finished images into the formation of possible artworks. Agnieszka Kurant's Errorism (2021) provides a particularly direct precedent. GPT-2 and GPT-3 were trained on descriptions of Kurant's previous works and her essays and used to generate descriptions of conceptual works that she had never made but could potentially create; Kurant subsequently visualized this speculative material as holographic animations \cite{kurant2021errorism}. The significance of Errorism for the present work is not simply that an artist used a language model. The model operates at a moment when a future artwork is still being articulated: it extrapolates possible works from an existing artistic practice rather than merely rendering a specification supplied by the artist.

Other recent practices extend this relation between generative systems and artistic conception. In Alexander Reben's I'm Not A Painter (2022), a custom neural network and GPT-3 generate descriptions of nonexistent artworks; Reben curates these outputs, passes selected descriptions through text-to-image systems such as DALL-E 2, and selects images for physical realization \cite{reben2022notpainter}. Jonas Lund describes the works in In the Middle of Nowhere (2023) as having been conceptualized and produced through extended conversations with ChatGPT \cite{lund2023middle}. Such projects make language models part of a process of proposing, negotiating, and selecting possible works, rather than using them solely as image-making tools.

By 2024, related practices were also appearing as persistent, artist-specific systems. Cai Guo-Qiang's cAI is a custom multimodal model that learns from Cai's artworks, archives, and interests and is positioned by his studio as a partner for dialogue and collaboration \cite{cai2023cai}. cAI participated in the conception and choreography of the Getty-commissioned WE ARE (2024) \cite{getty2024weare}. Anicka Yi's Emptiness project similarly uses an algorithm trained on years of her studio's output as a ``digital twin'' of her practice \cite{yi2024leeum}. Holly Herndon and Mat Dryhurst's The Call (2024--25) makes another aspect of this shift explicit by treating the construction of vocal datasets, governance frameworks, and choral AI models as part of artmaking itself \cite{herndon2024call}.

These practices make the motivating use case for AIrtist substantially less speculative. Established artists are already allowing generative systems to propose possible works, participate in artistic direction, and develop persistent computational counterparts to their practices. At the same time, these are artist-specific procedures.
Their systems are embedded in a particular oeuvre, studio process, exhibition, or authored experiment; they are not intended to accept an unfamiliar artistic problem and systematically develop several responses to it.

Recent empirical studies of artists working with generative AI further emphasize the continuing role of the artist within such processes. A preregistered experiment with professional visual artists shows that artistic expertise remains consequential when working with text-to-image AI \cite{eisenmann2026expertise}, while qualitative work with contemporary artists characterizes human--AI co-creativity as a sustained, relational process shaped by artistic intuition, control, and adaptation to a system's affordances \cite{rozental2026neither}. Such findings motivate treating AIrtist as one bounded computational component of a larger artistic process: the artist supplies the problem and remains responsible for subsequent artistic development, while the present system investigates what computational support can contribute between those stages.

A small number of computational-art projects have also begun to place LLM agents inside contemporary-art discourse. Artism, for example, combines a simulated social network of virtual artist agents with a system that recombines fragments of contemporary-art discourse into synthetic movements, visualizations, and criticism. Its purpose is primarily the simulation and critique of patterned artistic production rather than development of an artist-authored project, and the reported evidence is a preliminary case study rather than a controlled test of artwork concept development \cite{liu2025artism}.

\subsection{AI-Assisted Ideation and Design-Space Exploration}
Early-stage ideation is considerably more mature as a computational problem in adjacent creative and professional domains. AIdeation, for example, supports professional concept designers in film, television, and games through brainstorming, reference exploration, and recombination. Its development is grounded in a formative study with 12 professional designers and evaluated through a controlled study with 16 professionals and a subsequent deployment in four studios \cite{wang2025aideation}. The work provides direct evidence that generative systems can usefully intervene before a visual design has stabilized rather than merely execute a completed specification. CoExploreDS, in turn, addresses a related property of ill-defined design problems: problem formulation and solution development can co-evolve. The system represents emerging problems and candidate solutions explicitly and uses multiple reasoning modes to propose further directions \cite{chen2025coexploreds}. Its relevance to AIrtist lies in treating the structured exploration of an evolving creative state as an explicit computational design problem.

Research ideation offers an autonomous analogue. ResearchAgent decomposes scientific ideation into literature-grounded problem identification, method and experiment generation, review, and iterative revision \cite{baek2025researchagent}. The AI co-scientist similarly maintains and develops multiple hypotheses through generation, reflection, ranking, evolution, and meta-review \cite{gottweis2025coscientist}. Si et al., comparing LLM-generated research ideas with ideas written and blindly reviewed by more than one hundred NLP researchers, further show that idea generation and idea evaluation need not improve together: their agent produces ideas judged more novel on average while exposing failures in self-evaluation and a lack of diversity \cite{si2025ideas}.

These systems establish that AI-assisted ideation, structured exploration, multi-candidate development, and iterative criticism are not new in themselves. The distinction in AIrtist concerns the state being developed. Visual concept design typically develops visual directions toward production; product design typically works toward functional solutions; research ideation develops hypotheses and experimental plans. In contemporary-art concept development, changing a material relation, spatial arrangement, spectator position, or institutional procedure can change the identity of the proposed work itself. This motivates the domain representation introduced in Section~\ref{sec:representation} rather than treating the task as generic brainstorming with an art-themed prompt.

A complementary body of work also cautions that generative assistance does not necessarily broaden exploration. Controlled studies report stronger fixation under exposure to generated visual examples \cite{wadinambiarachchi2024fixation}, greater semantic similarity across LLM-assisted ideators \cite{anderson2024homogenization}, and improvements to individual outputs accompanied by reductions in collective diversity \cite{doshi2024creativity}. Recent work on multi-agent ideation likewise shows that denser interaction and larger groups can produce diminishing diversity returns and premature convergence rather than broader exploration \cite{chen2026diversity}. These findings make the existence of multiple candidates a poor proxy for the quality or breadth of the resulting possibility field.

\subsection{Agentic Revision, Search, and Selection}
Iterative critique, role specialization, and selection are established components of current agentic systems. ResearchAgent uses collaborative reviewing agents before revising scientific ideas \cite{baek2025researchagent}, while the AI co-scientist combines reflection and evolutionary development with tournament-based ranking among hypotheses \cite{gottweis2025coscientist}. More general inference-time methods such as Self-Refine and Tree of Thoughts replace a single completion with iterative feedback or exploration over multiple candidate reasoning states \cite{madaan2023selfrefine,yao2023tot}.

A related line of work makes the search interpretation more explicit by using language-model feedback or generation as an optimization operator over discrete variables. ProTeGi converts natural-language critiques into textual ``gradients'' that direct subsequent prompt edits, with beam search and bandit selection retaining promising candidates \cite{pryzant2023protegi}. TextGrad generalizes this idea by propagating LLM-generated feedback through compound systems to update textual or structured variables \cite{yuksekgonul2025textgrad}. Complementary gradient-free approaches search by generating and evaluating discrete candidates: OPRO conditions new solutions on previously evaluated solutions and their objective values \cite{yang2024opro}, while EvoPrompt combines LLM generation with evolutionary operators and development-set fitness \cite{guo2024evoprompt}. These methods establish language-mediated optimization as a general mechanism for directing search without analytic gradients.

Role-specialized refinement also appears in creative-generation systems. CREA, for example, coordinates Creative Director, Prompt Architect, Art Critic, and Refinement Strategist agents for creative image editing and generation. Its task remains explicitly image-level: the system transforms or generates visual content, and its critic evaluates rendered images against generic creativity dimensions before further regeneration \cite{venkatesh2025crea}. CREA therefore provides a precedent for role-specialized multi-agent refinement at the image level, rather than for the development of an artwork proposition.

AIrtist builds on these ideas but changes the relation between evaluation and revision. In canonical iterative-refinement methods such as Self-Refine and ResearchAgent, feedback directly conditions a revised successor \cite{madaan2023selfrefine,baek2025researchagent}. Textual-gradient methods make that relation still more explicit by treating critique as directional information for updating an optimizable variable \cite{pryzant2023protegi,yuksekgonul2025textgrad}, while gradient-free optimizers generate further candidates from previously evaluated solutions or population-level fitness \cite{yang2024opro,guo2024evoprompt}. In the artistic task studied here, however, a valid diagnosis does not uniquely determine a beneficial direction of change. A repair can resolve the identified weakness while damaging another material, spatial, spectator, or conceptual relation on which the proposal depends. Review evidence is therefore not treated as a direct corrective instruction or as an estimate of a descent direction. Instead, it is compressed into a local search hypothesis: what gives the incumbent its strongest identity, what most needs intervention, which familiar operating logic should be left behind, and what forms of repair should not count as progress. Focused and Structural challengers are generated independently from the same unchanged parent, while the incumbent remains eligible to survive. The held-out evaluation criterion is likewise used to measure resulting proposals rather than supplied to the development process as an optimization signal. AIrtist therefore treats artistic development as structured search over discrete proposal states, but without assuming that critique provides a reliable local gradient from diagnosed weakness to holistic improvement. This yields a different empirical question from ordinary endpoint refinement or objective-driven optimization: when the system elects to transform an artistic proposal, is the adopted intervention preferable to the exact state it was intended to improve? Exact-parent comparison makes this directly observable.

\subsection{Positioning AIrtist}
The preceding literature leaves a specific task gap. Contemporary-art practice already demonstrates language models and other generative systems participating upstream of final realization, including the proposal of hypothetical artworks and ongoing artist-specific computational collaborators. Adjacent computational research already provides sophisticated methods for ideation, structured exploration, language-mediated optimization, critique, revision, and ranking. Yet across the systems and documented artistic practices reviewed here, we did not identify an evaluated general-purpose system designed specifically to take a previously unseen, under-specified artist-authored contemporary-art installation brief and develop multiple project hypotheses for what the artwork itself could become. AIrtist targets this gap: its outputs are not image concepts or thematic suggestions, but project hypotheses articulating an artistic operation with its material and spatial realization, spectator relation, field positioning, and institutional conditions.

\section{AIrtist: An Agentic Architecture for Installation Concept Development}\label{sec:architecture}
AIrtist takes a single artist-authored brief and develops five installation dossiers in parallel. After one generic self-refinement pass, the five proposals become incumbents of persistent proposal lineages. Rather than rewriting each proposal in place, AIrtist reviews the incumbent, compresses diagnostic evidence into a local search hypothesis, generates two challengers independently from the unchanged parent, and allows the incumbent to survive if neither challenger earns replacement. One state survives each lineage; only then does a separate terminal ranker order the five survivors. In the evaluated configuration, the artist supplies no intermediate feedback: proposal construction, review, branching, competition, and ranking all take place internally after the brief is submitted. The final output is a ranked set of five developed dossiers intended as starting points for subsequent artistic development rather than finished artworks.

The architecture therefore keeps proposal state distinct from diagnostic evidence and from the local search hypothesis derived from that evidence. For each lineage, opportunity synthesis records the local search hypothesis in a concrete opportunity memo that is passed to both challenger generators:
\[
\begin{aligned}
\text{proposal state}
&\xrightarrow{\text{specialized review}}
\text{diagnostic evidence}\\
&\xrightarrow{\text{opportunity synthesis}}
\text{opportunity memo}\\
&\xrightarrow{\text{focused / structural}}
\text{challenger dossiers}.
\end{aligned}
\]
A review is not itself a revision instruction. An opportunity memo is not a revised proposal. And a generated challenger does not automatically replace its parent.

\begin{figure}[!tbp]\centering\includegraphics[width=\linewidth]{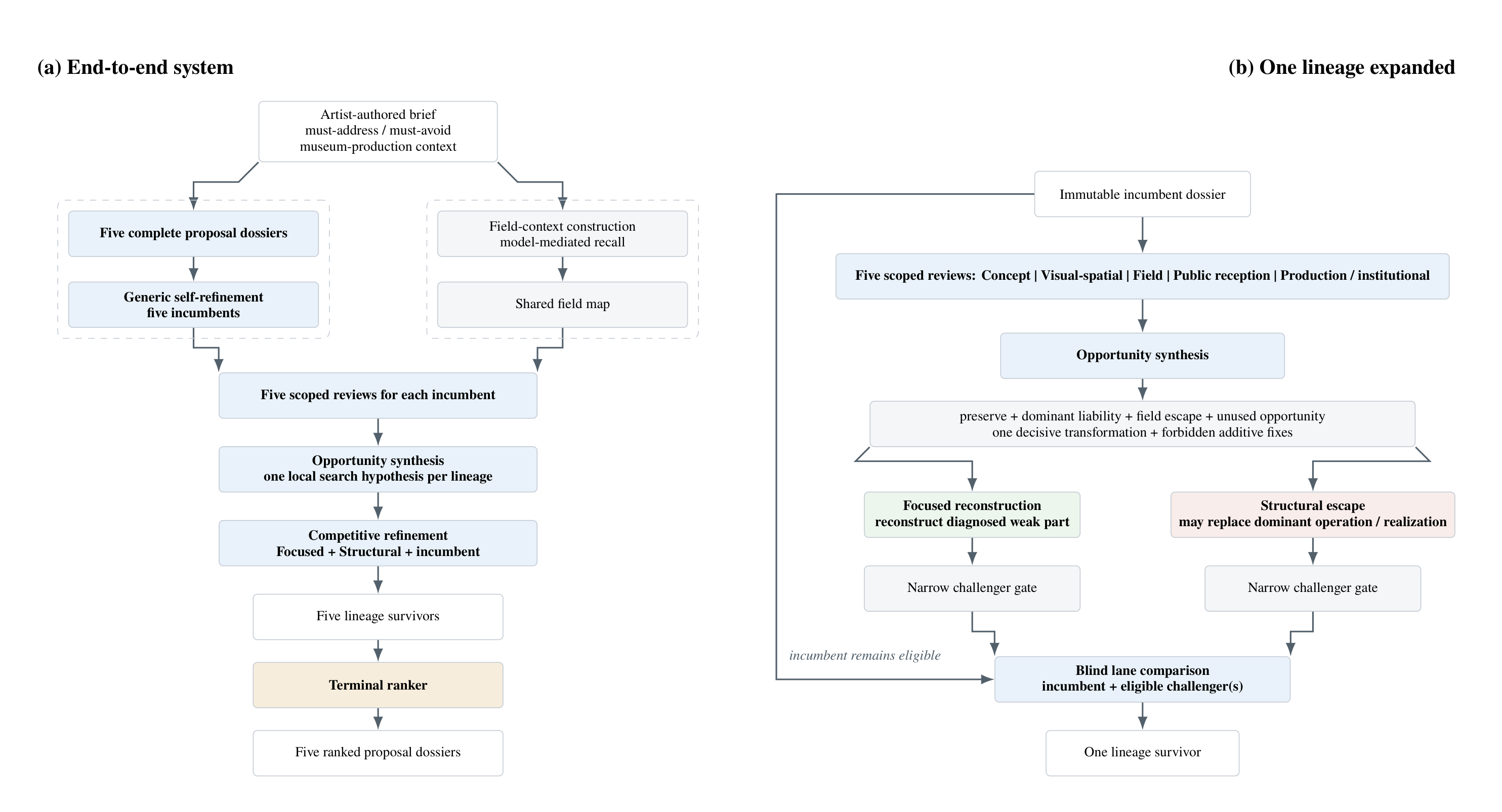}\caption{AIrtist architecture. (a) End-to-end flow from one artist-authored brief to five ranked proposal dossiers. Proposal-state construction and field-context construction are initially separate. The schematic shows the reviewer-facing field map; opportunity synthesis additionally receives field insights, and together these form the shared field context described in Section~\ref{sec:architecture-initializing}. (b) One lineage expanded. Reviews produce diagnostic evidence; opportunity synthesis compresses it into one local search hypothesis; Focused and Structural challengers are independently generated from the unchanged parent. Only challengers are gated. The incumbent bypasses the gate, remains eligible, and competes with all eligible challengers in the blind lane comparison. The terminal ranker is a separate stage over the five lineage survivors.}\label{fig:architecture}\end{figure}

Figure~\ref{fig:architecture} summarizes the end-to-end architecture. Proposal construction and field-context construction begin as separate streams. They first meet during specialized review; opportunity synthesis then receives the resulting review packets together with the field map and field insights. Competitive refinement then proceeds independently across five lineages before a separate terminal ranking stage orders the five surviving dossiers.
Table~\ref{tab:stage-interfaces} makes the execution scope explicit at each interface. ``Principal output'' denotes the object passed forward conceptually rather than every piece of provenance or runtime metadata.
\begin{table}[ht]\centering\footnotesize\caption{Stage interfaces and execution scope in AIrtist.}\label{tab:stage-interfaces}
\begin{tabularx}{\textwidth}{L{0.18\textwidth} L{0.16\textwidth} Y Y}\toprule
\textbf{Stage} & \textbf{Scope} & \textbf{Principal input} & \textbf{Principal output}\\\midrule
Initial proposal construction & Once per brief & Brief contract + shared quality/production guidance & Five complete installation dossiers\\
Generic self-refinement & Once per brief (batched) & Five initial dossiers + brief/constraints & Five self-refined incumbents (5$\rightarrow$5)\\
Field recall + synthesis & Once per brief & Brief contract & One shared field context for all five lineages\\
Specialized review & Five reviewer scopes across five incumbents & Incumbents + brief + field map + reviewer scope & Five packets per lineage; 25 packets total\\
Opportunity synthesis & Once per lineage ($\times5$) & One incumbent + its five review packets + shared field context & One opportunity memo per lineage\\
Challenger generation & Twice per lineage ($\times10$) & Same incumbent + same memo + brief/constraints + mode & Two complete challenger dossiers per lineage\\
Challenger eligibility & Once per challenger ($\times10$) & Incumbent + challenger + brief/constraints & One eligibility decision per challenger\\
Lane comparison & Once per lineage ($\times5$) & Incumbent + zero, one, or two eligible challengers & One survivor per lineage; five total\\
Terminal ranking & Once per brief over five survivors & Five survivors + brief/constraints & Pointwise screen, finalist comparison, and total ordering of all five\\
\bottomrule\end{tabularx}\end{table}

\subsection{Input and Persistent Proposal State}
\begin{samepage}
\subsubsection{Artist brief and commissioning context}
The input to AIrtist is a partially specified artistic problem rather than a request for a finished artwork. The intended user is an artist who has a rough direction, knows some conditions that must remain active, and may also know solution families or mechanisms that should explicitly be avoided, but does not yet know what form the installation should take.
AIrtist treats three elements as authoritative:
\begin{itemize}[nosep]
\item \texttt{brief\_text}: the free-text artistic problem or direction;
\item \texttt{must\_address}: explicit conditions that a valid proposal must continue to address;
\item \texttt{must\_avoid}: explicit solution families or mechanisms that a valid proposal must not use.
\end{itemize}
\end{samepage}
A \texttt{must\_address} condition keeps a specified tension or relation active rather than allowing the system to substitute an easier neighboring theme. A \texttt{must\_avoid} condition removes an inadmissible route without prescribing what should replace it.

Brief 035 provides a concrete example. Its free-text brief asks for a work about public shame that avoids mirrors, surveillance imagery, exposed bodies, and moral theater while giving passersby a precise relation to what is withheld. The corresponding \texttt{must\_address} condition is ``public shame through a precise passerby relation and withholding,'' while \texttt{must\_avoid} prohibits mirrors, cameras, humiliation performance, and moralizing text. Thus the brief preserves the central artistic pressure and rules out several familiar mechanisms without specifying a replacement medium or form.

The evaluated task assumes a temporary or medium-duration contemporary-art museum commission. Proposals are developed for museum-controlled settings such as galleries, foyers, thresholds, circulation areas, stairwells, entrance zones, or service-adjacent spaces. The shared production context assumes an approximate USD 150,000 project envelope covering project-specific fabrication, materials and equipment, specialist engineering and temporary technical labor, installation and deinstallation, safety measures, maintenance requirements, project-specific staffing, and contingency. As Section~\ref{sec:representation} emphasized, this envelope is a reasoning context for a textual commission hypothesis, not validated engineering or fabrication.

Together, the brief contract and shared commissioning context define the search problem: what artistic pressure must remain active, which solutions are inadmissible, and within what institutional conditions the proposal must function. They do not prescribe a medium, object type, interaction model, or artistic style.

\subsubsection{The installation dossier as persistent authored state}
The object manipulated by AIrtist is a structured installation dossier: the persistent authored state of one proposal lineage. Reviews, field evidence, and opportunity memos are derived from or attached to this state; they do not silently rewrite it. Each challenger is generated from an immutable copy of the incumbent dossier, and a selected challenger becomes the next authored state in that lineage with an explicit parent relation. Table~\ref{tab:dossier-fields} lists the 11 authored fields that constitute the dossier.
\begin{table}[H]\centering\scriptsize\caption{Exact fields of the installation dossier.}\label{tab:dossier-fields}
\begin{tabularx}{\textwidth}{L{0.21\textwidth} Y}\toprule\textbf{Dossier field} & \textbf{What it represents}\\\midrule
\texttt{title} & A working identifier for the proposal. It may contribute to framing but is not itself treated as an artistic operation or quality dimension.\\
\texttt{artistic\_thesis} & What the work proposes, tests, places under pressure, or asks us to encounter. In Section~\ref{sec:representation} terminology, the dossier's concise articulation of artistic stakes.\\
\texttt{artistic\_operation} & The dominant action or dependency through which the installation enacts the thesis rather than merely stating it.\\
\texttt{concept\_description} & An integrative description connecting thesis, operation, visual/spatial/material realization, spectator relation, and institutional situation.\\
\texttt{visual\_logic} & What is concretely visible or perceptible: dominant image or material presence, scale, silhouette, surface, light, color, texture, and viewing conditions.\\
\texttt{spatial\_logic} & How route, position, access, distance, sequence, threshold, orientation, concealment, visibility, waiting, and bodily movement organize the installation.\\
\texttt{material\_logic} & What materials, media, processes, absences, or realization rules physically, temporally, historically, socially, or institutionally do; which properties are constitutive and which may vary.\\
\texttt{spectator\_encounter} & The spectator's position, attention, movement, action or non-action, access, duration, visibility, knowledge, and consequence within the installation.\\
\texttt{difference\_from\_field} & The proposal's own hypothesis about how it differs from nearby artistic formats or precedents; not independent evidence of art-historical novelty.\\
\texttt{risks\_\allowbreak and\_\allowbreak failure\_\allowbreak modes} & The proposal's own account of how the work could become generic, decorative, gimmicky, incoherent, didactic, technically fragile, or otherwise lose artistic pressure.\\
\texttt{institutional\_\allowbreak feasibility} & Site, staffing, maintenance, accessibility, safety, permissions, liability, equipment, construction, and production dependencies required for the commission hypothesis to operate.\\
\bottomrule\end{tabularx}\end{table}

Three distinctions are particularly important downstream. \texttt{difference\_\allowbreak from\_\allowbreak field} is the candidate's own positioning hypothesis and should not be confused with the independently constructed field context described in Section~\ref{sec:architecture-initializing}. \texttt{risks\_\allowbreak and\_\allowbreak failure\_\allowbreak modes} is the proposal's own anticipation of failure, not evidence produced by the later specialized reviewers. \texttt{institutional\_\allowbreak feasibility} is likewise the candidate's realization hypothesis; it is later pressure-tested by the separate Production/Institutional reviewer.

Section~\ref{sec:representation} defines the conceptual role of artistic operation and the relationship among stakes, operation, and realization. The dossier keeps these aspects explicit enough for later agents to diagnose them separately. A compelling thesis can coexist with arbitrary spatial logic; a visually specific proposal can use interchangeable material; a materially interesting object can establish no precise spectator relation. Keeping the authored fields separate allows the system to ask what should remain invariant and what can be reconstructed.

\subsection{Initializing Search: Five Proposal Lineages and a Shared Field Context}\label{sec:architecture-initializing}
AIrtist prepares two inputs for specialized development: five self-refined proposal incumbents and a shared hypothesis about the artistic field surrounding the brief. The two are constructed separately and meet only once specialized development begins.

AIrtist deliberately separates initial proposal formation from explicit field contextualization. The five initial proposals and their generic self-refinement receive the brief, explicit constraints, and general installation-quality guidance, but not the separately synthesized field map. This keeps field context from conditioning initial proposal generation and instead gives it a contrastive role once concrete proposal states exist. Once a concrete incumbent exists, the system can ask which familiar artistic logic it reproduces, which nearby convention it leans on, and where a meaningful departure from that specific proposal might lie.

The ordering also limits the authority granted to model-recalled field knowledge. AIrtist's field map is a partial and contestable hypothesis about the surrounding artistic field, not a complete account of contemporary art. If that map conditioned proposal generation from the outset, its omissions and framing choices could pre-structure the entire initial possibility set. AIrtist instead allows several directions to form first and then uses field context to pressure, differentiate, or redirect them. In this respect, field grounding plays a different epistemic role from prior literature in scientific ideation: scientific prior work can provide factual evidence and novelty constraints that appropriately precede hypothesis generation, whereas AIrtist treats its reconstructed artistic field as critical context to be applied to proposals rather than as the space from which proposals must be derived.

This ordering also creates a common pre-development foundation for the main control comparison: AIrtist and the M5 control begin from the same five self-refined parents. They diverge only afterward, when AIrtist applies the full structured-development package---including explicit field grounding, specialized review, opportunity synthesis, and differentiated challenger roles---while M5 develops those parents through matched generic self-refinement without synthesized field context.

\subsubsection{Five proposal lineages}
The first stream produces five complete installation dossiers in one batched generation. Each should constitute a distinct proposal rather than a continuation or paraphrase of another.
Each dossier then undergoes one generic self-refinement pass. The pass may revise any authored dossier field while preserving the underlying proposal and strengthening brief fidelity, operation-realization coherence, spatial and material specificity, spectator encounter, and plausible museum realization.
Initial proposal construction and this generic self-refinement already operate under installation-specific quality guidance. They do not yet receive the shared field context or specialized review packets introduced below.

All five self-refined proposals are retained. They become five incumbents, one per persistent lineage.
AIrtist therefore does not select a single concept and recursively improve it. It begins specialized search with five complete hypotheses whose histories remain independent.

\subsubsection{Field-context construction}
In parallel, AIrtist constructs contextual evidence intended to help later stages recognize familiar artistic solution patterns and possible routes away from them. This stage is model-mediated recall rather than provenance-bearing retrieval: it does not query verified external sources. Recalled artworks, artists, art writing, and neighboring material outside art serve as associative evidence for search and must not be interpreted as proof that a proposal is globally novel in contemporary art. The recall process covers four complementary source types: concrete artworks; artists and collectives; art writing such as criticism, catalogues, interviews, and exhibition discourse; and relevant material outside art, including cultural, historical, spatial, legal, technical, or social contexts. In the evaluated configuration these are soft-targeted at about 7, 4, 4, and 3 items respectively, with hard caps of 10 artworks, 10 artists or collectives, 8 art-writing items, and 8 outside-art resources. Relevance is deliberately broader than topical similarity: a reference may matter because of material behavior, image logic, object presence, atmosphere, spectator position, temporal structure, institutional relation, bodily scale, sound, stillness, fiction, or another transferable pressure.

The raw recalled material is heterogeneous and often redundant. Passing it unchanged to every downstream agent would lengthen prompts and require each agent to reconstruct the same distinctions independently. AIrtist therefore inserts a synthesis step that compresses the evidence into a shared field context: a four-part field map plus a separate set of evidence-linked field insights. For concreteness, the examples below are shortened from the field context generated for Brief 035; they illustrate the type of cue rather than verified art-historical claims.
\begin{itemize}[nosep]
\item \texttt{nearby\_lines}: labels synthesized from the recalled material for nearby artistic lines, recurring problem-formats, or contextual practices against which a proposal may be positioned; e.g., ``bureaucratic waiting-room interventions.''
\item \texttt{overused\_formats}: familiar formats whose default use risks becoming generic or substitutable, without making the format itself forbidden; e.g., ``literal waiting lines as a simple critique of bureaucracy.''
\item \texttt{productive\_differences}: tensions or axes that can open a meaningfully different search direction rather than naming a ready-made medium or installation idea; e.g., ``auditory presence vs visual absence.''
\item \texttt{taboo\_zones}: artistic, ethical, institutional, or affective danger zones that should be recognized but do not become new hard constraints; e.g., ``turning shame into spectacle through voyeuristic exposure.''
\item \texttt{field\_insights}: evidence-linked lessons about what the recalled field may teach this project. Each insight records a claim, the evidence-item IDs supporting it, a project-level implication, and optionally a caution. For Brief 035, for example, an insight linked to a recalled item about Lawrence Abu Hamdan suggests that withholding visual cues while modulating sound may create the pressure of being heard but unseen, with a caution against collapsing that relation into literal surveillance.
\end{itemize}
\looseness=-1
The first four lists constitute the field map; \texttt{field\_insights} is a separate synthesis output. Together they form the shared field context constructed once per brief. Specialized reviewers receive a compact field-map representation relevant to their diagnostic work, while opportunity synthesis receives the field map together with the field insights. These objects remain search hypotheses: \texttt{overused\_formats} does not prohibit a medium, \texttt{taboo\_zones} does not add new \texttt{must\_avoid} constraints, and \texttt{field\_insights} does not certify art-historical facts. Evidence IDs provide traceability to the model-recalled evidence pack, not verified art-historical \mbox{provenance}.

\subsection{Specialized Multi-Agent Review: Diagnosis as Evidence}\label{sec:specialized-review}
An installation dossier can fail in several distinct ways.
A compelling proposition may remain spatially arbitrary. A precise spatial situation may rely on an interchangeable material. An otherwise coherent work may reproduce a familiar artistic format. Its most available public reading may flatten it into a generic signal or familiar format. Or its operation may depend on hidden staffing, inaccessible circulation, or an unsafe physical mechanism.
AIrtist therefore reviews each incumbent through five deliberately scoped diagnostic agents, summarized in Table~\ref{tab:review-agents}.
The split is not intended to simulate a curatorial committee voting on artistic value. It decomposes AIrtist's ten-dimensional internal quality surrogate from Section~\ref{sec:representation} into non-overlapping diagnostic ownership.

\begin{table}[ht]\centering\scriptsize\caption{Review agents and ownership of the internal surrogate.}\label{tab:review-agents}
\begin{tabularx}{\textwidth}{L{0.16\textwidth} L{0.29\textwidth} Y}\toprule\textbf{Reviewer} & \textbf{Owned internal dimensions} & \textbf{Primary diagnostic question}\\\midrule
Concept & raw-prompt fidelity; core-tension enactment; artistic-operation necessity; material necessity & Does the proposal enact the brief through one necessary dominant operation, or could its form be replaced without substantial artistic loss?\\
Visual-Spatial & spatial encounter; visual encounter; spectator specificity & What does a spectator concretely see, occupy, cross, wait for, avoid, or experience, and how do position and duration change that encounter?\\
Field & field distinctiveness & Under the model's recalled field context, does the proposal transform a nearby artistic logic or merely reproduce an available format?\\
Public-Reception & public-reception resilience & What readily available public reading could flatten the proposal into a generic signal or familiar format and exhaust its more specific artistic tension?\\
Production/Institutional & production/institutional viability & Can the stated artistic relation plausibly operate with respect to fabrication, safety, accessibility, maintenance, staffing, permissions, liability, and the shared production envelope?\\
\bottomrule\end{tabularx}\end{table}

\subsubsection{Review packet interface}
For each incumbent, every specialized reviewer receives (1) the authored dossier, (2) the original brief and explicit constraints, (3) compact shared field evidence relevant to its scope, and (4) reviewer-specific scope instructions. The reviewer does not rewrite the dossier; it returns one scoped review packet.

The packet records \texttt{strengths} (one or two in-scope properties worth preserving), \texttt{failures} (up to two branch-specific defects, ordered by importance), and \texttt{revision\_demands} (up to two repairs tied to those defects). A valid review may contain no \texttt{failures}, in which case it also contains no \texttt{revision\_demands}. The nested \texttt{numeric\_scores} object contains three separate diagnostic scalars in $[0,1]$: \texttt{severity}, \texttt{repairability}, and \texttt{confidence}. Severity summarizes the reviewer's most consequential in-scope weakness rather than averaging all listed failures: 0 denotes no significant in-scope problem, 0.5 a meaningful but repairable concern, and 1 a severe critical liability. Repairability ranges from 0 when the weakness cannot be repaired without replacing the branch, through 0.5 for substantial redesign, to 1 when it can be repaired while preserving the branch's core operation. Confidence ranges from low (0), through moderate (0.5), to high (1) confidence in the diagnosis. Finally, \texttt{scope\_handoff\_notes} records important issues noticed outside the reviewer's assigned scope. Such notes are carried forward as cross-scope evidence but are not counted as that reviewer's own failures or revision demands.

The Production/Institutional reviewer additionally returns a production-envelope assessment against the shared approximately USD~150,000 museum-production envelope. The assessment records budget fit, major cost drivers, project-specific staffing, major equipment or construction, recurring operational burdens, and a rationale. If the dossier does not provide enough production detail for a reasoned assessment, the reviewer may return no assessment; this sufficiency judgment is made by the model rather than by a deterministic threshold.

These numeric diagnostics are available to opportunity synthesis as part of the review packet, but they are not votes, are not averaged across reviewers, and are not used directly for gating or ranking. The primary review evidence remains the scoped strengths, failures, and revision demands; the numerical fields summarize each reviewer's diagnosis within its restricted responsibility. Review therefore produces evidence for the next search step, not five pass/fail judgments and not five competing rewrites.

\noindent\textbf{Running example: \emph{Delayed Projection} (Brief 035).}
As in the Brief 035 input example above, the brief asks for a work about public shame while explicitly excluding cameras, mirrors, humiliation performance, and moralizing text. The incumbent \emph{Delayed Projection} nevertheless depends on live capture: infrared cameras record visitors, a media server buffers the footage for ten minutes, and processed silhouettes are projected onto a semi-transparent scrim. A new visitor therefore encounters traces of people who occupied the same space earlier but are no longer physically present.

The five packets expose different aspects of the same proposal. The Concept reviewer treats the delayed, absent audience as a genuine strength but records the cameras as a direct \texttt{must\_avoid} violation and demands a non-recording replacement. The Visual-Spatial reviewer finds the delayed silhouettes and room-dividing scrim strong within its perceptual-spatial scope and records no in-scope failure. The Field reviewer likewise records no field-distinctiveness failure: it treats temporal displacement as a meaningful difference from nearby surveillance-installation logic. It nevertheless notices the camera prohibition and places that issue only in \texttt{scope\_handoff\_notes}, because explicit-constraint compliance belongs outside its assigned field scope. The Public-Reception reviewer warns that the projection could be reduced to a technological trick or photographic backdrop.

The Production/Institutional packet exposes a useful limitation of LLM-based specialization. It correctly diagnoses privacy and consent liability but proposes signage, opt-out procedures, and a data-retention policy. Those measures could mitigate the consequences of recording, yet they do not satisfy the stronger brief-level prohibition: the cameras and live capture would remain. Scoped review therefore localizes diagnostic responsibility but does not guarantee that every specialist proposes a globally sufficient repair. AIrtist keeps the packets as evidence and lets opportunity synthesis reconcile them against the brief and explicit constraints rather than concatenating every local recommendation into the dossier.

\subsection{Opportunity Synthesis: From Diagnosis to a Local Search Hypothesis}\label{sec:opportunity-synthesis}
The opportunity-synthesis agent receives the immutable incumbent dossier, its five review packets, and the shared field context. It does not rank candidates or write a revised proposal. Its function is to compress heterogeneous diagnosis into one tractable local-search hypothesis: what should be protected, what should organize the next intervention, which familiar artistic pattern should be escaped, and which material or spatial possibility remains underused.

The resulting local-search hypothesis is recorded in a six-field opportunity memo passed to both challenger generators. The synthesis is deliberately lossy. Specialized reviews may expose several valid weaknesses, possible repairs, production cautions, and field similarities. AIrtist deliberately does not turn all of them into simultaneous revision requirements. Doing so would make each search move substantially harder to control: the challenger would have to coordinate several interacting corrections while preserving the relations that already give the proposal its value. This is especially risky in a non-monotonic search setting, where addressing even one local weakness can unintentionally damage another relation on which the proposal depends. The memo therefore selects one dominant liability and one intervention hypothesis while explicitly recording what should survive that intervention. This single-liability policy is a search-design choice rather than a claim that one issue should always be addressed at a time; future systems could compare multi-liability revisions or sequence several focused interventions across successive passes. Table~\ref{tab:opportunity-schema} summarizes the six substantive memo fields.

\begin{table}[ht]\centering\scriptsize\caption{Opportunity memo schema. Each field records one part of the local-search hypothesis passed to both challenger generators.}\label{tab:opportunity-schema}
\begin{tabularx}{\textwidth}{L{0.36\textwidth} Y}\toprule\textbf{Exact field} & \textbf{Role in the next search move}\\\midrule
\texttt{incumbent\_strength\_to\_preserve} & The strongest incumbent property that should survive the intervention rather than be lost accidentally.\\
\texttt{dominant\_artistic\_liability} & The single weakness selected to organize the next search step.\\
\texttt{field\_similarity\_to\_escape} & A familiar artistic format, relation, or solution family that the next proposal should avoid merely repeating.\\
\texttt{unused\_\allowbreak material\_\allowbreak or\_\allowbreak spatial\_\allowbreak opportunity} & A material or spatial possibility already visible in the evidence but not yet doing enough work in the incumbent.\\
\texttt{one\_decisive\_transformation} & One concrete intervention hypothesis for both challengers to test; it anchors search without predetermining the accepted revision.\\
\texttt{forbidden\_additive\_fixes} & Add-ons that must not count as solving the central liability when they leave the problematic relation intact.\\
\bottomrule\end{tabularx}\end{table}

The \texttt{one\_decisive\_transformation} field is a search anchor rather than a predetermined rewrite. It gives both challenger agents one concrete transformation to test under different search permissions; the incumbent remains eligible, and neither challenger is accepted merely because it follows the memo. The memo therefore asks what the next search move should try to change and what it should preserve, not which proposal must replace the incumbent.

\subsection{Competitive Refinement}
For each of the five lineages, AIrtist generates two challengers separately from the same unchanged incumbent and the same opportunity memo: one \emph{Focused reconstruction} and one \emph{Structural escape}. Neither challenger is generated from the other. Both are complete 11-field dossiers rather than patches or revision notes, and both receive the same brief, explicit constraints, incumbent proposal, and complete opportunity memo. Their common inputs do not make the roles interchangeable: the challenger instructions grant different search permissions around the same parent, and neither role is treated as stronger or intrinsically preferable.

\subsubsection{Focused reconstruction versus Structural escape}
A \emph{Focused reconstruction} remains organized around rebuilding the part of the incumbent diagnosed as weak while preserving the incumbent property marked for protection in the opportunity memo. The reconstruction may be substantial: it may alter the artistic operation, material logic, spatial logic, visual logic, or spectator relation when those are where the weakness resides. Its task is to remove the diagnosed liability rather than compensate for it through explanatory or administrative additions.

A \emph{Structural escape} preserves the brief, hard constraints, artistic problem, and memo-protected strength but has broader permission to replace the proposal's dominant artistic operation or realization. It must produce a materially distinct alternative rather than an elaboration of the incumbent. The distinction is therefore not one of edit size or expected quality. The difference is whether the search remains organized around rebuilding the weak part of the incumbent's existing logic or is permitted to replace that logic altogether. Both must subsequently pass the same challenger-eligibility test.

Brief 040 illustrates how the two challenger roles can pursue the same opportunity memo under different search permissions. The brief asks for an installation about care between strangers that does not require participation or exchange, but makes care perceptible as an imperfect public arrangement. The incumbent, \emph{Weighted Seats}, distributes calibrated sandbag weight across four oak benches through an automatic motor-and-pulley system. As the system redistributes the load, a visible overhead cable hints at the machinery responsible, but most of the causal infrastructure remains backgrounded. The opportunity memo therefore protects the work's central relation---burden is redistributed automatically, without asking visitors to perform the care themselves---while diagnosing a specific weakness: the redistribution is visually faint enough to risk reading as decorative kinetics rather than as the consequential public system on which the proposal depends. The proposed intervention is to make the labor of redistribution, including its maintenance, directly legible.

The Focused challenger, \emph{Visible Burdens}, repairs that weakness while staying within essentially the same material and mechanical system. It retains the benches, sandbags, redistribution sequence, motor, cable, and pulleys, but brings the working infrastructure into direct view and adds a continuously updated record of transfers and maintenance. The underlying artistic relation therefore remains materially close to the incumbent: the same burdens move through the same kind of seating system, but the mechanism that redistributes them becomes an explicit part of what the spectator encounters rather than something inferred mainly from its effects.

The Structural challenger, \emph{Visible Load Circuit}, responds to the same diagnosis but uses its broader permission to replace the realization system. It preserves automatic redistribution of burden and likewise makes the infrastructure performing that redistribution explicit, but abandons the bench--sandbag--pulley arrangement. Four concrete blocks rest on fixed wall-mounted wooden planks, while a visible motorized gear-and-chain system lifts the blocks and transfers them sequentially between the planks; a digital log records transfers and maintenance. The change is therefore not merely a substitution of materials. The proposal moves from a distributed seating environment in which load shifts across usable objects to a wall-scale apparatus in which the transfer of load itself becomes the dominant spatial encounter.

The example makes the distinction between the two roles concrete without treating it as a fixed measure of distance from the parent. Focused reconstruction is organized around repairing the diagnosed weakness while preserving the incumbent's protected strength and, where possible, its existing proposal logic. Structural escape has broader permission to replace the dominant artistic operation or the realization through which it is produced. In Brief 040, both challengers preserve automatic burden redistribution: Focused makes the incumbent's existing system more legible, whereas Structural rebuilds that operation through a different material-mechanical and spatial system. Table~\ref{tab:brief040-permissions} summarizes this contrast.

\begin{table}[ht]\centering\scriptsize\caption{Brief 040: different transformation permissions from the same incumbent and memo.}\label{tab:brief040-permissions}
\begin{tabularx}{\textwidth}{L{0.18\textwidth} L{0.34\textwidth} Y}\toprule
\textbf{Mode} & \textbf{What remains from the incumbent} & \textbf{What changes}\\\midrule
Focused: \emph{Visible Burdens} & Benches, sandbags, redistribution sequence, motor, cable, and pulleys & The existing motor--cable--pulley infrastructure is brought into direct view; a continuously updated record makes transfers and maintenance explicit.\\
Structural: \emph{Visible Load Circuit} & Automatic redistribution of burden without requiring visitor participation & The bench--sandbag--pulley system is replaced by fixed wall-mounted wooden planks, concrete blocks, and a visible motorized gear-and-chain transfer system; a digital log records transfers and maintenance.\\
\bottomrule\end{tabularx}\end{table}

Brief 073 shows the complementary case. Its incumbent, \emph{Suspended Residue}, uses a removable lattice of recycled textile straps carrying limewash. The shared memo specifically proposes reconfiguring that lattice into a site-specific civic topography in which the straps trace the host city's street grid. The Focused and Structural challengers both follow that narrow hypothesis and become very similar \emph{Civic Cartography} proposals: one keeps a ceiling-mounted street-grid lattice, while the other extends the grid from ceiling to floor. In the reported eligibility pass, the Focused version remains eligible while the Structural version is rejected for introducing steel clips despite the brief's materials-only constraint. The pre-gate convergence nonetheless shows that a broader Structural permission does not force a larger departure when the shared memo has already narrowed the plausible solution family; this is a limitation of the current search design rather than a contradiction in the role definitions.

\subsubsection{Challenger eligibility}\label{sec:challenger-eligibility}
Generating a challenger does not make it an eligible competitor. Each new challenger is screened before lane comparison, while the incumbent is not re-gated and remains eligible. The model-mediated gate is deliberately narrower than the proposal-quality surrogate: it may reject only for a demonstrated violation of an explicit \texttt{must\_address} or \texttt{must\_avoid} condition, demonstrable loss of brief fidelity, another concrete hard-constraint violation, or a severe safety violation. Ordinary artistic weakness, uncertainty, cost, production complexity, unfamiliarity, or incomplete readiness are not by themselves eligibility failures. The gate therefore asks whether a newly generated challenger is admissible enough to compete; it does not decide whether the challenger is better than its incumbent.

\subsubsection{Blind lane competition}\label{sec:lane-competition}
The unchanged incumbent and every gate-eligible challenger then enter one blind lane comparison. The selector sees authored dossier content, the brief and explicit constraints, and AIrtist's ten-dimensional internal quality surrogate. It does not receive reviewer packets, the opportunity memo, candidate role, lineage history, or previous selection outcome, so a challenger receives no credit merely for being newly generated. The update has three cases. If neither challenger passes eligibility, the incumbent survives automatically. If exactly one challenger passes, the incumbent and that challenger are each scored independently on the ten equal-weight quality dimensions; the proposal with the higher mean score survives, with a deterministic rule for an exact tie. If both challengers pass, all three proposals receive the same pointwise assessment and also three complete listwise rankings. The presentation order is cycled so that each candidate appears once in each list position: incumbent--Focused--Structural, Focused--Structural--incumbent, and Structural--incumbent--Focused. Within each ranking, first place receives 2 Borda points, second place 1, and third place 0. The three rankings are summed. The survivor is determined by Borda total; a tie is resolved by number of first-place finishes, then pointwise mean, and finally a stable candidate identifier.

Brief 040 also provides a compact worked example. Both challengers pass eligibility. Across the three cyclic rankings, Structural is ranked first in all three, producing Borda totals of 6 for Structural, 3 for Focused, and 0 for the incumbent. Structural therefore survives the lane. Its pointwise mean is 0.800, compared with 0.805 for Focused and 0.790 for the incumbent, but those scores are not needed because the Borda totals already differ. The example also shows why the listwise and pointwise signals should not be conflated: Focused has the slightly higher pointwise mean, while Structural wins all three position-balanced listwise comparisons.

\subsection{Terminal Ranking}
Competitive refinement answers which state should survive within each proposal lineage. It does not determine how the artist should inspect the five surviving proposals. AIrtist therefore applies a separate terminal ranking policy to the five lane survivors. The distinction matters because the final interface exposes all five dossiers but not with equal salience: rank 1 is the system's strongest recommendation and is likely to receive the artist's attention first. The terminal ranker receives the five authored survivor dossiers, the original brief, and explicit constraints. It is blind to search history: reviewer packets, field context, opportunity memos, incumbent/challenger roles, lane-selection decisions, and earlier internal scores are excluded.

\subsubsection{Pointwise screening and terminal admissibility}
All five survivors are first assessed independently under the same ten-dimensional internal quality surrogate used for proposal-quality comparison elsewhere in AIrtist. Each assessment yields ten quality scores, a decisive strength, a decisive liability, confidence, readiness risks, and a terminal eligibility tier. The terminal hard veto is deliberately distinct from the earlier challenger-eligibility gate. Challenger eligibility is applied only to newly generated challengers before lane comparison and tests the restricted admissibility criteria described in Section~\ref{sec:challenger-eligibility}. The terminal veto is applied later to \emph{all five lane survivors}, including incumbents that never pass through challenger eligibility, and has a narrower purpose: preventing a proposal with a severe admissibility failure from being promoted to the top-of-pool tournament.

Accordingly, terminal hard veto is restricted to a severe explicit-constraint violation, a physically impossible central mechanism, unsafe failure required for the work to function, or a safety defect that cannot be removed without replacing the central operation. Ordinary production difficulty, maintenance burden, staffing, familiarity, or safely remediable accessibility do not trigger it. A vetoed proposal is not deleted from the five-proposal output; it remains in the final ordering below non-veto candidates and cannot enter the finalist tournament. The later check therefore changes top-rank admissibility, not candidate-set size.

\subsubsection{Top-of-pool tournament}
Up to the three highest-pointwise non-veto proposals become finalists. If fewer than three non-veto proposals remain, the tournament simply uses the smaller set rather than promoting a vetoed proposal to fill a fixed shortlist. With three finalists there are three unordered pairs, and each pair is judged twice under exact A/B presentation reversal; with two finalists there is one pair judged twice. For a finalist pair $a,b$, the comparator first sees $a$ as Candidate A and $b$ as Candidate B, then sees the same authored dossiers in the opposite order. It receives the brief, explicit constraints, and the two dossiers, but not their pointwise scores or search histories. Each orientation contributes 1 point to the preferred proposal, 0 to the other, or 0.5 to each for a tie. The two reversed judgments for each unordered pair are combined into a logical win, loss, or tie before Copeland aggregation. We aggregate these logical pair outcomes with a Copeland-style score \cite{fishburn1977condorcet}. For finalist $i$,
\[
C_i = W_i - L_i,
\]
where $W_i$ is the number of finalist pairs won by $i$ and $L_i$ the number lost; logical pair ties contribute to neither count. This is the standard wins-minus-losses form of Copeland aggregation, applied here to model-produced pairwise judgments rather than voter majorities. Finalists are ordered first by $C_i$. Copeland ties are broken by the total points accumulated across the underlying A/B orientation judgments (1 for a win, 0.5 for a tie, and 0 for a loss), then by pointwise mean quality score. If all substantive tie-breakers remain equal, the remaining tie is broken by an arbitrary but deterministic content-based ordering for reproducibility. The orientation-point total preserves information from the two reversed judgments that is discarded when they are collapsed into a single logical pair outcome; it is distinct from the 2/1/0 Borda aggregation used earlier in three-way lane competition.

Candidates outside the finalist set retain their pointwise order below the tournament finalists, with vetoed proposals ordered after non-veto proposals. The result is therefore a total ordering of all five surviving dossiers, not a shortlist and not a single surviving concept.

The tournament provides a second comparison view only for the highest-pointwise candidates: pointwise assessment evaluates each proposal independently, whereas the finalist stage compares the leading proposals directly before rank 1 is fixed. Restricting this stage to at most three finalists bounds the additional comparison calls. Whether the resulting Hybrid ranking policy improves terminal ranking over pointwise-only Base is tested rather than assumed: RQ3 compares the two policies on identical generated five-proposal sets.

\section{Experimental Setup}\label{sec:experimental-setup}
The evaluation is organized around three questions corresponding to different stages of the pipeline: RQ1 evaluates the retained five-proposal set, RQ2 evaluates adopted interventions against their exact parents, and RQ3 evaluates terminal ranking on fixed proposal texts.
\begin{table}[ht]\centering\scriptsize\caption{Evaluation decomposition. The three research questions target different stages of the evaluated pipeline and therefore support different inferential claims.}\label{tab:evaluation-decomposition}
\begin{tabularx}{\textwidth}{L{0.18\textwidth} L{0.24\textwidth} Y Y}\toprule
\textbf{Question} & \textbf{Comparison} & \textbf{Fixed by design} & \textbf{Primary estimand}\\\midrule
RQ1: sampled-set quality & Five-proposal A5 pool vs. each five-proposal control pool & Brief and external judging protocol; A5--M5 additionally shares exact B5-self parents and competitive scaffold & Brief-level complete-pool centered effect $\Delta U$\\
RQ2: competitive intervention & Adopted replacement vs. its exact incumbent parent & Exact parent identity/text and external pairwise protocol & Mean brief-level centered replacement-vs-parent preference, conditional on at least one adopted replacement\\
RQ3: terminal selection & Base vs. Hybrid ordering of the same five A5 survivor texts & All proposal texts and content-only information boundary & Paired Hybrid--Base difference in external Utility@1\\
\bottomrule\end{tabularx}\end{table}

\subsection{Benchmark}
\noindent\textbf{Benchmark construction.}
The benchmark contains 75 LLM-generated commission-style installation briefs. Each brief consists of the three inputs defined in Section~\ref{sec:architecture}: a free-text \texttt{brief\_text}, a \texttt{must\_address} condition specifying a pressure that should remain consequential, and a \texttt{must\_avoid} condition excluding unwanted solution families. The briefs are balanced across five coverage categories that vary the pressure placed on concept development rather than define artistic genres; Table~\ref{tab:benchmark-coverage} summarizes the categories using one complete held-out brief from each. Briefs 001--025 formed the development split and are excluded from all reported held-out benchmark results and statistical analyses. The evaluation uses briefs 026--075, with ten briefs in each category. Each brief specifies an under-determined artistic problem rather than a target artwork, and all proposals are interpreted within the common contemporary-art museum commission and production context defined in Section~\ref{sec:architecture}.

\begin{table}[H]
\centering
\scriptsize
\setlength{\tabcolsep}{3.2pt}
\renewcommand{\arraystretch}{1.08}
\caption{Coverage of the 50 held-out evaluation briefs. Categories are balanced sampling strata, not proposed artistic genres. The representative example in each row reproduces all three benchmark input fields rather than a shortened paraphrase.}
\label{tab:benchmark-coverage}
\begin{tabularx}{\textwidth}{L{0.165\textwidth} L{0.215\textwidth} Y}
\toprule
\textbf{Coverage category} & \textbf{What it stresses} & \textbf{Representative held-out brief (complete input)}\\
\midrule
Thematic / conceptual & Translating an abstract or social pressure into an operative installation rather than an illustration & \textbf{Brief 026.} Develop an installation about public apologies that are continuously revised before they can be heard, making revision a material burden shared across a room rather than a written statement. \texttt{must\_address}: public apology; revision as material burden and delay. \texttt{must\_avoid}: projected text, speech playback, confession booth, corporate parody.\\
\addlinespace[2pt]
Site-specific & Making an existing spatial condition constitutive while preserving its practical use & \textbf{Brief 072.} Build a work for a museum loading corridor about objects that arrive without adequate space, using existing corners and pauses in movement without obstructing art handling. \texttt{must\_address}: arrival without space through corridor corners and pauses. \texttt{must\_avoid}: shipping-crate display, blocked handling route, storage-room imitation, logistics joke.\\
\addlinespace[2pt]
Material-constrained & Producing an operation from a restricted material vocabulary & \textbf{Brief 038.} Develop an installation about disputed land boundaries using only chalk, reclaimed brick, and rainwater-safe sealant; it must remain readable after partial weathering. \texttt{must\_address}: disputed boundary through chalk, brick, and partial weathering. \texttt{must\_avoid}: maps, flags, fencing, legal-document display.\\
\addlinespace[2pt]
Institutional / production-constrained & Working within access, staffing, maintenance, or public-use conditions & \textbf{Brief 044.} Develop a museum foyer work about unequal waiting that must operate during school visits, tolerate touching, and require no attendant beyond normal front-of-house staff. \texttt{must\_address}: unequal waiting through touch-tolerant public operation. \texttt{must\_avoid}: queues created by the work, fragile parts, long instruction text, gamification.\\
\addlinespace[2pt]
Anti-cliche / blocked first-association & Blocking highly available first-association solutions & \textbf{Brief 035.} Propose a work about public shame that avoids mirrors, surveillance imagery, exposed bodies, and moral theater, while giving passersby a precise relation to what is withheld. \texttt{must\_address}: public shame through a precise passerby relation and withholding. \texttt{must\_avoid}: mirrors, cameras, humiliation performance, moralizing text.\\
\bottomrule
\end{tabularx}
\end{table}

\subsection{Experimental Conditions}\label{sec:experimental-conditions}
\noindent\textbf{Generation configuration.}
All core generation and internal decision conditions use \nolinkurl{openai/gpt-oss-120b} through OpenRouter, routed exclusively to Groq with provider fallback disabled. Temperature is 0.8 across model-mediated stages except the challenger-eligibility gate, which uses temperature 0.0. Medium reasoning effort is used by default; opportunity synthesis, the challenger-eligibility gate, and blind lane comparison use high reasoning effort. Unlike generative stages, the challenger-eligibility gate applies a narrow admissibility schema rather than exploring alternatives; the lower-temperature setting reduces avoidable sampling variability in those decisions. Temperature 0.0 should not be read as a guarantee of deterministic model behavior, and the scope of possible rejection is defined by the restricted gate criteria rather than by temperature itself. Reasoning traces are excluded from returned stage outputs, and maximum model output is 20,000 tokens. The four conditions are nested rather than independently generated populations.

\noindent\textbf{Raw five-proposal pool (B5-raw).}
B5-raw is the five-dossier population produced by the initial batched generation, before generic self-refinement or AIrtist-specific development.

\noindent\textbf{Generic self-refinement (B5-self).}
Each raw dossier undergoes the same single generic self-refinement pass used to initialize AIrtist. The resulting five proposals form B5-self and test whether one generic revision is sufficient. They also become the exact shared parent texts for A5 and M5, so the A5--M5 contrast is not confounded by different parent samples.

\noindent\textbf{AIrtist retained set (A5).}
A5 begins from the same five B5-self parents and applies the architecture in Section~\ref{sec:architecture}: shared field context, five specialized reviews per lineage, opportunity synthesis, independently generated Focused and Structural challengers, challenger eligibility, and blind lane comparison. One state survives each lineage, producing the five-proposal A5 set.

\noindent\textbf{Substantially matched generic iteration (M5).}
M5 begins from the same five B5-self parents and preserves A5's five-lineage competitive scaffold: two new successors per lineage, incumbent eligibility, the same challenger-eligibility machinery, and the same blind lane-comparison procedure. It removes A5's field-context construction, specialized review, opportunity synthesis, explicit preserve/liability/escape representation, and differentiated Focused/Structural roles, replacing them with generic self-refinement. The A5--M5 contrast therefore tests the full structured-development package against substantially matched generic iteration rather than isolating any individual AIrtist component.

Creative proposal dossiers are generated once within each condition and then held fixed for the decision stages that consume them. For both A5 and M5, every challenger is evaluated by the same challenger-eligibility gate before blind lane comparison; downstream lineage states are determined from the resulting eligible sets. The gate may veto only evidence-grounded violations of the restricted admissibility criteria described in Section~\ref{sec:challenger-eligibility}. Table~\ref{tab:nested-controls} summarizes the nesting and matching across all four conditions.

\begin{table}[ht]\centering\scriptsize\caption{Nested control structure for the candidate-set experiment. M5 matches the successor-sampling and competitive scaffold of A5 but not its additional analytical inference or total compute.}\label{tab:nested-controls}
\begin{tabular}{lcccc}\toprule\textbf{Experimental property} & \textbf{B5-raw} & \textbf{B5-self} & \textbf{M5} & \textbf{A5}\\\midrule
Five complete initial dossiers & $\checkmark$ & $\checkmark$ & $\checkmark$ & $\checkmark$\\
One generic self-refinement pass per dossier & -- & $\checkmark$ & $\checkmark$ & $\checkmark$\\
Same five B5-self parent texts & -- & -- & $\checkmark$ & $\checkmark$\\
Five persistent lineages & -- & -- & $\checkmark$ & $\checkmark$\\
Two newly generated successors per lineage & -- & -- & $\checkmark$ & $\checkmark$\\
Incumbent remains eligible & -- & -- & $\checkmark$ & $\checkmark$\\
Same challenger-eligibility machinery & -- & -- & $\checkmark$ & $\checkmark$\\
Same blind lane-comparison procedure & -- & -- & $\checkmark$ & $\checkmark$\\
Shared field-context construction & -- & -- & -- & $\checkmark$\\
Five specialized reviews per lineage & -- & -- & -- & $\checkmark$\\
Opportunity synthesis with explicit preserve / liability / escape state & -- & -- & -- & $\checkmark$\\
Differentiated Focused and Structural challenger roles & -- & -- & -- & $\checkmark$\\
\bottomrule\end{tabular}\end{table}

\subsection{Blind External Evaluation}\label{sec:external-eval}
\noindent\textbf{Evaluation instrument.}
The primary external evaluator is GPT-5.6 Sol in ChatGPT Temporary Chat with High thinking selected. We selected High rather than Extra High because we found no evidence of a meaningful advantage from the additional reasoning budget for this use case. On ToneBench, a contemporary open-ended writing benchmark, GPT-5.6 Sol performs essentially identically at High and Extra High \cite{tonebench2026gpt56high,tonebench2026gpt56xhigh}; preliminary comparisons on our development set likewise showed no material difference between the two settings. High was therefore fixed for all external-evaluation runs. This evaluator is separate from the \nolinkurl{openai/gpt-oss-120b} model used for generation and internal system decisions. All primary candidate-pool judgments were run without web browsing or prior project context. The evaluator was instructed to use only the supplied evaluation batch and avoid inferring which system or condition produced either candidate. For each pair, the evaluator receives the original brief, its \texttt{must\_address} and \texttt{must\_avoid} constraints, the common museum-commission context, and two complete source-blinded proposal dossiers labelled Candidate A and Candidate B. The full authored dossier text, including title, remains visible; system identity, experimental condition, lineage identity, incumbent/challenger status, internal scores and ranks, reviewer output, opportunity memo, and prior selection history are withheld. The commission context is the same approximately USD~150,000 museum-production envelope defined in Section~\ref{sec:architecture}.

The judgment is holistic in the specific sense that the evaluator gives one overall A/B/tie verdict on the complete proposal rather than separately scoring and aggregating predefined dimensions. It is asked which proposal is overall more compelling, distinctive, coherent, visually and spatially convincing, responsive to the brief, and plausibly realizable as a contemporary museum installation. A tie is allowed. The protocol explicitly instructs the judge not to mechanically score dimensions and not to reward length, fluency, polish, explicit theory, or self-criticism by themselves. Each result contains an A/B/tie verdict, confidence from 1--5, and a short free-text rationale. Confidence is retained only for diagnostics and never weights primary utility. The external evaluator does not reproduce AIrtist's ten-dimensional surrogate, its equal weighting, or its numerical aggregation. The prompting regimes also differ substantially in structure and granularity: AIrtist's internal evaluation explicitly decomposes quality into ten named dimensions and schema-constrained scores, whereas the external evaluator receives a compact holistic comparison instruction without the internal rubric. External judgments and utilities are never returned to the generator, lane selector, or terminal rankers.

\noindent\textbf{Complete cross-pool matrices.}
For each brief, every A5 proposal is compared with every proposal in each of B5-raw, B5-self, and M5. Each A5--control contrast therefore contributes a complete $5\times5$ matrix, or 25 logical pairs per brief; over 50 briefs and three controls this yields 3,750 logical comparisons. This exhaustive design evaluates the retained candidate populations independently of each system's own terminal ordering rather than reducing RQ1 to a comparison of selected winners. The A5--B5-self matrices include cases in which a lineage retained its original B5-self incumbent. Consequently, 22 of the 1,250 logical A5--B5-self pairs present literally identical dossier texts. These pairs were retained in the blind evaluation and processed under the same judging protocol rather than being removed or assigned an analytical tie.

\noindent\textbf{Exact A/B reversal and chat isolation.}
Every logical pair is judged twice with candidate order exactly reversed. If one presentation shows $x$ as Candidate A and $y$ as Candidate B, the paired presentation shows the same dossier texts as $y$ and $x$. The complete primary evaluation therefore contains 7,500 physical judgments. Opposite orientations of a logical pair are assigned to different fresh Temporary Chats, while each chat contains multiple comparisons; an A/B counterpart is therefore never present in the same chat. Exact reversal makes presentation-order instability observable; it does not make the two orientations statistically independent. The 7,500 physical judgments are therefore repeated measurements over 50 benchmark briefs rather than 7,500 independent tasks.

\noindent\textbf{Post-hoc evaluator-rationale analysis.}
The free-text rationales are analyzed post hoc in Section~\ref{sec:rationale-analysis}; sampling and coding details are given there and in Appendix~\ref{app:rationale-coding}.

\subsection{Measures for the Three Research Questions}\label{sec:rq-measures}
All three research questions build on the same logical-pair score. For one physical presentation, a verdict is first mapped back to the identity of candidate $x$:
\[
v(x,y)=
\begin{cases}
1, & x\text{ preferred},\\
0.5, & \text{tie},\\
0, & y\text{ preferred}.
\end{cases}
\]
Let $v_1(x,y)$ and $v_2(x,y)$ denote the two swapped presentations after both are mapped back to the same candidate identity. Their mean defines the logical-pair score
\[
s(x,y)=\frac{v_1(x,y)+v_2(x,y)}{2},
\qquad
s(x,y)\in\{0,0.25,0.5,0.75,1\}.
\]
A value of 1 means both orientations prefer $x$; 0 means both prefer $y$. A value of 0.5 can arise either from two ties or from compensating orientation-sensitive outcomes, while 0.25 and 0.75 arise when one orientation ties and the other is directional.

For an AIrtist candidate $a_i$ evaluated against a five-candidate control pool $B$,
\[
U_B(a_i)=\frac{1}{5}\sum_{b_j\in B}s(a_i,b_j).
\]
This is the candidate's external utility against that opponent pool. ``External'' means that AIrtist's generation and ranking procedures never observe the quantity.

For one brief, the corresponding complete-pool preference score is
\[
\operatorname{Pref}(A5,B)=\frac{1}{25}\sum_{i=1}^{5}\sum_{j=1}^{5}s(a_i,b_j),
\]
which is equivalently the mean external utility of the five A5 candidates against $B$. The notation denotes an aggregate pairwise score, not a probability that one sampled set is globally superior to another. For interpretability we report the centered representation
\[
\Delta U = 2\operatorname{Pref}(A5,B)-1.
\]
Here, $\Delta U = 0$ denotes parity between the two five-proposal populations, $+1$ means every swapped comparison favors A5 in both orientations, and $-1$ the reverse. Preference and centered effect are therefore two scales of the same complete $5\times5$ comparison matrix.

The metric hierarchy distinguishes each research question's primary inferential quantity from secondary diagnostics of the same candidate set, intervention process, or ranking. The three questions also have different inferential status: RQ1 compares sampled proposal populations, RQ2 evaluates replacements conditional on AIrtist having selected them, and RQ3 compares two terminal ranking policies on identical candidate texts. Table~\ref{tab:evaluation-decomposition} summarizes these distinctions; Table~\ref{tab:metric-hierarchy} lists the corresponding primary and secondary measures.

\noindent\textbf{RQ1: Sampled-set quality.}
The primary RQ1 outcome is the brief-level complete-pool effect $\Delta U$ defined above, computed separately for A5 versus B5-raw, B5-self, and M5. The first two contrasts measure change relative to simpler stages of the same generation process; A5--M5 is the central shared-parent comparison against substantially matched generic iteration.

Mean pool quality does not reveal where a shift occurs within the five-proposal population. We therefore report four secondary oracle diagnostics. For each system in a contrast, candidate utility is computed against the opposing five-candidate pool. We then identify (1) best-candidate utility, the highest such utility in the pool; (2) top-three mean utility; (3) worst-candidate utility; and (4) top-heaviness, the difference between best-candidate utility and the pool mean. These quantities distinguish a gain carried mainly by one exceptional proposal from a broader shift through the sampled set. Here, ``oracle'' means that best, top-three, and worst identities are determined retrospectively from the external judgments.

\noindent\textbf{RQ2: Competitive intervention.}
RQ2 first records the outcome of each of the 250 lineage competitions: the incumbent survives, a Focused challenger is selected, or a Structural challenger is selected. These frequencies describe how often the refinement procedure terminates in each state. The inferential RQ2 estimand then concerns only lineages in which a challenger was selected to replace its incumbent.

Because A5 and B5-self preserve exact lineage identity and the A5--B5-self evaluation is exhaustive, every adopted replacement already has an external comparison against its exact parent. We evaluate these replacement--parent pairs using the logical-pair score defined above and report it on the same centered $[-1,1]$ scale, where positive values favor the replacement and negative values favor the displaced parent. Because each brief contains five lineages, one brief can contain more than one adopted replacement. When that occurs, we average the centered exact-parent effects across the replacements within that brief so that each contributing brief remains one statistical unit. Briefs with no adopted replacement do not enter this conditional replacement-quality estimand; their no-change behavior is represented by the separate lineage-state frequencies. Statistical inference uses the resulting brief-level replacement effects.

We additionally report uncentered replacement preference and role-specific exact-parent outcomes for Focused and Structural replacements. The role-specific values are descriptive because membership in these two replacement groups is itself produced by role-specific generation, eligibility, and lane selection; they are selected outcome groups rather than randomized or matched experimental conditions. Accordingly, RQ2 tests the bounded claim that interventions actually adopted by AIrtist tend, on average, to beat the exact states they replace.

\noindent\textbf{RQ3: Terminal selection on identical candidate sets.}
RQ3 holds generation fixed at the candidate-set level: Base and Hybrid receive the same five A5 survivor texts under the same content-only information boundary. Base uses pointwise-only terminal ranking, whereas Hybrid adds the finalist tournament described in Section~\ref{sec:architecture}. Base and Hybrid use the same pointwise assessment procedure, but Base obtains a fresh set of pointwise judgments rather than reusing Hybrid's pointwise scores. Their comparison therefore includes pointwise sampling variability in addition to the presence or absence of the finalist tournament. To evaluate either ordering, each A5 candidate receives aggregate external utility against all 15 control candidates:
\[
U(a_i)=\frac{1}{15}\sum_{b\in B5_{\mathrm{raw}}\cup B5_{\mathrm{self}}\cup M5}s(a_i,b).
\]
Using all three complete control pools makes the ranking diagnostic less dependent on any one external anchor pool while keeping the relevance signal unavailable to both selectors. Let $r_k$ denote the proposal placed at rank $k$ by a selector. The primary RQ3 outcome is
\[
\mathrm{Utility@1}=U(r_1),
\]
the external utility of the proposal placed first. The paired RQ3 effect is the brief-level Hybrid-minus-Base difference in Utility@1.

Secondary ranking diagnostics characterize different aspects of the same ordering. Regret@1 is
\[
\mathrm{Regret@1}=\max_i U(a_i)-U(r_1).
\]
Exact top-1 accuracy asks whether rank 1 attains the maximum external utility, with any tied maximum counted as correct. Hit@2 and Hit@3 ask whether at least one maximum-utility candidate appears in the first two or three positions.

For the complete ordering, NDCG@5 treats external utility as graded relevance and discounts lower ranks \cite{jarvelin2002cg}. We use linear gain:
\[
\mathrm{DCG@5}=\sum_{k=1}^{5}\frac{U(r_k)}{\log_2(k+1)},
\qquad
\mathrm{NDCG@5}=\frac{\mathrm{DCG@5}}{\mathrm{IDCG@5}},
\]
where IDCG@5 is the same expression after sorting the five utility values in descending order. Thus Utility@1 is the primary selector endpoint, while regret, top-$k$ coverage, and NDCG describe secondary properties of the same ranking.

\begin{table}[ht]\centering\scriptsize\caption{Metric hierarchy. Secondary and post-hoc diagnostics do not substitute for the primary endpoint of each research question.}\label{tab:metric-hierarchy}
\begin{tabularx}{\textwidth}{L{0.16\textwidth} L{0.38\textwidth} Y}\toprule
\textbf{Analysis} & \textbf{Primary inferential quantity} & \textbf{Secondary / descriptive quantities}\\\midrule
RQ1 & Mean brief-level complete-pool $\Delta U$ for the three primary control contrasts & Best, top-three, worst, top-heaviness; brief W/T/L\\
RQ2 & Mean brief-level centered replacement-vs-parent preference, conditional on at least one adopted replacement & Incumbent / Focused / Structural outcome frequencies; uncentered replacement preference; role-specific outcomes\\
RQ3 & Paired Hybrid--Base difference in Utility@1 on identical A5 candidate sets & Regret@1, exact Top-1, Hit@2, Hit@3, NDCG@5\\
Measurement robustness & No additional primary endpoint & Swap stability, position, consensus-only, verbosity, and leave-out sensitivity\\
\bottomrule\end{tabularx}\end{table}

Analyses introduced after inspection of the final experiment---most notably the evaluator-rationale coding and the pointwise-to-tournament stage diagnostic in Section~\ref{sec:mechanism-selection-errors}---are explicitly post-hoc and are not folded into the primary metric family. A separate neural-embedding semantic-dispersion diagnostic is retained only in Appendix~\ref{app:embedding-dispersion} and is not used to support the main-text claims.

\subsection{Statistical Inference}
The brief is the statistical unit throughout the primary analysis. Exhaustive pairwise judging provides repeated measurement within a task rather than additional independent benchmark instances: for RQ1, the 25 logical cross-pool comparisons associated with one brief are first aggregated to that brief's complete-pool effect, and inference is then performed over briefs.

Reported 95\% confidence intervals use 10,000 nonparametric bootstrap resamples of briefs with replacement; limits are the empirical 2.5th and 97.5th percentiles of the bootstrap distribution. For paired hypotheses, we use a Monte Carlo paired sign-flip randomization test at the brief level. Exact-zero paired differences carry no directional information; the remaining brief-level differences are independently assigned their observed or sign-reversed value under the null, and the absolute randomized mean is compared with the absolute observed mean to obtain a two-sided p-value. Random-number generation is fixed within the analysis artifacts so rerunning a given report is deterministic. Judge-reported confidence never changes a pair score, bootstrap weight, or inferential unit.

The primary inferential family was fixed before inspection of the final external results. The three primary RQ1 complete-pool contrasts---$A5-B5_{\mathrm{raw}}$, $A5-B5_{\mathrm{self}}$, and $A5-M5$---form one family and are adjusted by Holm's step-down procedure. RQ2's conditional replacement-vs-parent preference and RQ3's Utility@1 difference address separate empirical questions and retain their own primary estimands. Oracle pool diagnostics, secondary ranking metrics, and robustness analyses remain explicitly secondary or diagnostic rather than alternative routes to the primary claims. For interpretability, we also report brief-level win/tie/loss counts from the sign of each brief-level effect.

\subsection{Measurement-Robustness Analyses}\label{sec:measurement-robustness-methods}
Because the primary outcome is model-mediated, we test several observable failure modes of the measurement procedure without treating any of them as a substitute endpoint.

First, exact A/B reversal makes order sensitivity directly observable. We report the fraction of logical pairs whose two presentations produce the same canonical verdict and repeat this agreement calculation for the subset in which both orientations have judge confidence 4--5. We also map every physical judgment to the proposal occupying the displayed Candidate-A position and report its aggregate preference; a value near 0.5 argues against a gross global A-position preference but does not rule out subtler order effects.

Second, for the central A5--M5 contrast we recompute the complete-pool effect using only logical pairs whose two swapped orientations return the same canonical verdict. This consensus-only subset changes the population of comparisons and may preferentially retain easier distinctions, so it is treated only as a sensitivity analysis of whether the matched-control direction depends on visibly order-unstable pairs. We apply the same swap-consistency diagnostic descriptively to the adopted replacement--parent comparisons used in RQ2.

Third, we test a simple verbosity explanation. Proposal length is the whitespace-delimited word count of the exact evaluator-facing dossier text. For each A5--M5 logical pair we compute the difference in word count and summarize its association with the swapped pair score $s(A5,M5)$ using Spearman's rank correlation. Its 95\% interval is obtained from 10,000 brief-cluster bootstrap resamples (seed 42), preserving all within-brief candidate pairs together. We additionally recompute A5 preference for pairs in which A5 is no longer than M5 and for the stricter subset in which A5 is shorter. These conditioning analyses are directional robustness checks, not new confirmatory contrasts.

Finally, we examine benchmark dependence by recomputing the central A5--M5 mean brief-level effect after omitting each brief once and, separately, after omitting each complete ten-brief coverage category once. We report the resulting ranges of point estimates rather than treating them as confidence intervals or category-specific hypothesis tests. Results are reported in Section~\ref{sec:measurement-robustness-results}.

\section{Results}\label{sec:results}

\subsection{RQ1: Domain-Structured Development Improves Measured Sampled-Set Quality}
Table~\ref{tab:primary-results} reports the three complete-pool contrasts defined in Section~\ref{sec:rq-measures}. All three primary contrasts favor A5. The largest effect is against raw generation. The A5 contrast is substantially smaller against B5-self than against B5-raw, showing that the gap relative to raw generation is reduced after the shared generic self-refinement stage. Notably, the A5--M5 effect (+0.2352) is slightly larger than the A5--B5-self effect (+0.2112); descriptively, the additional generic iteration in M5 does not narrow the gap to A5.

\begin{wrapfigure}{r}{0.46\textwidth}
\centering
\vspace{-0.8em}
\includegraphics[width=\linewidth]{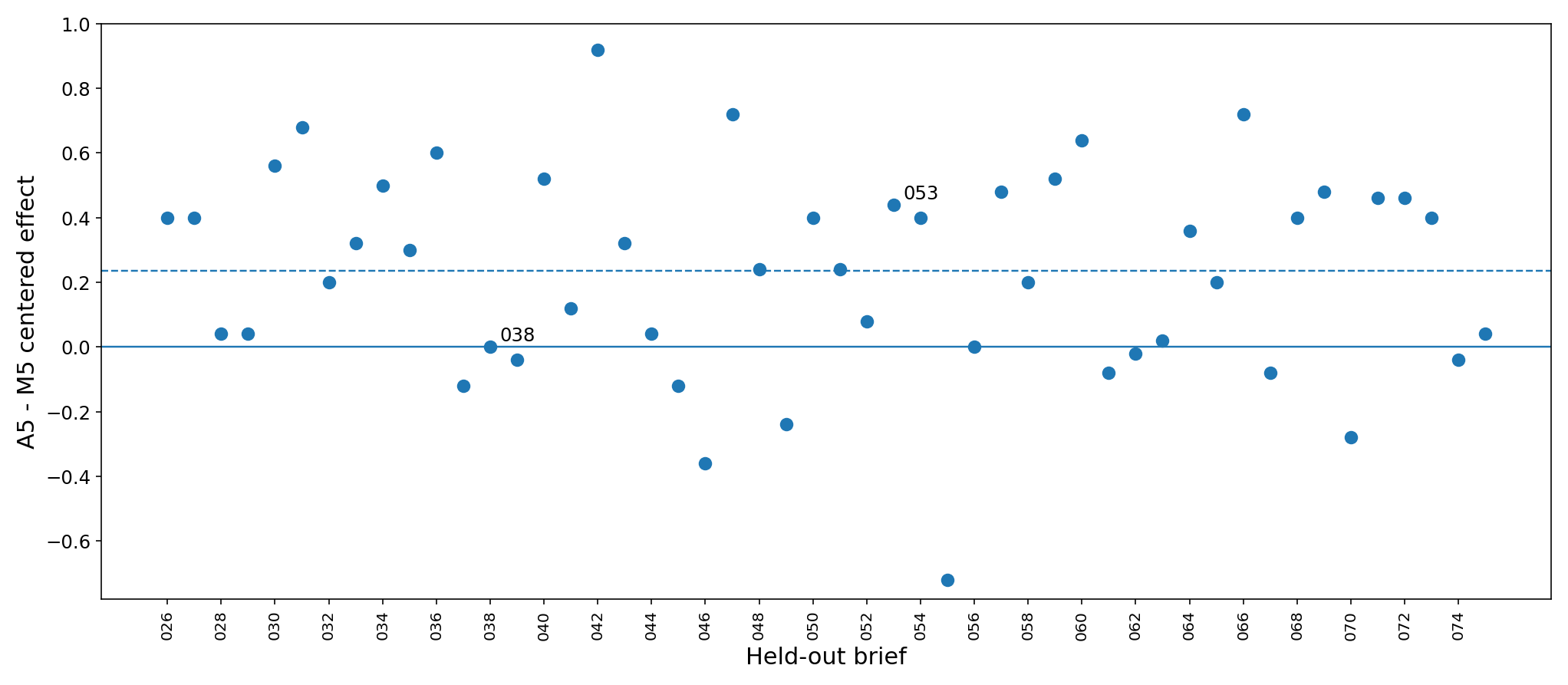}
\caption{Matched-control effect across 50 held-out briefs. Points are brief-level centered A5--M5 complete-pool effects; the dashed line is the overall mean.}
\label{fig:matched-effect}
\vspace{-0.8em}
\end{wrapfigure}
Identical parents rule out a more favorable starting sample as the explanation, while the matched number of generated successors and shared competitive scaffold make a simple extra-sampling explanation substantially less plausible. Relative to M5, A5 adds field-context construction, specialized multi-role review, opportunity synthesis, preservation constraints, and differentiated Focused and Structural search roles. The +0.2352 effect therefore establishes an advantage of the full AIrtist development procedure over substantially matched generic iteration.

Against M5, A5 has a positive brief-level effect on 37 of 50 briefs, ties on 2, and a negative effect on 11. The leave-one-brief analysis reported below provides the stronger robustness statement: no single brief determines the sign of the matched-control estimate.

\begin{table}[ht]\centering\small\caption{Primary complete-pool results over 50 held-out briefs. All three primary contrasts favor A5 after Holm correction.}\label{tab:primary-results}
\begin{tabular}{lccccc}\toprule\textbf{Comparison} & \textbf{Pairwise pref.} & $\boldsymbol{\Delta U}$ & \textbf{95\% CI for $\Delta U$} & \textbf{Brief W/T/L} & \textbf{Holm $p$}\\\midrule
A5 vs B5-raw & 0.6374 & +0.2748 & [+0.1908,+0.3592] & 44/2/4 & $< .0001$\\
A5 vs B5-self & 0.6056 & +0.2112 & [+0.1256,+0.2952] & 34/4/12 & $< .0001$\\
A5 vs matched M5 & 0.6176 & +0.2352 & [+0.1472,+0.3212] & 37/2/11 & $< .0001$\\
\bottomrule\end{tabular}\end{table}

\subsubsection{The gain is not confined to an oracle-best candidate}\label{sec:rq1-distribution}
\begin{figure}[!tbp]\centering\includegraphics[width=0.60\linewidth]{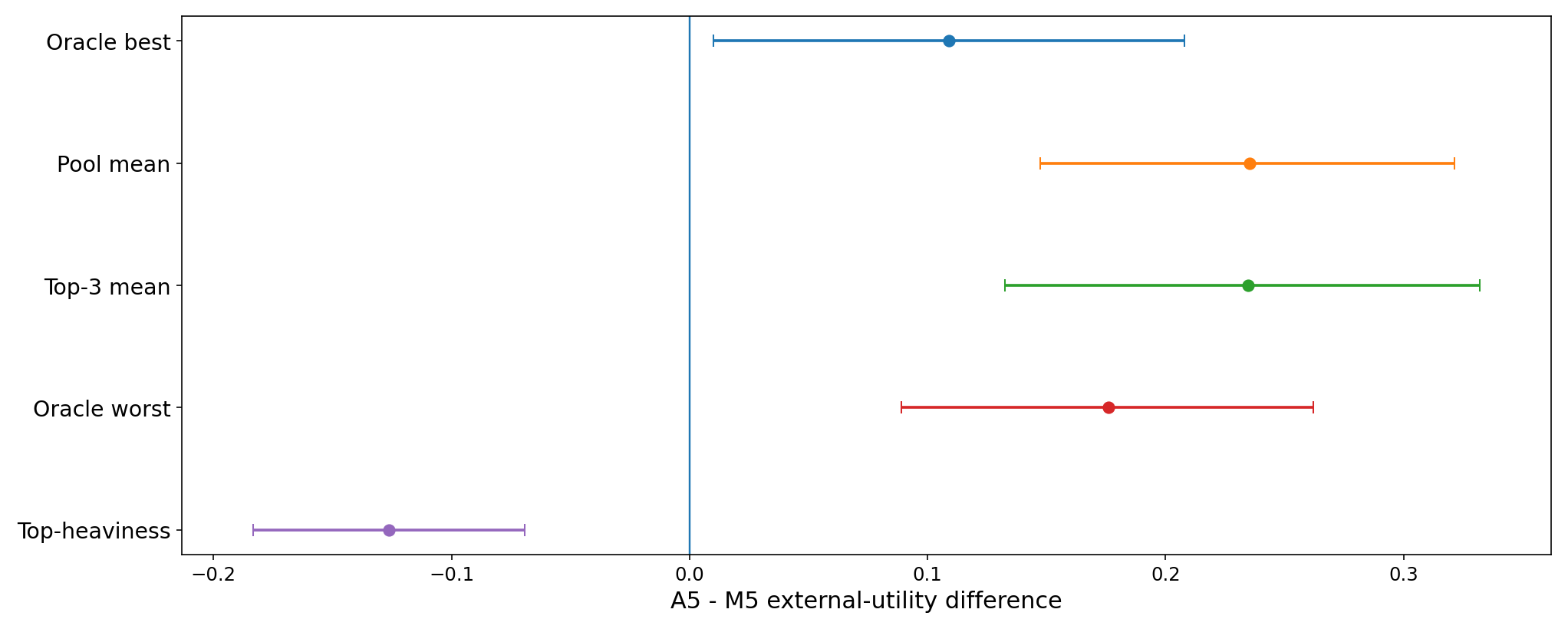}\caption{Where the A5--M5 difference occurs within the sampled possibility set. Points show brief-balanced differences with 95\% brief-bootstrap intervals. Pool mean is the primary endpoint; the remaining quantities are secondary oracle diagnostics with unadjusted intervals.}\label{fig:pool-distribution}\end{figure}

A higher pool mean could be driven by one exceptional candidate, so we also inspect the externally best candidate, top-three mean, externally worst candidate, and top-heaviness defined in Section~\ref{sec:rq-measures}. Against M5, the A5-minus-M5 differences are +0.1090 in oracle-best candidate utility (unadjusted 95\% CI [+0.0100, +0.2080]), +0.2347 in top-three mean utility ([+0.1323, +0.3320]), +0.1760 in externally worst-candidate utility ([+0.0890, +0.2620]), and -0.1262 in top-heaviness ([-0.1834, -0.0692]). The matched-control gain therefore extends across the pool rather than being carried only by one exceptional maximum. These are secondary diagnostics with unadjusted intervals and do not establish that lower top-heaviness causes the quality gain. Table~\ref{tab:distributional-diagnostics} reports the corresponding diagnostics for all three control contrasts; Figure~\ref{fig:pool-distribution} visualizes the matched A5--M5 differences.

\begin{table}[ht]\centering\small\caption{Distributional diagnostics for RQ1. These are secondary oracle descriptors of the externally evaluated pools, not selector ranks. All $\Delta$ values are A5 minus the named control.}\label{tab:distributional-diagnostics}
\begin{tabular}{lccccc}\toprule\textbf{Control} & \textbf{Best $\Delta$} & \textbf{Mean $\Delta$} & \textbf{Top-3 $\Delta$} & \textbf{Worst $\Delta$} & \textbf{Top-heaviness $\Delta$}\\\midrule
B5-self & +0.1820 & +0.2112 & +0.1960 & +0.2360 & -0.0292\\
M5 & +0.1090 & +0.2352 & +0.2347 & +0.1760 & -0.1262\\
B5-raw & +0.2170 & +0.2748 & +0.2830 & +0.2300 & -0.0578\\
\bottomrule\end{tabular}\end{table}

\subsection{RQ2: Adopted Replacements Are Externally Preferred to Their Exact Parents on Average}\label{sec:results-rq2}

Across 250 lineage competitions, the incumbent survives in 22 cases (8.8\%), a Focused challenger is selected in 161 (64.4\%), and a Structural challenger in 67 (26.8\%); 228 lineages therefore end in an adopted replacement.

\begin{figure}[H]\centering\includegraphics[width=0.62\linewidth]{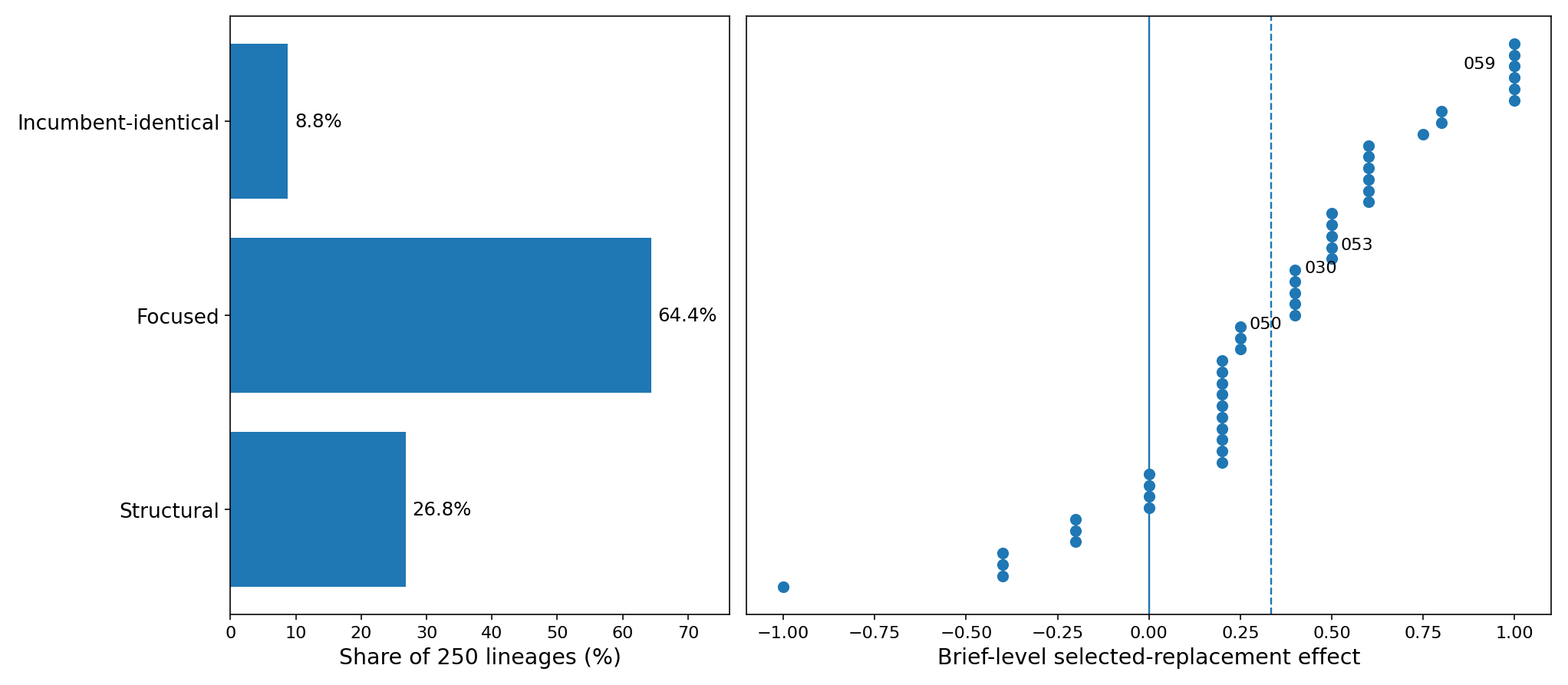}\caption{Competitive refinement separates whether a lineage changes from whether the adopted change helps. Left: final states over 250 lineages. Right: brief-level exact-parent effects among briefs with at least one adopted replacement, sorted by effect; the dashed line is the brief-balanced mean. Labels mark cases used later in the mechanism analysis.}\label{fig:competitive-refinement}\end{figure}

Across the 228 adopted replacements, candidate-weighted exact-parent preference is 0.6601. Forty-nine of the 50 briefs contribute to the primary conditional estimand. After averaging multiple replacement effects within each contributing brief, the mean brief-level centered replacement-vs-parent preference is +0.3347 (95\% CI [+0.2143, +0.4520], paired randomization $p < .0001$); among these 49 briefs, W/T/L is 38/4/7. Figure~\ref{fig:competitive-refinement} summarizes the lineage-state frequencies and brief-level exact-parent effects.

Among adopted replacements, the descriptive candidate-weighted exact-parent preferences are 0.668 for Focused replacements and 0.642 for Structural replacements.

\subsection{RQ3: Ranking Leaves Substantial Headroom; No Selector Advantage Is Established}

Two findings should be distinguished. First, the fixed A5 candidate sets contain a sizeable measured recognition gap. Under the 15-opponent external utility defined in Section~\ref{sec:rq-measures}, the highest-utility candidate already present within each five-proposal A5 set has mean utility 0.8617 across briefs. Hybrid surfaces proposals with mean Utility@1 0.6353, leaving mean Regret@1 0.2263. It selects an externally highest-utility candidate first on 16 of 50 briefs (32\%), and on 15 briefs no externally highest-utility candidate appears even in its top three.

Second, the experiment does not establish either selector as reliably superior. Base has higher Utility@1, lower regret, higher top-2 and top-3 coverage, and slightly higher NDCG, whereas Hybrid has higher exact top-1 accuracy. The primary Hybrid-minus-Base Utility@1 difference is -0.0280, with 95\% CI [-0.0950, +0.0337] and paired randomization $p = .410$. Hybrid yields higher Utility@1 on 17 briefs, equal Utility@1 on 19, and lower Utility@1 on 14. The appropriate RQ3 conclusion is therefore not selector superiority: selection is empirically separable from search and remains imperfect, while the two policies trade off different ranking outcomes without a statistically resolved Utility@1 difference. Table~\ref{tab:selector-metrics} summarizes the point estimates across the primary and secondary selector metrics.

\begin{table}[ht]\centering\small\caption{Terminal-selection point estimates on identical A5 proposal sets. Utility@1 is primary; its paired Hybrid-minus-Base difference is not statistically resolved. Remaining metrics are secondary and show mixed policy-level differences.}\label{tab:selector-metrics}
\begin{tabular}{lcc}\toprule\textbf{Metric} & \textbf{Base} & \textbf{Hybrid}\\\midrule
Utility@1 $\uparrow$ & 0.6633 & 0.6353\\
Regret@1 $\downarrow$ & 0.1983 & 0.2263\\
Exact top-1 accuracy $\uparrow$ & 0.26 & 0.32\\
External maximum in top-2 $\uparrow$ & 0.56 & 0.44\\
External maximum in top-3 $\uparrow$ & 0.82 & 0.70\\
NDCG@5 $\uparrow$ & 0.9228 & 0.9151\\
\bottomrule\end{tabular}\end{table}

\subsection{Robustness of the External Model-Based Measurement}\label{sec:measurement-robustness-results}
Across the three complete-pool comparisons, exact A/B orientations agree on 78.37\% of the 3,750 logical candidate pairs. When both orientations have judge-reported confidence 4--5, agreement rises to 92.21\% across 1,695 pairs. The global preference for whichever proposal happens to occupy physical Candidate-A position is 0.5115, close to positional parity. These diagnostics argue against a gross global position preference while leaving subtler evaluator biases possible.

For the central A5--M5 comparison, 1,003 of 1,250 logical pairs are swap-consistent. Restricting the analysis to this different, more stable subset yields A5 preference 0.6471 and a brief-balanced centered effect of +0.2780 (95\% CI [+0.1700, +0.3829], randomization $p < .0001$; brief W/T/L 37/2/11). Consensus filtering changes the estimand and can preferentially retain easier comparisons, so this does not replace the full-matrix result. Its narrower implication is that the positive matched-control direction does not depend on comparisons whose verdict reverses under exact A/B reversal. The same stability check on the 228 adopted-replacement exact-parent comparisons used in RQ2 finds 179 swap-consistent cases; among them, challengers beat their parents 126 times and lose 53, while the remaining 49 comparisons are orientation-sensitive.

Under the whitespace-delimited word-count definition in Section~\ref{sec:measurement-robustness-methods}, A5 dossiers average 520.3 words and M5 dossiers 418.1. Relative length is only weakly associated with pairwise outcome (Spearman $\rho = 0.056$, brief-cluster 95\% CI [-0.030, +0.145]). Among the 96 logical pairs spanning 20 briefs in which A5 is no longer than its M5 opponent, A5 preference is 0.573; among the 87 pairs spanning 19 briefs in which A5 is strictly shorter, preference is 0.575. These post-hoc conditioning slices preserve the positive direction when additional A5 length is absent, but they do not rule out subtler stylistic effects or other correlates of verbosity.

Finally, removing each held-out brief in turn leaves the A5--M5 point estimate positive, ranging from +0.2212 to +0.2547. Removing any complete ten-brief coverage category also preserves the positive direction, with re-estimated effects from +0.2180 to +0.2555. These are sensitivity ranges rather than confidence intervals or category-level hypothesis tests.

Taken together, the diagnostics make several narrow procedural explanations difficult to sustain: a gross Candidate-A position preference, dependence on visibly order-unstable pairs, one influential brief, one coverage category, or a simple monotonic preference for longer dossiers.

\section{Mechanism and Failure Analysis}\label{sec:mechanism}
The primary results quantify candidate-set quality, adopted-replacement quality, and terminal ranking performance, but do not by themselves show either how the held-out evaluation signal should be interpreted or where particular gains and failures enter the pipeline. We therefore first characterize that signal: what the evaluator reports attending to when its preference is stable, and what agreement, disagreement, and additional blinded replications reveal about the stability of artistic preference under the evaluation protocol. We then use the held-out protocol as a fixed diagnostic criterion, rather than as an assumption of uniquely correct artistic judgment, to inspect failure modes during lineage development and terminal recognition. The trace analyses are selected for explanatory contrast rather than statistical representativeness.

\subsection{What the External Evaluator Cited in Stable Preferences}\label{sec:rationale-analysis}
Each external judgment includes a free-text rationale. For the post-hoc analysis, the two A/B-reversed rationales of each swap-consistent directional logical pair are read jointly and coded under a frozen 12-category scheme, with one primary theme and up to two secondary themes. The reported results use a disjoint blinded 450-pair frozen-codebook sample stratified by RQ1 campaign and winner class; coding was LLM-assisted, and system identity and winner class were withheld until coding was complete. Because the sampling strata were balanced by design, category rates are reweighted to the observed campaign mixture within A5 wins and control wins; uncertainty uses brief-cluster bootstrap resampling. Full eligibility, sampling, codebook-development, blinding, coding, and category definitions are given in Appendix~\ref{app:rationale-coding}.

\begin{table}[H]
\centering
\caption{Post-hoc blinded coding of all twelve primary coded-theme categories on the 450-pair frozen-codebook sample. Rates compare how often each category is the primary coded theme in A5 wins versus control wins after reweighting the equally sampled campaign strata to the observed three-campaign mixture of the eligible corpus within each winner class. Uncertainty uses brief-cluster bootstrap resampling. The 12 intervals are exploratory and unadjusted for multiplicity.}
\label{tab:rationale-primary}
\footnotesize
\begin{tabularx}{\linewidth}{Yrrrr}
\toprule
Primary coded theme & A5 win & Control win & $\Delta$ & 95\% CI \\
\midrule
Brief / constraint fit & 21.2\% & 21.1\% & +0.1 pp & [$-$9.0, +9.4] \\
Realization feasibility / safety / maintenance & 12.1\% & 20.0\% & $-$7.9 pp & [$-$15.8, $-$0.5] \\
Conceptual specificity / distinctiveness & 6.2\% & 7.5\% & $-$1.3 pp & [$-$5.1, +2.6] \\
Conceptual legibility / directness & 5.4\% & 6.3\% & $-$0.9 pp & [$-$5.7, +3.4] \\
Material / causal consequence & 23.6\% & 20.4\% & +3.2 pp & [$-$4.9, +11.7] \\
Spatial / bodily consequence & 10.3\% & 6.4\% & +3.9 pp & [$-$1.8, +9.5] \\
Temporal / process logic & 2.6\% & 0.9\% & +1.7 pp & [$-$0.9, +4.7] \\
Spectator encounter / access & 2.2\% & 2.7\% & $-$0.4 pp & [$-$3.2, +2.1] \\
Site / process integration & 13.8\% & 3.7\% & +10.1 pp & [+3.4, +17.2] \\
Economy of means / over-elaboration & 0.9\% & 8.4\% & $-$7.5 pp & [$-$12.2, $-$3.4] \\
Visual / perceptual force & 0.4\% & 0.0\% & +0.4 pp & [+0.0, +1.3] \\
Ethical / tonal framing & 1.3\% & 2.7\% & $-$1.4 pp & [$-$4.9, +1.3] \\
\bottomrule
\end{tabularx}
\end{table}

Table~\ref{tab:rationale-primary} shows all twelve primary coded themes. The most prevalent primary themes in both winner classes are \emph{material / causal consequence} (23.6\% of A5 wins; 20.4\% of control wins) and \emph{brief / constraint fit} (21.2\%; 21.1\%), but their frequencies are very similar across winner classes. Three other categories show the clearest A5--control asymmetries in the frozen sample. Each still occurs in only a minority of wins, so these contrasts should not be read as general explanations for most evaluator decisions.

First, \emph{site / process integration} is cited as the primary theme in 13.8\% of A5 wins versus 3.7\% of control wins, a +10.1 percentage-point difference. This category concerns an existing site or institutional process---for example staff workflow, service movement, irrigation, handling, conservation, or maintenance activity---becoming part of the artwork's operation. It is distinct from whether the proposed work itself is easy to build or maintain. Second, \emph{realization feasibility / safety / maintenance} is cited in 12.1\% of A5 wins versus 20.0\% of control wins ($-7.9$ points); here the issue is the proposal's own physical plausibility, safety, reliability, reset burden, or maintenance burden. Third, \emph{economy of means / over-elaboration} is cited in 0.9\% of A5 wins versus 8.4\% of control wins ($-7.5$ points), capturing cases in which additional apparatus, media, mechanisms, or complexity is judged disproportionate to the artistic gain. This asymmetry is especially interesting because the challenger prompts explicitly discourage solving weaknesses by piling on additional apparatus, media, or mechanisms. One possible explanation is that the revision task itself creates counterpressure: producing a consequentially different challenger from an already-developed installation may often be easier by adding a mechanism or layer than by achieving a comparable change through subtraction, substitution, or reorganization. Stable rationales tell us which considerations accompanied a preference, but not whether the same alternatives will be judged the same way across repeated evaluations.

\subsection{Agreement, Disagreement, and Reproducibility in Artistic Evaluation}\label{sec:mechanism-contestable}
The rationale analysis above describes what the held-out evaluator reports attending to when a preference is stable. Yet artistic evaluation under the protocol does not reduce to a single pattern of agreement or disagreement. The positive mean RQ2 effect does not imply that every adopted intervention is preferred to its exact parent. Of the 228 adopted replacements, 179 have swap-consistent exact-parent judgments; in 53 of those comparisons, the external evaluator prefers the exact parent, while another 49 comparisons are orientation-sensitive. Those primary counts establish that exact-parent losses and presentation-order-sensitive judgments occur, but not whether particular item-level preferences reproduce across fresh evaluations or why disagreements arise. For selected diagnostic traces below, we therefore add a second independent post-hoc blinded swapped comparison under the same holistic external judging protocol. These additional judgments are not added to the primary aggregate estimates; they are used only to distinguish position robustness from independent replication and to inspect the substantive rationales behind agreement and disagreement. The cases below then use this evidence to separate three questions: how a broad description such as ``more causal spectator action'' can conceal different artistic roles; what different patterns of disagreement imply for selecting or summarizing among alternatives; and how variation within one evaluation protocol can affect an apparent disagreement between protocols.

\subsubsection{Brief 036: ``More Causal Spectator Action'' Can Play Different Artistic Roles}\label{sec:brief036-case}
Brief 036 asks: ``Design an installation about translation as a chain of minor losses, where each transfer changes a shared physical condition without representing languages as national symbols.'' Its \texttt{must\_address} condition is ``translation through successive material transfer and loss,'' and \texttt{must\_avoid} excludes ``flags, multilingual wall text, audio lessons, maps.'' Two selected Focused reconstructions of different incumbents generated for this brief are useful because both make spectator action directly cause the next material event, while the role that action plays in the governing artistic relation is different.

\begin{figure}[t]
\centering
\includegraphics[width=0.98\linewidth]{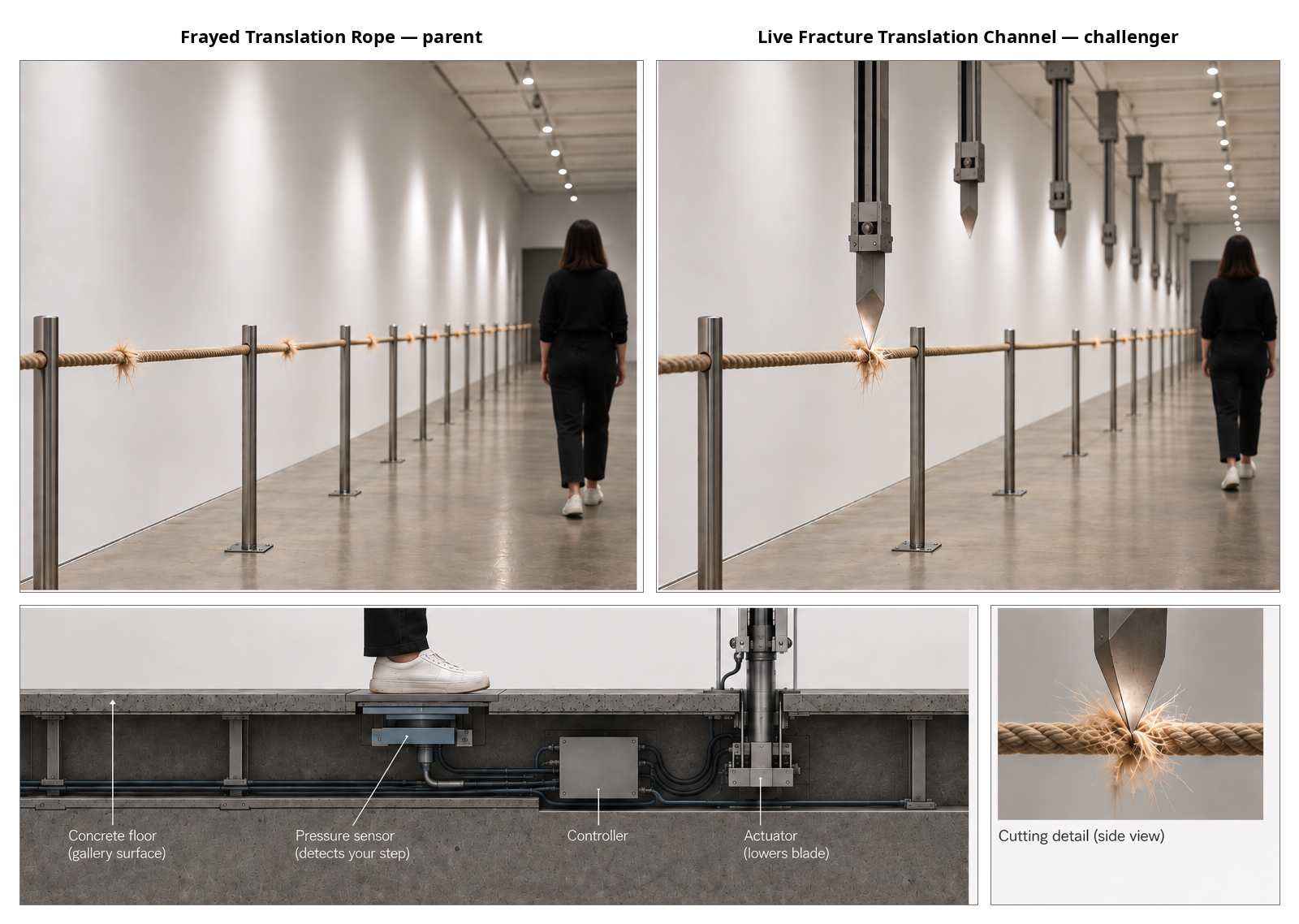}
\caption{Post-hoc explanatory visualization of the selected Focused reconstruction in Brief 036, \emph{Frayed Translation Rope} $\rightarrow$ \emph{Live Fracture Translation Channel}. Top: the parent presents progressively frayed sections as already-produced material states; in the challenger, stepping on a pressure-sensitive area triggers a corresponding blade and produces further damage live. Bottom: one plausible schematic of the trigger-to-cut relation. The specific sensor, controller, actuator, and blade geometry shown here are explanatory simplifications added after evaluation.}
\label{fig:brief036-rope}
\end{figure}

\noindent\textbf{Rope lineage.} Figure~\ref{fig:brief036-rope} shows the transformation from the incumbent parent, \emph{Frayed Translation Rope}, to the selected Focused reconstruction, \emph{Live Fracture Translation Channel}. In the incumbent, progressive fiber damage is already present along a tensioned hemp rope when the spectator encounters it. The reconstruction adds pressure-sensitive floor locations connected to actuated blades. Stepping on one of those locations triggers the corresponding blade, so the spectator's passage produces the next local cut rather than merely encountering an existing record of weakening. The original exact-parent swapped comparison prefers the parent in both orientations. Its rationales cite the sensor-driven cutting apparatus as overengineered and safety-intensive relative to the simpler material weakening already present in the parent. An additional independent post-hoc blinded swapped comparison under the same external judging protocol produces the opposite position-robust result: both judgments prefer the challenger, emphasizing that visitor-triggered cutting turns successive loss into a live change to the shared material condition rather than a preconfigured sequence of damaged states. Each swapped pair is internally consistent under position reversal, yet the two independent replications stabilize on opposite substantive readings of the same revision.

\phantomsection\label{sec:brief036-sand-case}\noindent\textbf{Sand-transfer lineage.} The parent shown in Figure~\ref{fig:brief036-sand}, \emph{Grain-by-Grain Funnel Cascade}, lets the same quartz-sand body descend automatically through successive funnels and calibrated meshes; each stage retains part of the material, so the amount continuing downward decreases. The selected Focused reconstruction, \emph{Hand-Off Sand Transfer Loop}, preserves that successive loss but changes how the material advances: the next transfer occurs only when a visitor operates the next stage, releasing the diminishing sand body onward while residue remains behind. The spectator's action is therefore not merely an additional interaction around the process; it is the action that performs the brief-required successive transfer. The original exact-parent swapped comparison prefers this challenger in both orientations, citing a clearer and more embodied chain of transfer and residue than in the automatic cascade. An additional independent post-hoc blinded swapped comparison also prefers the challenger in both orientations. Its rationales are substantively consistent with the first replication, again emphasizing visitor-operated hand-offs, visible residue, and the progressive diminution of the shared material across successive transfers. The sand lineage therefore yields four aligned judgments across two independent swapped replications, with closely related substantive rationales. Figure~\ref{fig:brief036-sand}, introduced in Section~\ref{sec:introduction}, visualizes this transformation. The evaluated challenger specifies ten sealed chambers with hand-operated valves and calibrated meshes; the reduced five-stage cascade, visible visitor, and specific valve details in the rendering are post-hoc explanatory choices.

The contrast also shows why ``more causal spectator action'' is too coarse to describe the artistic significance of a revision. In the sand lineage, spectator action performs the brief-required successive transfer itself; in the rope lineage, it instead triggers an added apparatus that produces further damage without itself transferring material from one stage to the next. The sand revision therefore maps more directly onto the brief's required relation between transfer and loss. The relevant distinction is not simply whether spectator action causes a material change, but what role that action plays in the work's central operation. This closer fit may help explain why the sand challenger is preferred in all four judgments while the rope preference reverses across independent replications, but the rationales do not isolate brief alignment as the cause, so this remains a hypothesis.

The rope lineage exposes a second, evaluative complication. The two independent swapped replications settle on opposite preferences even though each replication is internally position-robust, and their rationales foreground different properties of the work. In our own artistic reading, the challenger is substantially stronger because the spectator's ordinary passage becomes part of the work's operative causal structure, whereas the parent is comparatively inert. This is an authorial counter-reading rather than a human-subject evaluation. Notably, the authorial reading conflicts with the first external replication but broadly aligns with the second. If the external evaluator can support more than one coherent artistic value frame rather than consistently adhering to a single one, human--system disagreement becomes conditional on which frame is realized: it appears under the first external reading and largely disappears under the second. The case therefore separates two questions that are easy to conflate: what a revision changes within the artistic operation, and how consistently that change is valued across evaluative readings.

\subsubsection{Within-Protocol Disagreement: Predominant Preferences and Unresolved Rankings}\label{sec:mechanism-disagreement-forms}
\begin{figure}[t]
\centering
\includegraphics[width=0.90\linewidth]{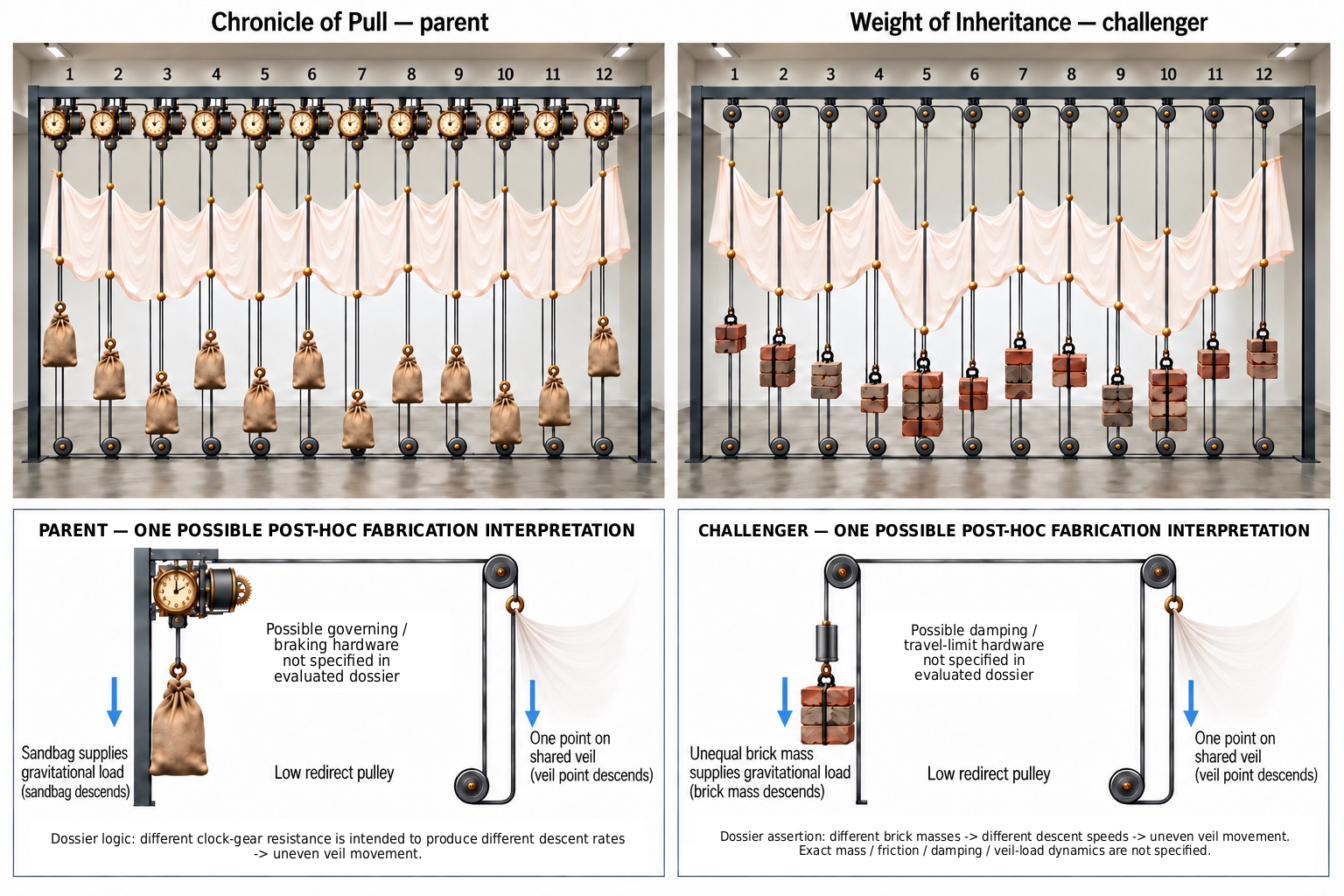}
\caption{Brief 030, \emph{Chronicle of Pull} $\rightarrow$ \emph{Weight of Inheritance}. Top: parent and selected Focused challenger. Bottom: post-hoc schematics of the motion logic stated in the dossiers. The illustrated brake/drum, routing, and damping are explanatory implementation choices rather than evaluated mechanism details.}
\label{fig:brief030}
\end{figure}

\noindent\textbf{Brief 030: a predominant preference with a substantive counter-reading.} Figure~\ref{fig:brief030} shows the parent, \emph{Chronicle of Pull}, and the selected Focused challenger, \emph{Weight of Inheritance}, together with a post-hoc schematic of their intended motion logic. Brief 030 asks for inherited obligation to become concrete and uneven while avoiding family photographs, heirlooms, handwritten letters, and sentimental domestic staging. Its \texttt{must\_address} condition is ``inherited obligation as uneven material relation,'' while \texttt{must\_avoid} excludes ``family archive, domestic set, nostalgic soundtrack, confession.'' In \emph{Chronicle of Pull}, twelve sandbag weights descend while cables and pulleys transmit their movement to different points of one shared voile curtain. Each sandbag is coupled to a separate frozen analog clock whose gear train is assigned a different resistance. The dossier states that these resistance differences are intended to produce different descent rates, so the veil moves downward in irregular pauses and drops over a 30-minute cycle. The sandbags are not specified as equal in mass, and the dossier does not provide engineering detail beyond this intended clock-resistance-to-descent relation.

The opportunity memo already proposes the main replacement before challenger generation: remove the clock-driven sandbags and use reclaimed bricks of unequal mass pulling the same veil through comparable cable-and-pulley paths. The selected Focused challenger, \emph{Weight of Inheritance}, follows that hypothesis. It removes both the clocks and the sandbags and places twelve reclaimed bricks, specified as ranging from 2 to 15 kg, on individual guides. The dossier attributes their different descent speeds to the mass differences and again describes the shared veil descending unevenly, now over a 12-minute cycle.

The source-level change is therefore narrower than saying that the challenger simply makes the work ``more material.'' Both proposals are kinetic and both retain an uneven time-based descent of the veil. What changes is the stated source of that unevenness:

\begin{center}
\textbf{Parent:} differing clock-gear resistance $\rightarrow$ differing load descent $\rightarrow$ uneven veil movement\\
\textbf{Challenger:} differing brick masses $\rightarrow$ dossier-asserted differing descent speeds $\rightarrow$ uneven veil movement
\end{center}

The second chain is the challenger's stated mechanism, not an engineering result demonstrated by the experiment. The dossier does not specify enough about guide angle, friction, veil load, damping, or other forces to establish how mass differences alone would produce the claimed speed differences. Figure~\ref{fig:brief030} therefore schematizes the intended relation rather than validating it.

The original external exact-parent swapped comparison splits. One judgment prefers the challenger because the unequal brick masses make inherited obligation more directly material; the reversed judgment prefers the parent for retaining the clock-mediated temporal structure and what the judge calls a stronger sense of bodily implication. The latter phrase is not physically unpacked in the rationale. An additional independent post-hoc blinded swapped comparison does not reproduce this orientation split: both judgments prefer the challenger, again emphasizing the direct material relation between unequal loads and inherited obligation. Across the four judgments, the challenger is therefore preferred three times and the parent once.

The resulting pattern is not symmetric disagreement between two equally supported preferences: the challenger is preferred in three of four judgments. The single parent-preferring judgment nevertheless gives the disagreement substantive content, because its rationale privileges the clock-mediated temporal structure rather than merely reversing the label. Because these are independent model invocations rather than observations of a persistent human judge, the trace does not demonstrate within-person ambivalence. It instead raises a question different from the rope case: when an otherwise predominant preference contains a coherent minority reading, should aggregation simply erase that reading, or preserve it as information about an alternative evaluative frame?

Brief 050 shows a more distributed form of within-protocol disagreement: rather than a minority alternative to a predominant reading, the three position-balanced listwise calls over the same candidate set assign first place to three different interruption strategies. The brief asks: ``Develop a work about interrupted ritual that stays secular and socially legible without candles, altars, incense, prayer language, or spectacle of collective healing.'' Its \texttt{must\_address} condition is ``interrupted ritual through a secular social operation,'' while \texttt{must\_avoid} excludes ``candles, altar imagery, incense, prayer, healing-event aesthetics.''

\noindent\textbf{Threaded Pause: three calls, three preferred interruption strategies.} The parent, \emph{Threaded Pause}, places a half-finished brightly colored tapestry on a 3 m $\times$ 2 m motorized industrial loom where volunteers continue weaving the same work. After five minutes, a safety-rated rotary cutter severs the warp at its center and stops the loom, leaving a visible rupture. The Focused challenger---generated under the title \emph{Threaded Pause (Reconstructed)}---removes the cut: after the same five-minute period the motor stops and a brief high-frequency tone sounds, while the warp remains intact. The Structural challenger, \emph{Resonant Pause}, keeps the cut but adds a sub-second white-noise burst and synchronized red LED flash.

All three candidates enter the three position-balanced listwise comparisons, and each call gives a different substantive answer. One ranks \emph{Resonant Pause} first because the cut, sound burst, and flash produce the strongest sensory interruption. A second ranks the original \emph{Threaded Pause} first because the physical cut already provides a necessary rupture, while the added audio/visual apparatus in \emph{Resonant Pause} dilutes that necessity and adds complexity. The third ranks \emph{Threaded Pause (Reconstructed)} first because the motor halt and tone are read as a cleaner auditory-kinetic interruption that avoids a more visually gimmicky rupture. These three rankings produce the 3/3/3 Borda tie; the subsequent pointwise tie-break retains the parent. The informative part of the trace is therefore not retention itself, but that the three position-balanced calls resolve three distinct interruption strategies differently: (1) the original physical cut, (2) a non-cut motor-stop/tone interruption, and (3) the physical cut plus added sound/flash. The 3/3/3 tie therefore reflects instability over which form of interruption is preferable, not repeated judgments of one common modification.

Taken together with the rope lineage, these traces illustrate three distinct decision situations. In Brief 030, three of four external judgments support the challenger, so a predominant choice remains available while a coherent minority rationale can still be retained. In the rope lineage, the same binary parent--challenger comparison divides 2--2 across two independent swapped replications, so the available held-out evidence does not establish a reproducible preference between the two alternatives. In \emph{Threaded Pause}, the three internal listwise calls each place a different interruption strategy first, so first-place preference is distributed across three alternatives rather than split within one binary comparison. These are not directly comparable rates of disagreement because the comparison formats differ, but they create different decision problems: whether to preserve a minority rationale alongside a predominant choice, report an unresolved binary preference, or retain a distributed multi-alternative result rather than force a single winner.

\subsubsection{Within-Protocol Variation Can Complicate Cross-Protocol Disagreement}\label{sec:mechanism-cross-protocol}
The rope lineage already shows that independent held-out replications can stabilize on opposite preferences for the same binary comparison. The Procession lineage adds a stable internal comparator, allowing us to ask how such held-out variation affects an apparent disagreement between the internal and held-out protocols.

\noindent\textbf{Procession Grid Freeze.} The parent, \emph{Procession Grid Freeze}, uses a 4 m $\times$ 4 m pressure-sensitive LED floor grid in which a blue light wave advances like a procession; after three complete traversals, an automatic timed command cuts downstream power and freezes the line mid-route. Both challengers replace that timed halt with nearly the same basic intervention: a participant-operated red STOP button triggers an official-style announcement and freezes the downstream LEDs. The important difference between them is spatial and social centrality. The Focused challenger, \emph{Procession Grid Interruption}, places its console near the grid's terminus, away from the procession itself. The selected Structural challenger, \emph{Bureaucratic Halt Grid}, places the console on a raised platform at the center of the grid, visible from all sides, so the act of stopping occurs inside the procession and becomes a conspicuous public exercise of authority. The Structural dossier also makes the frozen line a spatial dead-end around which spectators linger and negotiate the halted route.

Here the internal listwise judgments are fully consistent across the three position-balanced calls. In all three calls, \emph{Bureaucratic Halt Grid} ranks first, \emph{Procession Grid Interruption} second, and \emph{Procession Grid Freeze} third, yielding Borda totals of 6/3/0. The rationales repeatedly reward the participant-controlled bureaucratic act and, specifically when distinguishing the two challengers, the Structural version's central placement and stronger integration of the stop authority with the procession; the automatic timed halt is criticized for lacking participant agency and a sufficiently explicit social operation. The original held-out exact-parent swapped comparison then prefers \emph{Procession Grid Freeze} to \emph{Bureaucratic Halt Grid} in both orientations, although both judgments are low-confidence. Its rationales read the STOP console and prerecorded command as a theatrical or game-like overlay, while the parent's interruption remains intrinsic to the moving procession. An additional independent post-hoc blinded swapped comparison under the same external judging protocol produces the opposite result in both orientations, now with confidence 4 and 5: \emph{Bureaucratic Halt Grid} is preferred because participant-controlled stopping is read as giving the interruption a specifically social, secular, and institutional force.

The internal comparator consistently prefers \emph{Bureaucratic Halt Grid}. The first external swapped comparison consistently prefers its parent, producing an apparent disagreement between the internal and held-out protocols. The second independent external swapped comparison instead consistently prefers \emph{Bureaucratic Halt Grid}, bringing the two protocols into agreement. The available evidence therefore does not support a stable opposition between the two protocols: whether this trace appears to contain cross-protocol disagreement depends on which of the held-out evaluator's competing readings is realized.

The external rationales make this difference substantively interpretable. Participant-controlled bureaucratic stopping is read in one replication as an unnecessary theatrical overlay and in the other as socially consequential authority. Replication therefore does more here than reveal non-reproducibility in the held-out preference: it changes whether the case should be described as a disagreement between evaluation protocols at all.

Taken together, Sections~\ref{sec:brief036-case}--\ref{sec:mechanism-cross-protocol} show that evaluative disagreement in artistic tasks cannot be characterized by a single agreement rate or attributed uniformly to presentation order or undifferentiated judgment noise. Several questions have to be separated. Does a preference survive A/B reversal? Does it recur across independent evaluations? When judgments diverge, do they leave a predominant preference accompanied by a coherent minority reading, an unresolved binary split across replications, or a multi-alternative ranking with no dominant first choice? And when two evaluation protocols appear to disagree, does that difference persist across replications, or does it depend partly on variation within one protocol?

The rationales matter because these distinctions can correspond to different accounts of what is artistically consequential rather than merely to unexplained label changes. Human--system disagreement can likewise be conditional rather than global: an authorial reading may conflict with one coherent model reading while aligning with another. These observations do not imply that every disagreement is equally meaningful, but they show why its structure and rationale can themselves be diagnostically informative rather than something to collapse automatically into a single consensus ordering.

These distinctions do not change the role of the main swapped protocol. Exact A/B reversal controls presentation-order effects within each logical pair and, applied uniformly across the benchmark, supplies the standardized held-out criterion used for aggregate system comparisons. Independent replication asks a different and stronger item-level question that the primary experiment was not designed to estimate: whether the same artistic preference recurs across fresh judgments. The additional replications therefore refine the interpretation of selected mechanism traces rather than the aggregate RQ1 or RQ2 results.

\subsection{Failure Modes During Lineage Development}\label{sec:mechanism-transformations}
Section~\ref{sec:representation} introduced the scaffold stakes $\rightarrow$ artistic operation $\rightarrow$ realization. Having characterized the evaluation signal and its limits above, the lineage traces now ask how potentially consequential alternatives can be lost or misjudged during the system's own development process. The two cases are author-selected illustrations rather than a representative sample. In Brief 053, a substantial revision passes the challenger-eligibility gate but produces almost no change in aggregate internal score and is discarded; a separate post-hoc blinded swapped comparison under the held-out protocol prefers that discarded challenger in both orientations. In Brief 038, a spatially substantial alternative is removed earlier because the same challenger-eligibility gate strengthens a stated constraint beyond the wording of the brief; a separate held-out comparison still prefers the parent in both orientations, but for a different material-coherence concern. The first case therefore diagnoses a sensitivity failure relative to the held-out criterion, while the second diagnoses an unsupported gate decision without showing that the error caused a loss under that criterion.

\begin{figure}[t]
\centering
\includegraphics[width=0.93\linewidth]{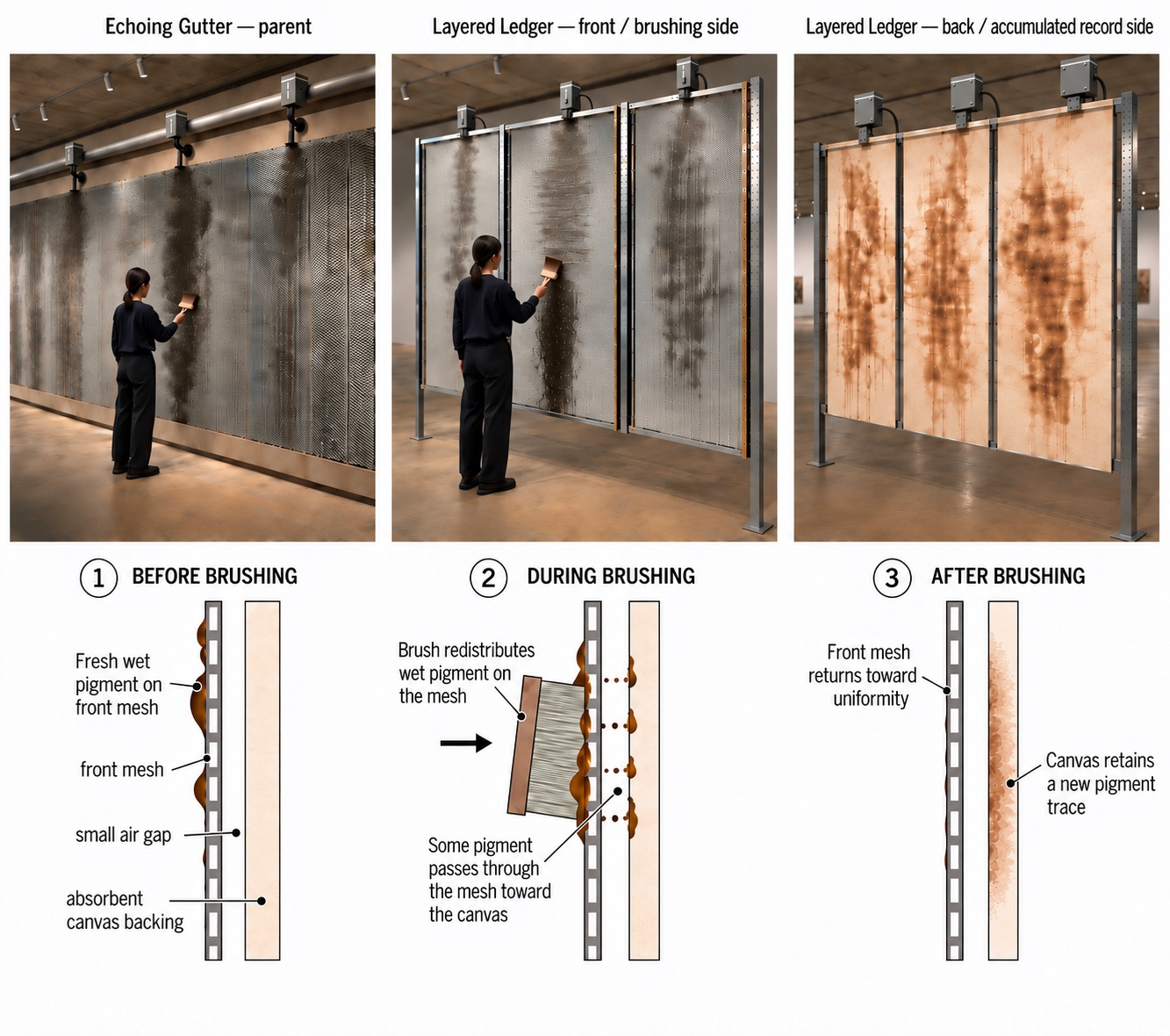}
\caption{Brief 053, \emph{Echoing Gutter} $\rightarrow$ \emph{Layered Ledger}. Top: the parent and the Structural challenger from the brushing side and the accumulated-record side. Bottom: one plausible interpretation of how brushing could redistribute wet pigment on the mesh while transferring part of it to the canvas backing. The mesh--canvas gap, rear access, and pigment-delivery hardware are post-hoc fabrication choices rather than details fixed by the evaluated dossier.}
\label{fig:brief053}
\end{figure}

\subsubsection{Brief 053: Internal Scoring Can Be Insensitive to Substantial Revisions}
Brief 053 asks for contested maintenance using canvas, galvanized mesh, and hand-mixed pigment, with every component repairable in view during opening hours. Its \texttt{must\_address} condition is ``contested maintenance through repairable canvas, mesh, and pigment,'' while \texttt{must\_avoid} excludes ``hidden repair, polished finish, digital monitoring, craft nostalgia.'' In the parent, \emph{Echoing Gutter}, a reservoir releases a line of pigmented water onto a six-meter galvanized-mesh curtain. A visitor then brushes the wet streak across the mesh until the surface returns toward a more uniform tone. Canvas is already present, but only as border strips around the mesh. The parent therefore uses the required canvas without making it part of the damage--repair sequence.

The Structural challenger, \emph{Layered Ledger}, moves that already-required canvas behind the mesh. In the generated challenger dossier, brushing still spreads the wet pigment across the metal front, but part of the liquid is also pressed through the mesh onto the absorbent canvas backing. The two surfaces can therefore retain different consequences of the same repair action: the front becomes more uniform while the backing receives another pigment trace. Repeated repair can reduce the currently visible mark on the mesh while adding to a record behind it.

The physical difference can be stated without an evaluative claim:

\begin{center}
\textbf{Parent:} new stain $\rightarrow$ brushing $\rightarrow$ visible stain is reduced\\
\textbf{Challenger:} new stain $\rightarrow$ brushing $\rightarrow$ front stain is reduced + pigment transfers to backing
\end{center}

The exact transfer rate, mesh aperture, pigment viscosity, canvas spacing, and rear-view arrangement are not specified as fabrication-ready parameters; Figure~\ref{fig:brief053} shows one possible implementation. Two challengers were generated in this lineage. The Focused challenger failed the challenger-eligibility gate, while the Structural challenger, \emph{Layered Ledger}, remained eligible. Under the two-candidate branch of the lane selector, the incumbent and the sole eligible challenger are assessed independently by pointwise scoring rather than by the three-way Borda procedure. \emph{Echoing Gutter} received a mean internal score of 0.779 and \emph{Layered Ledger} 0.775, so the incumbent remained the lineage survivor. The substantial change in what the central maintenance action produces therefore changed the aggregate internal score by only 0.004.

Because \emph{Layered Ledger} was not adopted, it had no exact-parent comparison in the main RQ2 experiment. We therefore ran a separate post-hoc blinded exact-parent comparison under the same holistic external judging protocol, using the original generated \emph{Layered Ledger} dossier unchanged. Across the two A/B orientations, the external evaluator preferred \emph{Layered Ledger} both times, with confidence 4 when the challenger appeared as B and confidence 5 when it appeared as A. Both rationales foreground the same distinction that is only weakly reflected in the internal scores: repair in the challenger does not simply restore the visible surface toward baseline but simultaneously deposits an accumulating material record on another surface.

The case therefore exposes a concrete sensitivity failure in internal selection relative to the held-out diagnostic criterion. The issue is not merely that the two proposals receive similar scores. A substantial change in the causal and experiential consequences of the central operation produces almost no change in aggregate internal assessment, and the resulting selection discards the proposal preferred in both orientations of the direct external comparison. This suggests that independent pointwise scoring can compress distinctions that become consequential when parent and challenger are compared directly. One possible design response is therefore to supplement absolute candidate scoring with an explicit assessment of the parent--challenger delta, rather than relying exclusively on independently produced proposal scores.

\subsubsection{Brief 038: Hard Gating Can Amplify Interpretive Errors}
\begin{figure}[t]
\centering
\includegraphics[width=0.98\linewidth]{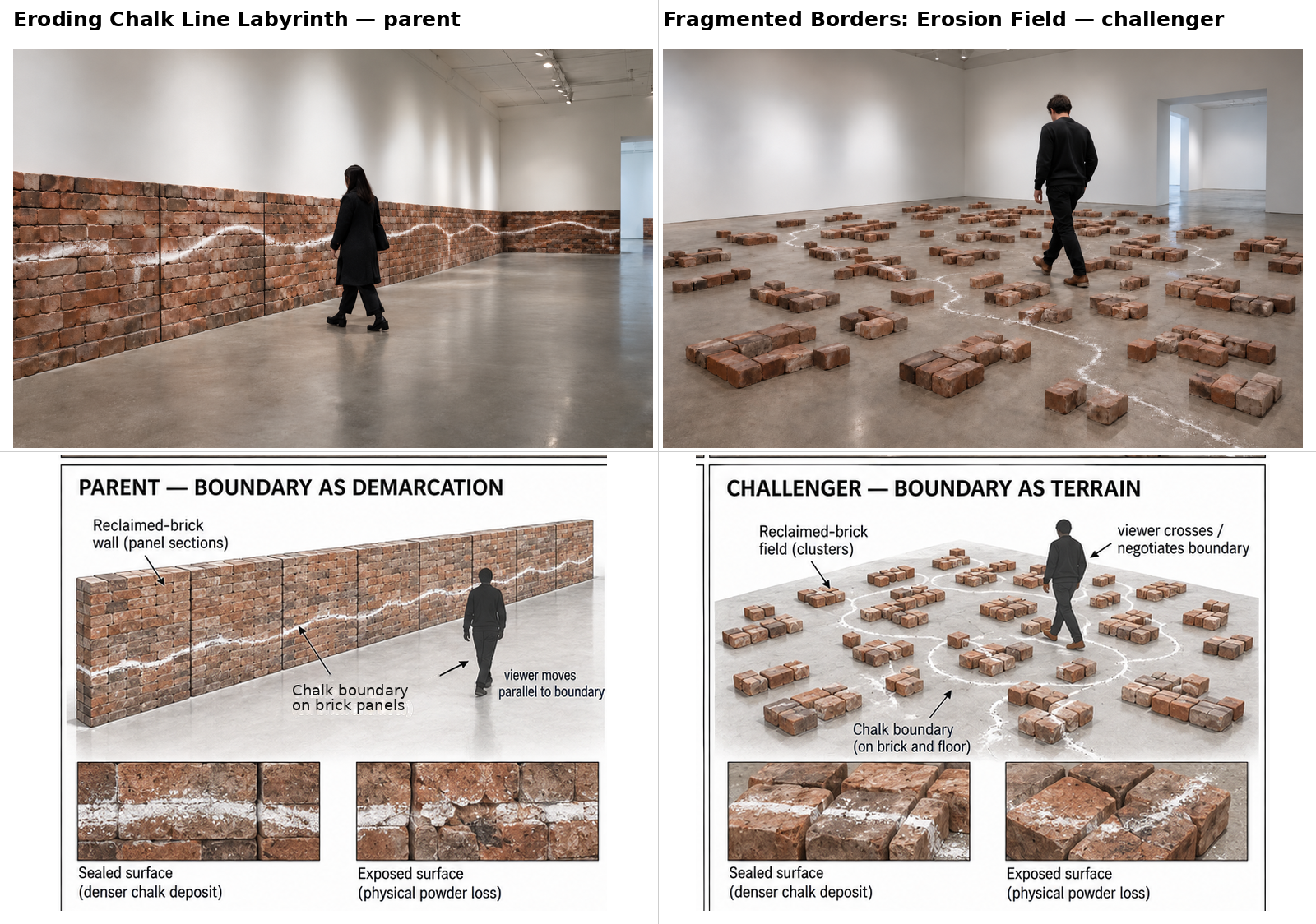}
\caption{Brief 038, \emph{Eroding Chalk Line Labyrinth} $\rightarrow$ \emph{Fragmented Borders: Erosion Field}. Top: wall-based parent and floor-based Structural challenger. Bottom: simplified diagrams of the changed spatial relation and the proposed sealed/exposed weathering logic. The depicted slab arrangement and weathering/fabrication details are explanatory choices added after evaluation.}
\label{fig:brief038}
\end{figure}

Figure~\ref{fig:brief038} shows the transformation examined in Brief 038, from the wall-based parent to the floor-based Structural challenger. The brief constrains the work to chalk, reclaimed brick, and rainwater-safe sealant and requires a disputed boundary to remain readable after partial weathering. Its \texttt{must\_address} condition is ``disputed boundary through chalk, brick, and partial weathering,'' while \texttt{must\_avoid} excludes ``maps, flags, fencing, legal-document display.'' The parent, \emph{Eroding Chalk Line Labyrinth}, uses reclaimed-brick panels lining the gallery perimeter, with a continuous chalk boundary running across their frontal surfaces. Selective sealing and periodic wetting are intended to make segments weather at different rates. The spectator mainly follows the perimeter and watches the boundary change on the wall.

The Structural challenger, \emph{Fragmented Borders: Erosion Field}, moves the same basic material vocabulary onto the floor. Low reclaimed-brick slabs form an irregular field and the chalk boundary passes through it. The installation is periodically exposed to water from above, with the dossier allowing natural precipitation or a controlled roof-drip system, while sealant protects selected sections of the chalk and is intended to wear away over time. The visitor must cross the line, follow it, step around slabs, or choose another route through the field. Thus the concrete spatial change is from a boundary primarily viewed while moving alongside it to a boundary physically encountered in the route through the room.

\begin{center}
\textbf{Parent:} move alongside a chalk boundary on the perimeter wall\\
\textbf{Challenger:} move through a floor field in which the chalk boundary crosses the route
\end{center}

The recorded challenger-eligibility gate rejected the challenger before lane comparison because its dossier allows chalk to be reapplied if legibility falls below a threshold. The gate treated this as incompatible with the requirement that the boundary ``remain readable after partial weathering,'' explicitly reasoning that readability had to persist ``without intervention.'' The benchmark brief contains no such no-intervention requirement. The hard rejection therefore rests on an unsupported strengthening of the stated constraint rather than on an explicit contradiction between the challenger and the brief. This does not establish that the challenger should have been preferred, but it does identify an error in the recorded basis for excluding it.

A separate post-hoc blinded exact-parent comparison helps distinguish the gate's reasoning error from its consequence in this case. The held-out evaluator prefers the parent in both A/B orientations, with confidence 3 and 4, but for a different reason. The challenger states that sealant protects selected chalk sections from water while the installation is periodically wetted; yet the same dossier also describes those protected sections beginning to fade while adjacent unsealed chalk remains comparatively intact. As written, and without an additional mechanism that would expose the two sets of sections differently, this erosion sequence is internally inconsistent: the unsealed chalk is exposed to the water from the outset. Thus the gate rejects the challenger on the basis of an unsupported requirement, whereas the held-out evaluator identifies a separate problem that is actually present in the written proposal. Correcting the gate's reasoning would therefore have kept the challenger available for comparison, but the available held-out evidence does not indicate that doing so would have produced a preferred replacement.

The broader problem is architectural. A semantic misreading inside a soft assessment can in principle be outweighed or corrected by later evidence; the same misreading inside a hard gate terminates the alternative before comparative evaluation occurs. Hard gating can therefore amplify an evaluator's interpretive error into exclusion before later comparative evidence can distinguish a genuinely weak alternative from one rejected for the wrong reason. One possible response is to reserve binary rejection for violations directly supported by explicit brief constraints and carry interpretation-sensitive or plausibly remediable concerns forward as penalties, uncertainty annotations, or risk flags. The present experiment did not compare such a policy.

\subsection{Terminal Selection Errors Arise at Different Stages}\label{sec:mechanism-selection-errors}
The preceding subsection concerns failures during lineage development. Even candidates that survive into the fixed A5 pool can still be lost during terminal recognition. The RQ3 aggregate identifies recognition headroom but does not reveal where ranking errors enter. We therefore inspect a post-hoc stage-specific contrast within the Hybrid policy itself. For each brief, we compare external Utility@1 for the final Hybrid top choice with that of Hybrid's pointwise leader before the finalist tournament. Thus the diagnostic is $\mathrm{Utility@1}_{\mathrm{Hybrid\ final}}-\mathrm{Utility@1}_{\mathrm{Hybrid\ pointwise}}$, not the primary Hybrid-minus-Base contrast.

The tournament changes top-1 on 9 of 50 briefs, improving external Utility@1 on 4 and reducing it on 3; two further changes leave utility unchanged. The mean change is +0.0027 (95\% bootstrap interval [-0.0160, +0.0220], $p = .844$). The experiment therefore does not establish that the tournament stage is beneficial or harmful on average. The cases below are post-hoc explanatory traces selected from conspicuous Hybrid-versus-Base regressions. Base is used only to identify those regressions; the mechanism analysis itself follows Hybrid's pointwise screen and finalist tournament.

\noindent\textbf{Brief 034 --- pointwise screening ranks the external maximum outside the finalist set.} The operative task concerns names that do not fit administrative forms and requires a reversible wall-based intervention that leaves existing seating untouched and can be removed without trace. Its \texttt{must\_address} condition is ``misfit names and administrative forms through reversible wall-based operation,'' while \texttt{must\_avoid} excludes ``personal data collection, adhesive residue, explanatory survey, mock application forms.'' The externally highest-utility A5 proposal, \emph{Gliding Name Ribbon (reconstructed)}, reaches the reference-set ceiling of 1.000, meaning that it is preferred to all 15 control proposals in both presentation orientations. Across the full benchmark, 15 of 250 A5 candidates (6.0\%) reach this ceiling, spanning 13 of 50 briefs. Hybrid's pointwise stage nevertheless gives \emph{Gliding Name Ribbon} an internal mean of 0.675 and ranks it fifth, outside the three-candidate finalist set. Its pointwise assessment identifies one explicit liability: the proposed magnetic attachment assumes a steel substrate behind plaster; without that substrate, the stated installation method would require damaging the wall. Production/institutional viability is consequently scored 0.45. That low viability score is one contributor, not a sufficient explanation of the exclusion. As a simple diagnostic, replacing only the 0.45 viability score with the theoretical maximum 1.00 while holding the other nine pointwise scores fixed would raise the mean only to 0.730, still below the fourth-place score of 0.775 and the finalist cutoff of 0.793. Hybrid instead ranks \emph{Transient Registry: Hand-Held Reveal} first pointwise and leaves it first after the tournament; its external utility is 0.283. The case therefore exposes a broader mismatch between Hybrid's multidimensional pointwise profile and the held-out external utility: the externally strongest candidate is scored low enough across the internal profile to miss pairwise comparison despite its external-utility maximum. The steel-substrate concern is one visible liability within that profile, not a demonstrated single cause of exclusion.

\noindent\textbf{Brief 066 --- the decisive finalist comparison is itself unresolved.} The brief asks for domestic routines to enter public administration, shifting repetition from private care to collective procedure without recreating a home. Its \texttt{must\_address} condition is ``domestic routine transformed into collective procedure,'' while \texttt{must\_avoid} excludes ``domestic set, kitchen imagery, family anecdote, cozy nostalgia.'' Hybrid's pointwise stage ranks \emph{Civic Pulse -- Stamped Transit} first; its held-out external utility is 0.333. One of the three finalists is \emph{Civic Cycle -- Stamped Chores Activate Municipal Maintenance}, one of two A5 proposals tied for the external maximum at 1.000. The tournament therefore compares these two candidates directly. In one orientation it prefers \emph{Civic Pulse} with confidence 5; under exact reversal it prefers \emph{Civic Cycle} with confidence 5. After both judgments are mapped back to proposal identity, their head-to-head result is a logical tie. Each candidate also beats the third finalist, leaving them tied on Copeland score and on the secondary orientation-level pairwise points; the next tie-break is pointwise mean, so \emph{Civic Pulse} remains first. The two orientation rationales emphasize different properties---the municipal-vehicle and mist-ledger mechanism of \emph{Civic Pulse} in one presentation, and the more direct chore-to-public-maintenance stamping relation of \emph{Civic Cycle} in the other---but the saved pair does not establish a stable comparative preference between them. The case isolates a different limitation of the finalist tournament: reaching the comparative stage is not sufficient to correct an earlier pointwise misranking if the decisive head-to-head evidence is itself presentation-order unstable. Once an external-maximum candidate and the pointwise leader collapse to a logical tie under exact reversal, the tournament has no stable comparative signal with which to overturn the earlier ordering, and its tie-break falls back to the pointwise mean that favored the original leader. Additional pairwise comparison can therefore repair pointwise recognition only when it supplies discriminative evidence that is stable enough to survive presentation reversal.

\noindent\textbf{Brief 044 --- position-stable finalist wins can still lower held-out utility.} The brief asks for a museum-foyer work about unequal waiting that operates during school visits, tolerates touching, and requires no attendant beyond normal front-of-house staff. Its \texttt{must\_address} condition is ``unequal waiting through touch-tolerant public operation,'' while \texttt{must\_avoid} excludes ``queues created by the work, fragile parts, long instruction text, gamification.'' Hybrid's pointwise stage ranks \emph{Staggered Ascension of Translucent Spheres} first, with external utility 0.367. The three finalists are \emph{Staggered Ascension}, \emph{Unequal Path} (external utility 0.167), and \emph{Delayed Reveal Wall} (0.667). The tournament promotes \emph{Unequal Path}.

Unlike Brief 066, the relevant pairwise evidence is position-stable. \emph{Unequal Path} beats \emph{Staggered Ascension} in both A/B orientations with confidence 5, and also beats \emph{Delayed Reveal Wall} in both orientations with confidence 4. In the comparison with \emph{Staggered Ascension}, the comparator favors \emph{Unequal Path}'s visible sand flow and textured floor for making unequal waiting bodily, tactile, and spatially consequential, while describing the ceiling-sphere proposal as more abstract or passive. Against \emph{Delayed Reveal Wall}, it again favors the embodied sand-floor operation and describes the delayed-wall mechanism as more generic or trigger-like.

The failure is therefore not instability but stable misalignment between the tournament's comparative preference and the held-out external measure: the tournament consistently selects a candidate with lower external utility than either of its finalist competitors. The external maximum in the full A5 pool, \emph{Echoing Steps} at 0.767, had already been excluded before the tournament, so this case contains two distinct recognition losses: pre-tournament screening removes the external maximum, and subsequent pairwise comparison moves the recommendation further downward from 0.367 to 0.167.

Taken together, the three traces separate terminal-recognition failure into three mechanisms: pre-tournament screening mismatch, presentation-order instability in direct comparison, and position-stable pairwise preference that remains misaligned with the held-out external measure. Brief 066 shows how an order-sensitive head-to-head can leave the tournament without a stable comparative signal with which to overturn the pointwise result; Brief 044 shows that position-stable comparison can still favor a candidate with lower held-out utility. Brief 034 exposes a different failure again: a strong held-out candidate never reaches direct comparison at all. These mechanisms call for different remedies and are obscured when terminal selection is evaluated only through the utility of the final top-ranked proposal. Stage-specific tracing is therefore necessary not only to identify that recognition failed under the held-out criterion, but to distinguish why. The cases remain explanatory rather than frequency estimates and do not change the unresolved aggregate result for the tournament or the primary RQ3 comparison.

\section{Discussion}\label{sec:discussion}
\subsection{Candidate Construction, Revision, and Recognition Can Diverge}
For contemporary-art concept development, the central methodological implication of the experiment is that three consequential stages can diverge under evaluation: candidate-set construction, lineage transition, and terminal recognition. Consequently, a weak rank-1 proposal can arise for quite different reasons: the system may have generated a weak field of alternatives, adopted a revision that is worse than the state it replaced, or failed to recognize the strongest surviving proposal.

The empirical evidence is correspondingly asymmetric. A5 candidate sets score higher than all three planned controls, and adopted replacements show a positive measured effect relative to their exact parents on average, whereas terminal selection remains unresolved; RQ3 shows that stronger externally measured proposals often already exist within the fixed A5 set without being surfaced first. This asymmetry matters for creative-agent evaluation: candidate-set quality, the value of adopted interventions, and terminal recognition should be measured separately, because a strong or weak first-ranked output alone does not reveal where the underlying process succeeded or failed.

\subsection{The Full Structured-Search Package Yields Higher Measured Candidate-Set Quality}
The matched M5 comparison provides the strongest evidence for the full AIrtist development procedure relative to substantially matched generic iteration. M5 begins from the same self-refined parents and preserves the same lineage count, successor count, incumbent retention, challenger eligibility, and lane-comparison scaffold, while A5 additionally uses field-context construction, specialized multi-role review, opportunity synthesis, preservation constraints, and differentiated Focused and Structural roles. The +0.2352 complete-pool effect therefore supports the full structured-development package under the external evaluation. It does not isolate a single causal mechanism: A5 changes both how inference is organized and how much contextual and analytical inference is supplied.

Separating those contributions would require further controlled comparisons rather than one idealized ablation. Useful tests would include inference-budget-matched structured versus generic reasoning and, where feasible, component ablations that remove field context, specialized review, opportunity synthesis, or differentiated challenger roles while keeping the remaining pipeline as comparable as possible.

The broader implication therefore concerns how open-ended search should be studied, not a claim that the present experiment has isolated the source of the measured gain. Iterative critique and revision are already established in systems such as Self-Refine and ResearchAgent \cite{madaan2023selfrefine,baek2025researchagent}. AIrtist makes the local move more explicit by specifying what a revision should preserve, what it is allowed to replace, and what kind of transformation it is attempting. Search is often characterized by depth, branching factor, sample count, critique rounds, or voting procedures. This suggests treating the semantics and permissions of a search move as experimental variables in their own right, alongside search width and inference budget.

\subsection{Contestable Refinement Separates Diagnosing a Weakness from Accepting a Revision}
Competitive refinement makes a distinction that ordinary revise-and-overwrite pipelines tend to blur: identifying a weakness is not the same as having found a better replacement. That distinction is particularly important in installation concept development, where repairing one diagnosed relation can alter the material, spatial, or spectator logic that gave the incumbent its identity. Revision is therefore treated as a hypothesis to be tested against the existing state rather than as progress by definition.

The observed outcomes are consistent with this design logic. Across 250 lineages, 22 retain the incumbent and 228 adopt a challenger; among the adopted replacements, exact-parent evaluation shows a positive measured replacement effect relative to the displaced parent on average (candidate-weighted preference 0.6601; brief-balanced centered effect +0.3347; Section~\ref{sec:results-rq2}). Read together, these results show that development need not be equated with mandatory change: the system can leave an existing state in place, while the revisions it does select tend, on average, to improve measured proposal quality relative to the states they replace. The important separation is therefore between proposing a change and earning its adoption.

\subsection{Agreement and Disagreement Have Multiple Stability Dimensions}
Section~\ref{sec:mechanism-contestable} shows that presentation-order robustness, reproducibility across independent evaluations, and agreement across evaluative perspectives are distinct properties. A comparison can remain stable under A/B reversal yet change across independent replications, while another can reproduce consistently. Apparent disagreement between internal and held-out evaluation can also disappear when the held-out comparison is independently repeated, and an authorial reading can conflict with one coherent model reading while aligning with another.

The broader implication is that disagreement should not automatically be modeled as noise around a single latent artistic ordering. Section~\ref{sec:mechanism-contestable} instead exposes several decision situations: a predominant preference accompanied by a coherent minority rationale, an unresolved binary split across independent replications, and a multi-alternative ranking with no dominant first choice. These situations should not be collapsed into one generic uncertainty signal. Aggregation can identify a predominant choice in the first case, whereas the latter cases may be better represented as unresolved or distributed preferences. In all of them, preserved rationales can reveal which properties support competing readings. Creative-AI evaluation may therefore require both a decision rule when one candidate must be selected and a representation of evaluative plurality when disagreement itself is informative. Repeated comparison, abstention, ties, minority judgments, distributed rankings, and preserved rationales become useful not simply as robustness devices but as ways of distinguishing uncertainty from competing readings.

\subsection{Structured Revision May Trade Greater Integration for Greater Complexity}
The rationale asymmetries suggest a possible trade-off in structured revision. A5 wins are more often associated with site / process integration, whereas control wins are more often associated with realization feasibility / safety / maintenance and economy of means / over-elaboration. These patterns are secondary and occur in only a minority of wins, but their opposition suggests a testable possibility: structured development may sometimes trade greater site or process integration against feasibility, economy of means, or lower production burden.

This suggests several testable questions. Does structured development move proposals along an integration--complexity frontier rather than improving every property simultaneously? At which stage does additional apparatus enter: diagnosis, opportunity synthesis, or challenger generation? Do Focused and Structural interventions differ systematically in this respect? A source-level analysis of parent--challenger changes could test these possibilities directly by tracking added and removed mechanisms, material dependencies, maintenance requirements, and site integrations rather than inferring them from evaluator rationales.

This possible trade-off also suggests design alternatives for the system itself. Challenger generation could include an explicitly subtractive or economy-constrained lane alongside Focused and Structural reconstruction; opportunity synthesis could surface added production burden explicitly alongside the targeted conceptual gain; and an artist-facing interface could expose alternatives that trade stronger site integration against lower technical or institutional complexity instead of collapsing both into one ranking. These provide concrete design hypotheses for testing the trade-off rather than merely describing it.

\subsection{Different Recognition Failures Require Different Remedies}
RQ3 leaves terminal recognition unresolved even though stronger externally measured candidates often already exist in the five-proposal pool. The mechanism traces show that this headroom can arise at different stages of selection. Adjacent research-ideation systems report related gaps between generation and self-evaluation \cite{si2025ideas,gottweis2025coscientist}, though in different tasks.

Section~\ref{sec:mechanism-selection-errors} localizes three distinct reasons why terminal ranking can fall short under held-out external utility. An external-maximum candidate can be screened out before finalist comparison by the pointwise surrogate; an external-maximum finalist can reach direct comparison yet fail to displace the pointwise leader when exact A/B reversal collapses the pair to a tie; and a position-stable tournament preference can still select a proposal with lower held-out utility. These cases distinguish pre-finalist surrogate mismatch, reversal-sensitive within-protocol disagreement, and position-stable criterion disagreement.

These are not the same ranking problem. Surrogate mismatch concerns shortlist construction: if held-out utility is the target diagnostic, pointwise scoring may need recalibration or a wider finalist set. Reversal-sensitive comparisons instead call for uncertainty handling---additional comparison, abstention, or preserving the tie. When internal and held-out preferences remain opposed under the recorded comparison procedures, the problem is different again: because held-out utility is model-based rather than ground truth, the first question is which evaluative criteria differ, not how to reproduce the external evaluator. The cases are diagnostic, not frequency estimates; the post-hoc final-minus-pointwise analysis also does not show whether the tournament helps on average. Recognition should therefore be evaluated stage by stage, while artist-facing rank should allocate attention rather than present a definitive artistic verdict; Section~\ref{sec:future-negotiation} develops that consequence.

\subsection{Explicit Domain Grounding Creates a Negotiation Surface}
AIrtist's domain grounding encodes a recognizable \emph{working position}: enacted artistic operation over topical illustration, necessary material and spatial relations over arbitrary styling, specific spectator relations over generic participation, field differentiation over first-obvious formats, and revisions that address the diagnosed relation rather than merely add explanation or spectacle. The methodological advantage of making these commitments explicit is not that they become authoritative, but that the assumptions steering search become inspectable. The system records what it intends to preserve, what it treats as the dominant liability, which nearby format it seeks to escape, and what transformation it authorizes.

Once those commitments are explicit, they also become experimental variables. Future studies can vary individual grounding assumptions while holding the rest of the pipeline fixed, compare alternative field maps or critical positions on the same brief, and measure whether different working positions generate systematically different proposal sets rather than only different scores. The same inspectability also creates an interaction question: how should artists be allowed to negotiate the assumptions steering search? Section~\ref{sec:artist-facing} develops that question at the interface level.

\section[Intended Artist-Facing Use: Idea Search as a Substrate for Negotiated Co-Creativity]{Intended Artist-Facing Use: Idea Search as a Substrate\\for Negotiated Co-Creativity}
\label{sec:artist-facing}

The evaluated system is an autonomous concept-development backend rather than an interactive co-creative interface. Its intended artist-facing use begins from an early-stage creative situation in which an artist has a direction but not yet a specification: they may know what matters, which conditions or materials constrain the problem, and which obvious solutions they want to exclude while remaining uncertain about what the work should become. A conventional generative interface often treats the prompt as a specification---the user states what is wanted and the model attempts to produce it---whereas early creative work may also require the formulation of the problem to change as possible responses become more concrete. Human--AI design-space research has made this co-evolution explicit by representing emerging problem formulations and candidate solutions as jointly evolving parts of design-space exploration \cite{chen2025coexploreds}.

We therefore use an information-retrieval analogy in a restricted sense. The free-text premise identifies what is at stake and functions like a provisional query; \texttt{must\_address} conditions protect pressures the artist does not want development to lose; \texttt{must\_avoid} conditions remove solution families already known to be unwanted; and site, material, institutional, or production requirements further constrain the region to be explored. The resulting input specifies an under-determined development problem rather than a target artifact.

\begin{figure}[H]
\centering
\includegraphics[width=0.84\linewidth]{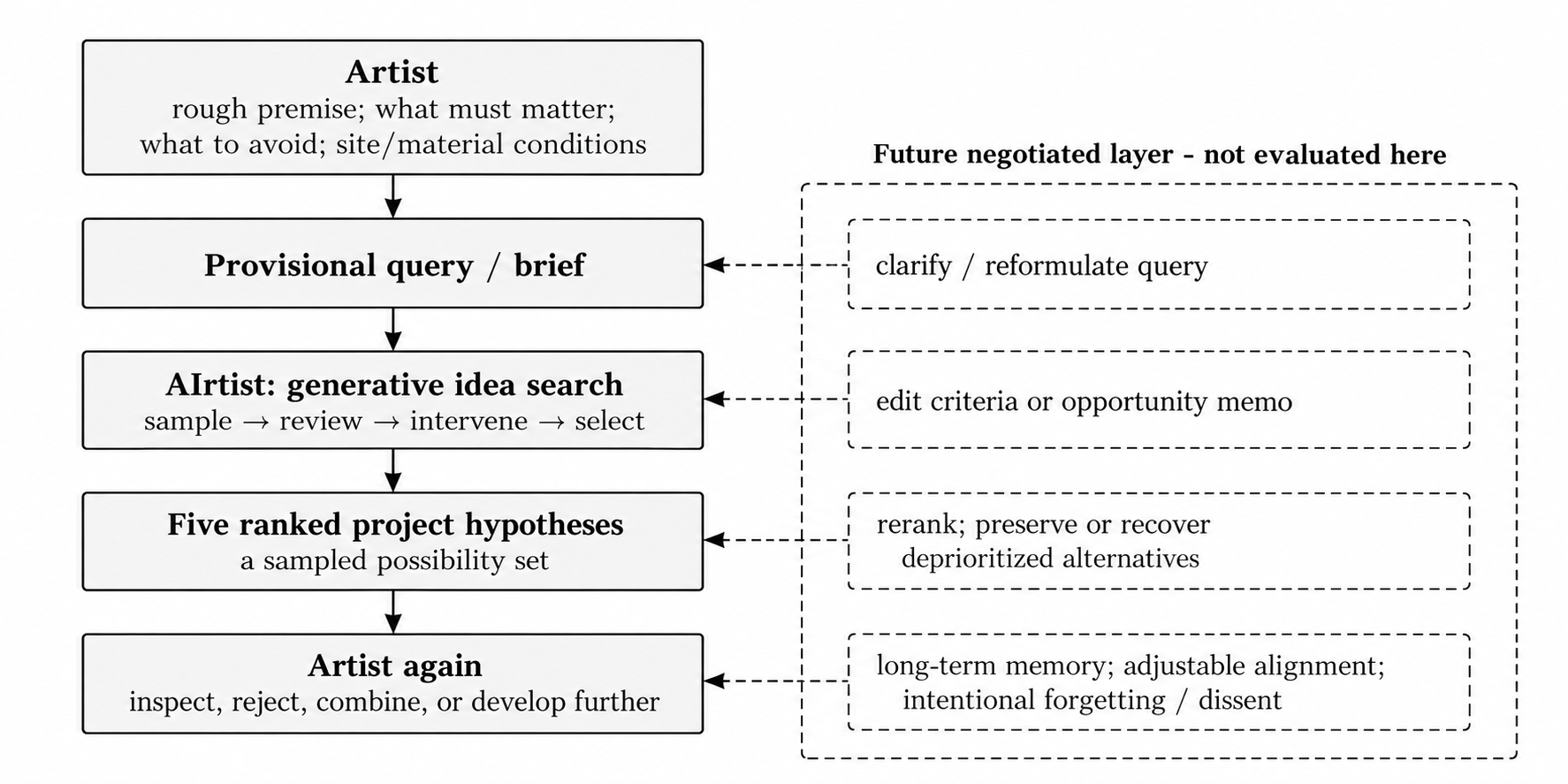}
\caption{From autonomous idea search to a possible future negotiation layer.}
\label{fig:artist-facing-flow}
\end{figure}

AIrtist then performs generative search over proposal states: candidate directions are constructed, reviewed, transformed, preserved or displaced, and finally ranked. The resulting five dossiers are comparatively developed project hypotheses whose artistic operation, spatial and material logic, spectator relation, and production implications are made explicit as described in Section~\ref{sec:architecture}. They are starting directions for further artistic work, not five finished artworks from which the system has identified a correct one. Figure~\ref{fig:artist-facing-flow} summarizes this transition from a provisional artist-authored brief through autonomous idea search to a sampled possibility set and sketches the future negotiation layer discussed below.

The remainder of this section develops two extensions suggested by this sketch: negotiation of search commitments within a run, and longitudinal memory and personalization across runs.

\subsection{Artist-in-the-Loop: Negotiating the Search Process}\label{sec:future-negotiation}
We use \emph{artist-in-the-loop}, by analogy with human-in-the-loop, for a configuration in which the artist can intervene in selected search commitments without turning every internal model call into a conversational step. Empirical work with artists indicates both that domain expertise remains consequential when using generative AI and that artistic co-creative practice is shaped by ongoing control, intuition, and adaptation to system affordances \cite{eisenmann2026expertise,rozental2026neither}.

The central extension is to make not only generated candidates but also the commitments steering search open to artist intervention. Three intervention points follow directly from the current architecture. The first is \emph{query negotiation}. If the initial brief is provisional rather than a complete specification, the system could detect unresolved constraints, tensions between \texttt{must\_address} conditions, or ambiguity about what is intended to remain open, then ask a small number of targeted questions before committing search resources. The relevant research question is not simply whether clarification improves proposal scores, but when clarification helps articulate an artist's intention and when it instead prematurely determines the problem.

The second is \emph{opportunity-memo negotiation}. Before challenger generation, an artist could inspect, edit, or lock memo fields; request an alternative diagnosis; or ask different agents to formulate competing readings of the same incumbent. An artist could accept the diagnosis but reject the proposed transformation, protect a mechanism the model wants to remove, declare that an inefficient material process is essential, or deliberately pursue a direction the default quality model regards as too didactic, decorative, spectacular, or familiar. A disagreement over what deserves protection, which liability should organize the next move, or which transformation is worth testing could then produce distinct search trajectories rather than revisions conditioned on a single interpretation.

The third is \emph{recoverable selection}. The current interface exposes all five lineage survivors, but candidates displaced during within-lineage selection are not exposed to the artist, while final rank order can still obscure the structure and evaluative uncertainty of the surviving set. A future interface could preserve minority and unresolved alternatives, cluster proposals that are closely related, and make visible whether candidates differ primarily in artistic operation, material or spatial logic, or spectator relation rather than treating five outputs as five equally distinct directions. It could also make visible when plausible alternative readings support different proposals, allowing the artist to inspect and recover those alternatives instead of treating the top-ranked proposal as definitive. Criterion-specific reranking could further allow comparison by conceptual necessity, feasibility, public or ethical risk, or distance from an artist's habitual solutions; the interface could flag comparisons whose ranking changes under position reversal or independent re-evaluation, let the artist inspect the competing rationales behind those judgments, and allow a deprioritized branch to be restored to the active search. Because potentially useful alternatives can be lost during lineage selection and stronger measured survivors can still be ranked below weaker ones, recoverability would serve not only as an interface convenience but as a safeguard against premature narrowing at multiple stages of search.

This changes what AI initiative would mean. A proactive system could ask questions, point out contradictions, propose transformations, criticize a direction, or refuse an unsafe implementation, but each such action can also shift the formulation of the artistic problem. Artist-in-the-loop search would therefore require more than adding conversational turns: the interface would need to make sufficiently visible what the system is proposing to preserve or change and where the artist can accept, reject, or redirect that steering. The aim is selective involvement rather than continuous micromanagement: an artist might delegate broad initial search, intervene when the system surfaces a consequential conflict, and reclaim control when a diagnosis, transformation, or ranking decision would otherwise narrow the directions available for further development.

\subsection{Longitudinal Collaboration, Memory, and Aesthetic Enclosure}
The current AIrtist has no persistent model of an individual artist. Every run uses the same fixed search machinery and bounded working criteria. Long-term creative collaboration, however, creates an obvious role for memory. Retrieval and personalization could make recurring concerns, materials, rejected clichés, philosophical commitments, past projects, and unresolved ideas available to later searches. Such memory also creates a possible failure mode that we call \emph{aesthetic enclosure}. A system that becomes increasingly good at predicting what an artist has previously accepted may progressively reduce the chance of encountering what the artist has not yet learned to want. Personalization can therefore become another route to fixation rather than simply better alignment. Adjacent studies already show that generative assistance can contribute to design fixation and homogenization of human ideation \cite{wadinambiarachchi2024fixation,anderson2024homogenization}.

Possible countermeasures include different temporal layers of memory, intentional forgetting, adjustable degrees of alignment, or separate agents in which one remains closely aligned while others deliberately retrieve or generate dissenting and unfamiliar directions. Their purpose would be to let personalization accumulate useful continuity without silently turning an artist's past choices into a boundary on future search.

Longitudinal collaboration would also require visible creative-data governance. An artist should be able to inspect what personal material is being treated as precedent, decide what may be retained or forgotten, and distinguish persistent artistic commitments from temporary experiments that should not harden into a permanent profile. In this sense, memory policy becomes part of the creative interface rather than only a background data-management choice.

\section{Limitations and Threats to Validity}\label{sec:limitations}

\subsection{Validity of the External Model-Based Evaluation}\label{sec:construct-validity}
\textbf{A strong but model-based external evaluator.} The principal outcomes in this study are derived from blind holistic pairwise comparisons performed by GPT-5.6 Sol using the extended-reasoning configuration specified in Section~\ref{sec:external-eval}. At the time of the experiment, GPT-5.6 Sol was OpenAI's flagship model and was described by OpenAI as its strongest model yet \cite{openai2026gpt56sol}. General benchmark strength does not by itself establish validity for contemporary-art judgment, but using a high-capability reasoning model matters for a task that requires comparison of long, structurally complex proposals rather than application of a simple surface metric. Reasoning effort was not a preregistered experimental factor. The choice of High was informed by the absence of a material High--Extra High difference in preliminary development-set checks and by the essentially tied ToneBench results described in Section~\ref{sec:external-eval}; nevertheless, the reported external judgments remain conditional on the selected High configuration. Every proposal pair is evaluated under the same model configuration, instructions, and blind A/B decision format, so comparisons across experimental conditions do not depend on changing evaluators or evaluation procedures. All principal outcomes nevertheless come from one model and configuration, and the degree to which its judgments correspond to those of professional artists, curators, producers, and other practitioners remains to be established directly.

\textbf{There is positive empirical evidence for human correspondence in adjacent evaluation tasks.} LLM-based judging is now an established methodology for open-ended model evaluation: Zheng et al. report that strong LLM judges such as GPT-4 agree with human preferences at rates above 80\% on MT-Bench and Chatbot Arena, comparable in that setting to human--human agreement \cite{zheng2023llmjudge}. More relevant to the present task, recent studies have tested model judges against human evaluation of creative and early-stage conceptual work. Edwards et al. find that reasoning-enabled vision-language judges evaluating early engineering concepts approach expert-equivalent performance on measures including uniqueness, creativity, and drawing quality, and in some comparisons reach or exceed expert--expert agreement \cite{edwards2026aijudges}. Addis et al. compare ChatGPT evaluations with Consensual Assessment Technique judgments of creative outputs produced by workers in cultural and creative industries; AI evaluations show internal consistency comparable to expert judges, and replacing one human judge with the AI evaluator does not reduce panel reliability \cite{addis2026creative}. A Nature Communications study of open-ended scientific ideation likewise reports encouraging alignment between expert and LLM judgments in a dedicated human-validation study, particularly for originality \cite{ruan2026divergent}. These settings are not contemporary-art evaluation, but together they provide concrete empirical grounds for expecting a high degree of correspondence between a strong reasoning-model evaluator and professional human judgment in at least some adjacent open-ended creative and conceptual tasks.

\textbf{That correspondence is task-dependent rather than guaranteed.} Creative evaluation is especially challenging because open-ended outputs lack a single ground truth. LitBench, for example, finds 73\% agreement with human preferences for the strongest off-the-shelf judge on creative writing, while specialized reward models reach 78\% \cite{fein2026litbench}. The broader evidence therefore supports high human correspondence as a plausible expectation, not as a property that can be transferred automatically from one creative domain to another. Contemporary-art installation proposals combine conceptual, historical, material, spatial, and institutional considerations in a configuration not directly tested by any existing benchmark we identified.

\textbf{The present protocol probes several threats to measurement robustness.} Rather than assuming the external judge to be infallible, the main experiment probes its behavior under exact A/B order reversal, confidence-restricted consensus analysis, proposal-length diagnostics, and leave-one-brief and leave-one-category perturbations. The matched-control direction survives these tests. Exact reversal is particularly relevant because presentation-order effects are a documented concern in LLM-based pairwise evaluation; the length analysis likewise addresses the possibility that a judge simply rewards more elaborate responses \cite{zheng2023llmjudge}. The additional blinded replications in Section~\ref{sec:mechanism-contestable} probe a different property from A/B reversal: whether an item-level preference recurs across independent evaluations under the same protocol. The diagnostic cases show that position robustness and independent reproducibility need not coincide. This does not alter the role of swapped comparisons in the primary experiment: they provide a standardized held-out procedure that controls presentation order, and the principal claims concern aggregate effects across many pairs rather than the permanent stability of each individual artistic preference. The additional replications instead limit stronger item-level interpretations of a single swap-consistent pair. These checks cannot establish agreement with professional human judgment, but they make it less plausible that the principal aggregate result is driven by presentation order, proposal length, or dependence on a single brief or coverage category.

\textbf{Internal and external evaluation are deliberately separated.} AIrtist's internal ten-dimensional working model shapes review and ranking through explicit concerns such as prompt fidelity, enacted tension, artistic-operation necessity, field distinctiveness, spatial and visual encounter, material necessity, spectator specificity, reception resilience, and production/institutional viability. The external evaluator instead receives complete anonymized proposals and makes a holistic A/B judgment without access to system identity, lineage history, internal scores, or the external candidate utilities later derived from its judgments. The two evaluations necessarily attend to some of the same substantive properties: an external measure that was indifferent to whether a proposal was coherent, materially consequential, spatially specific, or artistically necessary would not be measuring the construct the system was designed to improve. The important separation is therefore not absence of conceptual overlap, but absence of access to AIrtist's internal scores and decisions and the use of a distinct holistic judgment procedure.

\textbf{The underlying conception of proposal quality remains normative.} AIrtist favors operational necessity, material and spatial specificity, explicit spectator relations, field differentiation, resistance to generic additive spectacle, reception resilience, and plausible institutional realization. These are explicit working commitments for the constrained installation-ideation problem studied here, not neutral or exhaustive criteria of artistic quality. Other artistic and curatorial positions may value decorative excess, explicit pedagogy, deliberate impracticality, institutional antagonism, or other properties differently. Making the commitments explicit makes the search procedure inspectable and contestable; it does not convert them into universal criteria for contemporary art.

\textbf{Evaluator rationales are diagnostic rather than independent validation.} The pair-specific free-text rationales used in the Mechanism and Failure Analysis reveal what the evaluator reports attending to. The coded analysis identifies limited between-group asymmetries in themes such as site / process integration, realization feasibility / safety / maintenance, and economy of means / over-elaboration; these themes do not dominate evaluator rationales overall. They are useful for interpreting the observed preference patterns but are not a separate source of professional artistic judgment or causal evidence about why one proposal is artistically superior. Verdict and rationale originate from the same evaluator. The post-hoc thematic coding is additionally LLM-assisted rather than independently human-coded, and its preserved artifact does not retain the exact coding-model configuration; it should therefore remain an exploratory mechanism diagnostic rather than an independent validation layer.

\textbf{Professional human validation is the next test, not a prerequisite for interpreting the present comparison.} The strongest claim supported here remains comparative: under a disclosed, blind, high-capability model-based evaluation instrument, AIrtist produces the candidate-set and exact-parent effects reported in Section~\ref{sec:results}. Existing human-validation studies in adjacent creative and concept-evaluation domains, together with the aggregate stability of the principal effects under the robustness perturbations described above, give positive reason to expect a high degree of correspondence with professional human judgments. A dedicated validation study with practicing artists, curators, producers, and related professionals is nevertheless needed to measure that correspondence directly and, more importantly, to determine whether the direction and magnitude of the AIrtist effects persist under professional contemporary-art evaluation.

\subsection{Benchmark Generalizability and Text-to-Work Validity}\label{sec:benchmark-text-validity}
The study evaluates 50 held-out commission-style briefs, IDs 026--075, disjoint from the 25 briefs available during system development. The main matched-control direction survives removal of every individual brief and every complete coverage category. This supports the aggregate comparison on the held-out benchmark, but it should not be confused with evidence from a natural sample of contemporary-art commissions.

The benchmark briefs are LLM-generated commission-style tasks rather than briefs written by practicing artists during actual project development. They were constructed to cover five deliberately balanced forms of pressure: thematic/conceptual, site-specific, material-constrained, institutional/production-constrained, and anti-cliche/difficult. These categories are useful for coverage and sensitivity analysis, but they are not an empirical taxonomy of contemporary-art practice, and their equal frequency is artificial. The experiment therefore tests controlled generalization across unseen synthetic tasks, not generalization to the idiosyncratic language, incompleteness, contradictions, private references, stylistic commitments, and evolving intentions that may appear in real artist-authored briefs.

The common commissioning context narrows the domain further. Proposals are interpreted within a temporary or medium-duration contemporary-art museum commission with a museum-controlled footprint and a shared production envelope. The results therefore do not establish performance under other commissioning regimes, such as public art, artist-run or commercial-gallery contexts, substantially lower-budget practice, or performance-centered production with different institutional constraints.

The benchmark size also places a specific boundary on subgroup interpretation. Each coverage category contains ten briefs. Leave-one-category-out analysis is useful as a robustness check of the overall matched-control direction; it is not evidence that AIrtist performs differently across artistic categories. Likewise, individual success and failure cases should not be interpreted as prevalence estimates for particular artistic mechanisms.

Beyond benchmark generalization, the study has a text-to-work validity gap: the evaluated objects are structured textual dossiers for unrealized installations. Text can omit qualities that would become apparent only through drawing, sound, scale model, embodied rehearsal, material sampling, spatial demonstration, or fabrication, and a coherent dossier can still fail when produced. This gap is particularly consequential in installation practice: sound behaves differently in actual rooms, materials wear unpredictably, visitors depart from intended routes, access and fire requirements alter spatial arrangements, natural light changes, repeated interaction modifies the work, and institutional labor that appears minor in prose may become constitutive in practice. The external evaluation therefore measures proposals as linguistically represented and can reason about realized behavior only counterfactually; no engineering, conservation, accessibility, fabrication, installation, maintenance, commissioning, or audience study validates the proposed works.

\subsection{Generalization Across Generation Models}\label{sec:model-generalization}
All core generation and internal decision conditions use \texttt{openai/gpt-oss-120b}, so the A5--control comparisons cannot be attributed to differences in the underlying generation model. The unresolved question is how the value of structured development changes as base-model capability increases. A stronger model may produce better initial incumbents, but installation concept development is an open-ended and under-specified task with no known optimal completion or obvious quality ceiling at which further diagnosis, alternative generation, and comparison become unnecessary. As base models improve, the useful role of structured development may therefore shift from correcting relatively evident weaknesses toward identifying subtler conceptual, material, spatial, or spectator-level opportunities among already strong proposals. There is consequently no clear reason to expect stronger base models to make structured development redundant, although the magnitude of its additional value may change. A direct scaling test would hold the architecture and evaluation procedure fixed while varying the generation model or reasoning capability, and measure both incumbent quality and the resulting A5--control effect.

\subsection{Field Context as Search Material, Not Art-Historical Verification}\label{sec:field-knowledge-validity}
The field-context stage is not intended to build an authoritative art-historical repository, establish global novelty, or generate remakes of specific artworks. Its role is narrower and operational: it supplies downstream review and opportunity synthesis with associative material about nearby artistic lines, recurring formats, possible cliches, productive differences, and contextual tensions. Recalled works, artists, texts, and neighboring practices can therefore function as inspirations, anti-inspirations, or cues for what a proposal might escape without the experiment treating them as verified art-historical evidence. Under this interpretation, the field map is search material rather than a claim about the true structure of contemporary art.

Model-mediated recall nevertheless creates an information-quality boundary. It can be incomplete, inaccurate, culturally narrow, or anachronistic, and an erroneous field neighborhood can steer later reasoning toward irrelevant or misleading precedents. Provenance-bearing retrieval could improve factual grounding, broaden the evidence available to the system, and make specific precedent claims inspectable. It would not be an unambiguous upgrade, however. Retrieved material can be noisy, redundant, unevenly relevant to the artistic pressure in the brief, or overly anchored to literal documented precedents; using it effectively would require retrieval ranking and synthesis rather than simply inserting more sources into downstream prompts. A retrieval-based alternative would introduce different trade-offs among associative usefulness, provenance, coverage, noise, and search focus.

A useful next experiment would compare recall-only, retrieval-only, and hybrid field-context conditions while holding the downstream architecture fixed. The relevant question is not merely whether retrieval increases factual accuracy, but whether it improves proposal quality and field-aware differentiation without narrowing search around the most easily retrieved precedents or increasing derivative reuse.

\section{Conclusion}\label{sec:conclusion}
This paper formulates early-stage contemporary-art installation development as a computational problem: given an under-specified artist-authored brief, develop several project hypotheses for what the artwork itself could become. The difficulty is not merely one of search breadth. In installation practice, changes to material causality, spatial organization, spectator position, or institutional procedure can alter the artistic operation that gives a proposal its identity rather than simply improve its execution. A locally plausible repair can therefore weaken the proposal as a whole. AIrtist is designed around this non-monotonicity: it maintains multiple proposal lineages, distinguishes what should be preserved from what most needs intervention, generates differently scoped challengers from the same incumbent, and allows the incumbent itself to survive.

Across 50 held-out briefs, AIrtist produces a stronger measured five-proposal set than all three planned controls; against the substantially matched shared-parent M5 condition, the centered complete-pool effect is +0.2352. Because A5 and M5 begin from the same self-refined parents, this comparison tests what the full structured development procedure adds after the starting proposal set has been fixed rather than whether AIrtist happened to begin from better material. When AIrtist adopts a replacement, that replacement is also preferred to the exact state it displaced on average, with a brief-balanced centered effect of +0.3347. These findings show improvement both in the candidate set produced by development and in the interventions the system elects to adopt. Final ranking is less resolved: stronger measured candidates often remain in the generated set without being reliably surfaced first. The resulting asymmetry is important. Constructing strong alternatives, improving an incumbent, and recognizing the strongest available material are distinct capabilities, and success at one does not guarantee success at the others.

The results motivate treating open-ended creative development as more than a sequence in which additional inference simply converges on one better answer. A creative agent may instead need to preserve competing possibilities, make the commitments behind its interventions inspectable, and keep generation, transformation, and selection sufficiently distinct that each can be examined and contested. AIrtist demonstrates this logic in an autonomous installation-concept development system. A natural extension is to expose selected search commitments to artist negotiation, examine the resulting decisions with practicing artists and curators, and, over longer-term use, study how memory and personalization can support continuity without narrowing the range of directions the artist encounters. The same principle defines the intended role of such a system: not to decide what the artwork should be, but to support a richer and more inspectable process in which viable artistic directions can be generated, transformed, compared, and retained without being prematurely reduced to a single answer.

\appendix
\section{Exploratory Neural-Embedding Diagnostic of Textual Pool Dispersion}
\label{app:embedding-dispersion}

This appendix records an exploratory representation-level diagnostic that is not used as evidence for RQ1--RQ3 or for the main-text mechanism claims. It measures semantic dispersion in textual proposal representations, not artistic, visual, spatial, art-historical, or realized-installation diversity.

The analysis uses the same 50 held-out briefs and the five A5 and five M5 proposals available for each brief (500 proposals total). From each dossier it uses only \texttt{artistic\_operation}, \texttt{spatial\_logic}, \texttt{material\_logic}, and \texttt{spectator\_encounter}. Texts are embedded with the frozen \texttt{Qwen/Qwen3-Embedding-0.6B} encoder \cite{zhang2025qwen3embedding} without a task prompt, and embeddings are L2-normalized. For a pair of proposals, semantic distance is $1-\cos(\mathbf e_i,\mathbf e_j)$; pool breadth is the mean distance across the ten unordered proposal pairs.

We compute two representations. In the concatenated-document representation, the four raw field values are joined in a fixed order with blank-line separators and embedded as one document. In the field-wise representation, each field is embedded separately; the four cosine distances for a proposal pair are averaged with equal weight before pool-level averaging. For each representation, A5 and M5 are compared within brief. Reported intervals are paired bootstrap 95\% CIs over the 50 briefs (50,000 resamples), and $p$ values are two-sided paired sign-flip Monte Carlo tests (200,000 random sign assignments). Table~\ref{tab:appendix-embedding-dispersion} reports the resulting aggregate and field-level comparisons.

\begin{table}[t]
\centering
\caption{Exploratory neural-embedding diagnostic of within-pool semantic dispersion. Breadth is the mean of the ten pairwise cosine distances among the five proposals in each pool. Differences are paired by brief; intervals are paired bootstrap 95\% CIs and $p$ values are two-sided Monte Carlo sign-flip tests. All comparisons are exploratory.}
\label{tab:appendix-embedding-dispersion}
\small
\begin{tabular}{lrrrrr}
\toprule
Representation & A5 & M5 & A5$-$M5 & 95\% CI & $p$ \\
\midrule
Concatenated four-field document & 0.3510 & 0.3964 & $-0.0454$ & [$-0.0575$, $-0.0335$] & $< .00001$ \\
Equal-weight field-wise mean & 0.3779 & 0.3889 & $-0.0109$ & [$-0.0179$, $-0.0040$] & .0033 \\
\midrule
\textit{artistic\_operation} & 0.3988 & 0.4190 & $-0.0202$ & [$-0.0321$, $-0.0083$] & .0017 \\
\textit{spatial\_logic} & 0.3841 & 0.3791 & $+0.0050$ & [$-0.0069$, $+0.0172$] & .4237 \\
\textit{material\_logic} & 0.3912 & 0.4196 & $-0.0284$ & [$-0.0415$, $-0.0154$] & .00013 \\
\textit{spectator\_encounter} & 0.3375 & 0.3377 & $-0.0002$ & [$-0.0107$, $+0.0102$] & .9755 \\
\bottomrule
\end{tabular}
\end{table}

Both aggregate representations point toward lower textual semantic dispersion for A5, but the effect is much smaller under equal-weight field-wise representation. The brief-level differences from the two representations are strongly associated (Pearson $r = .821$; Spearman $\rho = .806$), with the same sign on 80\% of briefs. The field decomposition is heterogeneous: the negative difference is concentrated in \texttt{artistic\_operation} and \texttt{material\_logic}, while no directional difference is detected for \texttt{spatial\_logic} or \texttt{spectator\_encounter}.

A5 is also more verbose within this four-field representation: the mean concatenated length is 198.1 whitespace-delimited words per proposal for A5 and 146.1 for M5. However, the within-brief A5-minus-M5 length difference is not meaningfully associated with the corresponding breadth difference in this sample. For concatenated-document breadth, Pearson $r = .010$ and Spearman $\rho = -.045$; for field-wise breadth, Pearson $r = .144$ and Spearman $\rho = .083$.

The result should therefore be read narrowly. It suggests modestly greater semantic concentration of A5 proposal texts under this frozen neural representation, especially in operation and material logic. It does not establish that A5 produces less diverse artworks, less visual or spatial variety, or less art-historical novelty. No independent encoder or human validation of this representation-level measure is included here, so the analysis remains hypothesis-generating and is intentionally separated from the primary results.

\section{Post-hoc Coding of RQ1 External-Evaluator Rationales}
\label{app:rationale-coding}

This appendix documents the post-hoc coding analysis of pair-specific free-text rationales from the three primary RQ1 cross-pool campaigns. These rationales were produced by the same GPT-5.6 Sol evaluator that issued the corresponding pairwise preference judgments. The analysis therefore describes what that evaluator says it attended to; it is not an independent causal explanation of artistic superiority. The case-specific additional evaluations used diagnostically in Section~\ref{sec:mechanism} are not part of this 600-pair sampling and coding analysis.

\subsection{Sampling, blinding, and coding}
The three primary RQ1 control campaigns---A5 versus B5-raw, B5-self, and M5---contain 3,750 logical cross-pool comparisons, each presented in two exact A/B-reversed orientations. For rationale coding, 811 logical pairs whose mapped winner changed with orientation were excluded. Forty-seven further pairs were ties in both orientations and were excluded because the analysis asks about reasons for directional preference. This left 2,892 eligible swap-consistent directional logical pairs.

A stratified sample of 600 logical pairs was drawn with 100 pairs from each campaign$\times$winner stratum (B5-raw/B5-self/M5 $\times$ A5/control), spread across all 50 briefs. The first 25 pairs per stratum (150 total) formed a blinded codebook-development sample. A 12-category codebook was developed from those records and then frozen. The remaining 75 pairs per stratum (450 total) formed a separate frozen-codebook sample. During coding, the coder saw the two orientation-specific rationale texts for the logical pair but not system identity, canonical winner, candidate role, or experimental condition beyond the information already contained in the rationale text. The key was joined only after coding was complete.

Coding was LLM-assisted rather than independently human-coded. Each logical pair received one primary coded theme, up to two secondary coded themes, a locus tag (winner strength, loser weakness, both, or unclear), and optional specific failure-mode tags. The preserved coding artifacts contain the complete blinded inputs, frozen codebook, output fields, and final labels, but they do not retain the exact coder model/version or inference configuration used for this post-hoc pass; we therefore do not attribute the coding to a specific model. The operational coding protocol is nevertheless recoverable from the frozen codebook: both orientation-specific rationales are read as one record; generic boilerplate is ignored; exactly one primary category (or \texttt{UNCLEAR}) and up to two secondary categories are assigned only from considerations explicitly stated in the rationale; the primary code reflects the most concrete substantive contrast supporting the verdict; and substantively irreconcilable rationales are coded \texttt{UNCLEAR}. Table~\ref{tab:rationale-codebook} gives the frozen categories and the operational distinction each one was intended to capture.

\begin{longtable}{L{0.29\linewidth}L{0.65\linewidth}}
\caption{Manuscript display labels for the frozen rationale-codebook categories used in the 450-pair blind coding. Three labels are lightly normalized from the frozen codebook wording for readability; the category codes and operational definitions are unchanged. Categories describe themes coded from the evaluator's free-text rationales; coders were instructed not to infer properties that were not stated in those rationales.}
\label{tab:rationale-codebook}\\
\toprule
Category & Operational meaning \\
\midrule
\endfirsthead
\toprule
Category & Operational meaning \\
\midrule
\endhead
Brief / constraint fit & Explicit compliance with or violation of a stated brief requirement or prohibition, such as required materials, wall-only installation, no surveillance, passive airflow, or a budget ceiling. \\
Realization feasibility / safety / maintenance & Physical or technical plausibility, safety, reliability, fabrication practicality, maintenance or reset burden, and operational viability when the issue is not primarily a formal brief violation. \\
Conceptual specificity / distinctiveness & Whether the artistic operation is specific, non-generic, and non-arbitrary rather than a familiar metaphor, decorative move, generic sensory effect, or interchangeable artistic format. \\
Conceptual legibility / directness & How clearly the proposed mechanism communicates the intended relation or proposition. This concerns intelligibility of the relation, not whether the idea is distinctive. \\
Material / causal consequence & Whether the cited strength or weakness concerns an actual material transformation or cause-and-consequence relation, rather than a merely illustrative, symbolic, atmospheric, or digital representation. \\
Spatial / bodily consequence & Room-scale or architectural consequence, bodily relation, circulation, passage, threshold, obstruction, choreography, or another spatial condition that is itself part of the artistic reason. \\
Temporal / process logic & Duration, accumulation, persistence, recurrence, sequence, reset, rhythm, irreversibility, or another process that unfolds over time. \\
Spectator encounter / access & The visitor's role, participation or non-participation, accessibility, forced disclosure, interaction burden, or another feature of how spectators encounter the work. \\
Site / process integration & Integration of the artistic operation with real site or institutional processes such as staff workflow, service movement, irrigation, handling, maintenance, conservation, or other existing routines. \\
Economy of means / over-elaboration & Economy of means versus unnecessary apparatus, media, mechanisms, theatricality, gadget-like proliferation, polishing, or complexity that adds burden without comparable artistic gain. \\
Visual / perceptual force & Visual, sensory, atmospheric, or perceptual vividness when that quality itself is cited as the reason for preference, rather than merely described as part of the proposal. \\
Ethical / tonal framing & A cited problem of moralizing, didactic, therapeutic, confessional, spectacular, romanticized, or otherwise tonally inappropriate framing. \\
\bottomrule
\end{longtable}

\subsection{All-category results and stable contrasts in the frozen sample}
The main-text Table~\ref{tab:rationale-primary} reports all twelve primary-theme categories, not only those with non-zero contrasts. Because campaign and winner strata were deliberately sampled in equal numbers, rates are first estimated within campaign$\times$winner strata and then reweighted to the B5-raw/B5-self/M5 campaign mixture of the 2,892 eligible pairs separately within A5 wins and control wins. They therefore retain the intended ``more often in A5 wins versus control wins'' interpretation while avoiding an artificial equal-campaign mixture imposed by the qualitative sampling design. They remain sample-based estimates rather than direct coding of every eligible rationale. Uncertainty for category-rate differences is estimated by resampling briefs as clusters, preserving dependence among multiple sampled logical pairs from the same brief.

Three primary-theme contrasts have 95\% brief-cluster bootstrap intervals separated from zero. All three contrasts have the same direction separately against B5-raw, B5-self, and M5 (Table~\ref{tab:rationale-campaigns}). These category-level intervals are exploratory and unadjusted for multiplicity. When a theme is counted if it appears as either the primary or a secondary coded theme, the corresponding A5-minus-control differences become +14.1 percentage points for site/process integration, $-12.2$ points for realization feasibility/safety/maintenance, and $-18.0$ points for economy of means/over-elaboration; all three intervals remain separated from zero.

\begin{table}[t]
\centering
\caption{Campaign-specific A5-minus-control differences for the three stable primary-theme contrasts in the frozen 450-pair sample. The common sign across B5-raw, B5-self, and M5 is a descriptive sensitivity check rather than a separately corrected confirmatory family.}
\label{tab:rationale-campaigns}
\small
\begin{tabular}{lrrr}
\toprule
Primary coded theme & B5-raw & B5-self & M5 \\
\midrule
Site / process integration & +14.7 pp & +6.7 pp & +9.3 pp \\
Realization feasibility / safety / maintenance & $-$5.3 pp & $-$13.3 pp & $-$5.3 pp \\
Economy of means / over-elaboration & $-$8.0 pp & $-$5.3 pp & $-$9.3 pp \\
\bottomrule
\end{tabular}
\end{table}

The other nine categories remain visible in Table~\ref{tab:rationale-primary}. Their primary-theme intervals overlap zero, so they are not promoted as stable directional differences. This includes material/causal consequence, spatial/bodily consequence, and conceptual specificity/distinctiveness: all are substantively common in individual rationales, but the frozen sample does not support treating any of them as a distinctive explanation of the A5 advantage.

\subsection{Illustrative rationale language}
One A5-win rationale emphasizes operational integration: ``The overhead cart tracking and wall ribbon avoid floor cuts and mist entirely while connecting service movement to real water flow.'' By contrast, one control-win rationale emphasizes economy of means: ``B is a clearer and simpler timed custody arrangement ... A adds sensor-triggered sound, tactile notes, and multiple lighting systems that dilute the core.'' These examples illustrate the aggregate coding pattern; they are not additional observations beyond the coded sample.

\printbibliography[heading=bibintoc]
\end{document}